\documentclass[aps,pra,reprint,a4paper,notitlepage,longbibliography,secnumarabic,amsmath,amssymb]{revtex4-2}
\usepackage[T1]{fontenc}
\usepackage{lmodern}
\usepackage{mathtools,amsthm}
\usepackage{microtype}
\usepackage{graphicx,booktabs}
\usepackage[hidelinks,bookmarksnumbered=true,unicode=true]{hyperref}
\hypersetup{pdftitle={On the Difficulty of Linearizing the Allen\textendash{}Cahn Equation for Quantum Acceleration},pdfauthor={Katsuhiro Endo}}

\setcitestyle{numbers,square,comma}
\renewcommand{\thesection}{\arabic{section}}
\renewcommand{\thesubsection}{\thesection.\arabic{subsection}}

\numberwithin{equation}{section}

\newtheorem{theorem}{Theorem}[section]
\newtheorem*{repeatedtheorem}{Theorem~\ref{\originaltheoremlabel}}
\newenvironment{restatement}[1]
  {\def\originaltheoremlabel{#1}\begin{repeatedtheorem}}
  {\end{repeatedtheorem}}

\newcommand{\R}{\mathbb R}
\newcommand{\norm}[1]{\lVert #1\rVert}
\newcommand{\abs}[1]{\lvert #1\rvert}
\newcommand{\dd}{\,\mathrm d}

\begin{document}
\title{On the Difficulty of Linearizing the Allen--Cahn Equation for Quantum Acceleration}
\author{Katsuhiro Endo}
\email{katsuhiro.endo@aist.go.jp}
\affiliation{National Institute of Advanced Industrial Science and Technology (AIST),
Central 2, 1-1-1 Umezono, Tsukuba, Ibaraki 305-8568, Japan}

\begin{abstract}
Linearization is one of the main methods for efficiently simulating nonlinear systems on a quantum computer.
By embedding the original state variables in a higher-dimensional space, linearization allows us to represent the time evolution as linear dynamics while retaining the nonlinearity of the original system.
Although simulations of nonlinear systems by linearization have met with some success, it has been reported that, for certain equations or under certain conditions, linearization fails to reproduce the original nonlinear dynamics accurately.
In this study, we show that, under a wide range of conditions, simulating the Allen--Cahn equation by linearization requires a space whose dimension grows at least exponentially with the number of original state variables or the prediction horizon.
In particular, we found that the same result holds even when we seek to predict only the expectation value of the variable at each grid point, without requiring the full state to be reproduced.
Since such exponential growth in dimension may hinder quantum acceleration, our results suggest that, to simulate the Allen--Cahn equation efficiently on a quantum computer, it is necessary to develop new quantum algorithms that go beyond the framework of conventional linearization methods.
\end{abstract}

\maketitle
\section{Introduction}

Many phenomena treated in engineering, such as the deformation of solids, the motion of fluids, and the propagation of electromagnetic waves, are described by differential equations.
In the design and control of engineering systems, it is necessary to solve these equations to predict the behavior of the systems under various conditions.
Since only a limited class of differential equations can be solved analytically, numerical simulation is used to solve the equations encountered in engineering.
With advances in computers and methods of computational mechanics, the range of engineering problems to which numerical simulation can be applied has expanded.

For systems in which fine spatial variations in physical quantities are important, it is necessary to divide the computational domain into sufficiently small cells.
For example, in analyses of stress concentration in solids, turbulence in fluids, and optical interference, high spatial resolution is required because the spatial scales of the phenomena to be resolved are small compared with the size of the entire computational domain.
When a three-dimensional computational domain is divided uniformly, increasing the number of subdivisions in each direction by a factor of 10 increases the total number of cells by a factor of 1,000.
Thus, such high-resolution numerical simulations require large-scale computations, for which supercomputers are used~\citep{Uphoff17,Yeung25}.
Even with present-day supercomputers, however, it can be difficult to resolve phenomena down to their smallest scales throughout the computational domain~\citep{Probst20,Gupta22,Li22}.

The use of quantum computers has attracted attention as a new means of performing such large-scale numerical simulations.
On a quantum computer, the number of components that can be represented by a single quantum state increases exponentially with the number of qubits.
For example, for a system of linearly coupled oscillators, it has been shown that a quantum computer can simulate the motion of the point masses in time polylogarithmic in the number of point masses~\citep{Babbush23}.
Quantum algorithms have also been proposed in a wide range of engineering fields, including fluid flow analysis~\citep{Jennings26}, heat conduction~\citep{Linden22}, structural analysis~\citep{Wagatsuma26}, wave analysis including acoustics~\citep{Costa19}, electromagnetic field analysis~\citep{Jin24,Bosch25}, seismic wave propagation~\citep{Schade24}, combustion and reacting flows~\citep{Zhang26}, and neutron diffusion in nuclear reactors~\citep{Childs26}.

The methods of computation in these quantum algorithms differ according to whether the equations to be solved are linear or nonlinear.
For linear systems, one approach is to solve the system of linear equations obtained by discretization with a quantum linear system solver~\citep{Montanaro16,Berry17}, and another is to compute the time evolution by Hamiltonian simulation~\citep{Costa19,Babbush23}.
For nonlinear systems, on the other hand, direct computation of the time evolution on a quantum computer is more difficult than for linear systems.
This is because quantum gates are linear operators and cannot directly perform nonlinear operations on quantum states.

Among quantum methods for nonlinear systems, those relevant to this study can be broadly classified into mean-field methods and linearization methods~\citep{Tennie25}.
Mean-field methods make use of the fact that when multiple quantum registers each store the same state, the composite quantum state can have components that are polynomials in the amplitudes of the state in each register.
Through its interactions with the other registers, each register can approximately undergo a nonlinear operation~\citep{Lloyd20}.

\begin{figure*}[t]
\centering
\includegraphics[width=\linewidth]{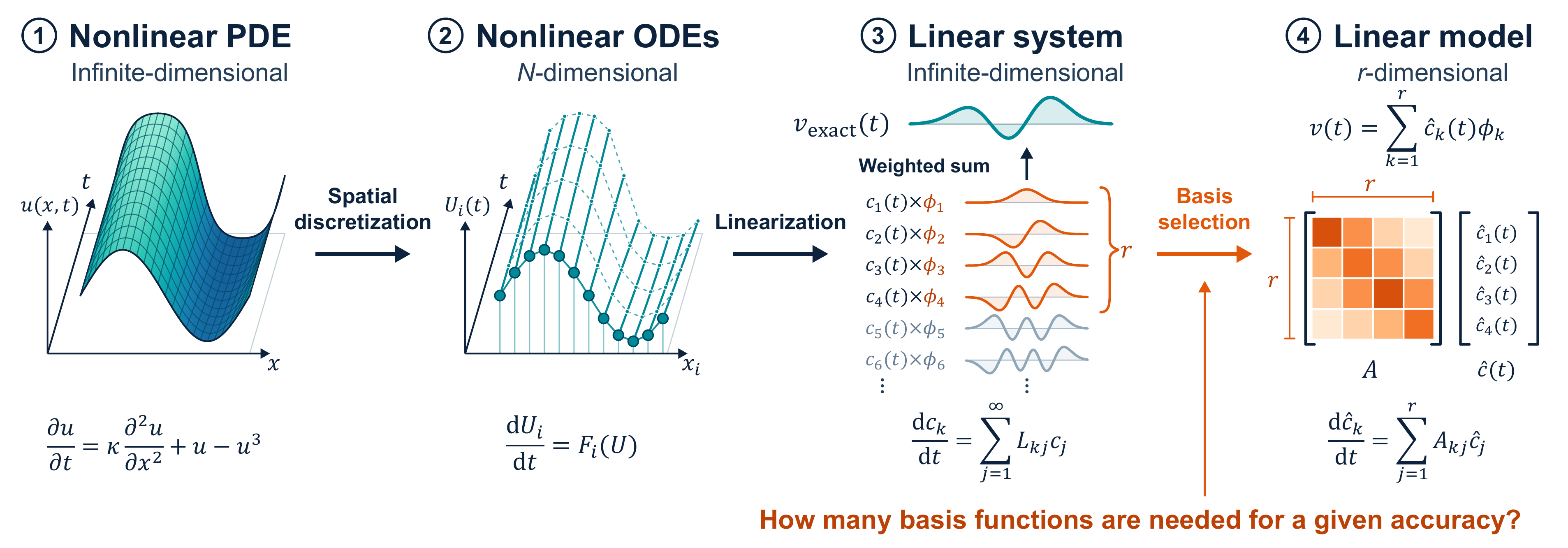}
\caption{Procedure for solving a nonlinear PDE on a quantum computer by linearization.
Spatial discretization of a nonlinear PDE~\protect\textcircled{\scriptsize 1} gives a system of nonlinear ODEs~\protect\textcircled{\scriptsize 2}.
We then choose a representation for linearization and obtain infinite-dimensional linear dynamics~\protect\textcircled{\scriptsize 3}.
By choosing appropriate basis functions and making a finite-dimensional approximation, we obtain a linear evolution equation~\protect\textcircled{\scriptsize 4} to be solved on a quantum computer.}
\label{fig:linearization}
\end{figure*}

In linearization methods, on the other hand, the original nonlinear system is embedded in a higher-dimensional space so that its time evolution becomes linear.
The quantity evolved according to a linear equation then depends on the representation.
The quantity evolved is an observable in the Koopman representation, the probability density of the state in the Liouville representation, and an amplitude whose squared modulus is the probability density in the Koopman--von Neumann (KvN) representation~\citep{QunaSys26,Joseph20}.

Even when the same state representation is used, there is freedom in the choice of basis functions.
Since the space obtained by linearization is generally infinite-dimensional, a finite number of basis functions are selected to approximate the time evolution in computations on a quantum computer~\citep{Engel21}.
Thus, there are two degrees of freedom in linearization methods, namely, the choice of representation, which determines what quantity to evolve, and the choice of basis functions with which to represent that quantity.
Figure~\ref{fig:linearization} schematically shows the computational procedure for this linearization method.

In numerical simulations of nonlinear systems by linearization, it has been shown that, under certain conditions, the approximate solution converges to the solution of the original equation as the truncation degree increases~\citep{Liu21,Amini25}.
In some cases, however, the error grows with time and the approximate solution obtained by linearization diverges even when the solution of the original equation is bounded.
For example, such divergence has been reported for conventional Carleman linearization of the logistic equation, the KPP--Fisher equation, and a phase-field model describing phase changes~\citep{Sanavio24,Endo26}.
In fluid simulations by the lattice Boltzmann method, increasing the truncation degree reduces the error at low Reynolds numbers, whereas at higher Reynolds numbers there are cases in which increasing the degree in the same method even increases the error~\citep{Jennings26}.
In the KvN representation as well, spurious oscillations can arise on a finite grid and make it difficult to obtain accurate values of observables over a long period of time~\citep{Novikau25}.

To suppress divergence in Carleman linearization, the pivot-switching Carleman method, which switches the center of expansion as the system evolves~\citep{Endo26}, and a method that shifts the center of expansion in advance to improve the conditions for convergence~\citep{Wang26} have also been proposed.
For a given nonlinear system, however, it is generally difficult to determine from these findings which representation and basis to choose to achieve the prescribed accuracy with a small number of basis functions.

In this study, therefore, we construct a general framework for deriving, in the form of lower bounds on the number of basis functions, necessary conditions for reproducing the time evolution of nonlinear systems by linearization.
Specifically, we investigate how many basis functions are needed at a minimum to reproduce, with a fixed basis and to the prescribed accuracy, the time evolution for all initial conditions under consideration.

In Section~3, we present a general theory for addressing this question.
In Section~4, we apply this theory to the periodic Allen--Cahn equation discretized by the finite difference and Fourier--Galerkin methods and show the conditions under which the number of basis functions required by commonly used linearization methods grows at least exponentially with the number of variables or the prediction horizon.
In particular, we show that exponentially many basis functions are required both when the entire function representing the distribution is to be reproduced and when only the expectation value at each grid point is to be predicted to the prescribed accuracy.
In Section~5, we carry out numerical experiments using these linearization methods and confirm that, with the numbers of basis functions used, none of the methods compared maintains the prescribed accuracy throughout the prediction interval.

\section{Formulation of the problem of time evolution with a fixed basis}\label{sec:model}

\subsection{Time evolution in the three representations and mean values of physical quantities}\label{ss:represent}

Consider an autonomous system $\dot x=F(x)$ obtained by spatial discretization.
Let $N$ be the number of variables after discretization, and denote by $\Phi_t(x)$ the point reached at time $t$ from the initial point $x\in\R^N$.
We choose an initial distribution and denote its probability density by $\rho_0$.
The mean value of a physical quantity $g$ at time $t$ is given by
\begin{equation}\label{eq:physical}
\mu_g(t)=\int g(\Phi_t(x))\,\rho_0(x)\dd x.
\end{equation}
When a single initial point is specified, the quantity to be predicted is $g(\Phi_t(x))$ itself.

In the Koopman representation, we evolve the observable $g_t(x)=g(\Phi_t(x))$.
The time derivative of $g_t(x)$ is given by
\begin{equation}\label{eq:koopman-generator}
\partial_t g_t(x)=F(x)\cdot\nabla_x g_t(x).
\end{equation}
Here, expanding the observable $g_t$ in a fixed basis $\{\phi_k\}_{k=1}^{\infty}$, we can write
\begin{equation}\label{eq:koopman-expansion}
g_t(x)=\sum_{k=1}^{\infty}c_k(t)\phi_k(x).
\end{equation}

In what follows, we formally derive the equations for the coefficients from the basis expansions in the three representations.
We substitute Eq.~\eqref{eq:koopman-expansion} into Eq.~\eqref{eq:koopman-generator}.
We define the expansion of $F\cdot\nabla_x\phi_k$ in the same basis by
\begin{equation}\label{eq:koopman-basis-action}
F\cdot\nabla_x\phi_k=\sum_{j=1}^{\infty}L_{jk}\phi_j.
\end{equation}
Substituting this expansion into $\sum_{k=1}^{\infty}c_k(t)(F\cdot\nabla_x\phi_k)$ on the right-hand side of Eq.~\eqref{eq:koopman-generator} and collecting the terms for each $\phi_j$, we obtain
\begin{equation}\label{eq:koopman-expanded}
\begin{aligned}
\sum_{j=1}^{\infty}\frac{\mathrm d c_j(t)}{\mathrm d t}\phi_j
 &=\sum_{k=1}^{\infty}c_k(t)\left(\sum_{j=1}^{\infty}L_{jk}\phi_j\right)\\
 &=\sum_{j=1}^{\infty}\left(\sum_{k=1}^{\infty}L_{jk}c_k(t)\right)\phi_j.
\end{aligned}
\end{equation}
Equating the coefficients of $\phi_j$ on both sides, we obtain
\begin{equation}\label{eq:koopman-matrix}
\frac{\mathrm d c_j(t)}{\mathrm d t}=\sum_{k=1}^{\infty}L_{jk}c_k(t)
 \qquad(\forall j\ge 1).
\end{equation}

In the Liouville representation, we evolve the initial density $\rho_0$.
The time derivative of the density $\rho_t(y)$ at time $t$ is given by
\begin{equation}\label{eq:liouville-generator}
\partial_t\rho_t(y)=-\nabla\cdot\bigl(F(y)\rho_t(y)\bigr).
\end{equation}
Expanding the probability density $\rho_t$ in a fixed basis $\{\phi_k\}_{k=1}^{\infty}$, we can write
\begin{equation}\label{eq:liouville-expansion}
\rho_t(y)=\sum_{k=1}^{\infty}c_k(t)\phi_k(y).
\end{equation}

We substitute Eq.~\eqref{eq:liouville-expansion} into Eq.~\eqref{eq:liouville-generator}.
We define the expansion of $-\nabla\cdot(F\phi_k)$ in the same basis by
\begin{equation}\label{eq:liouville-basis-action}
-\nabla\cdot(F\phi_k)=\sum_{j=1}^{\infty}L_{jk}\phi_j.
\end{equation}
Substituting this expansion into $\sum_{k=1}^{\infty}c_k(t)[-\nabla\cdot(F\phi_k)]$ on the right-hand side of Eq.~\eqref{eq:liouville-generator} and collecting the terms for each $\phi_j$, we obtain
\begin{equation}\label{eq:liouville-expanded}
\begin{aligned}
\sum_{j=1}^{\infty}\frac{\mathrm d c_j(t)}{\mathrm d t}\phi_j
 &=\sum_{k=1}^{\infty}c_k(t)\left(\sum_{j=1}^{\infty}L_{jk}\phi_j\right)\\
 &=\sum_{j=1}^{\infty}\left(\sum_{k=1}^{\infty}L_{jk}c_k(t)\right)\phi_j.
\end{aligned}
\end{equation}
Equating the coefficients of $\phi_j$ on both sides, we obtain
\begin{equation}\label{eq:liouville-matrix}
\frac{\mathrm d c_j(t)}{\mathrm d t}=\sum_{k=1}^{\infty}L_{jk}c_k(t)
 \qquad(\forall j\ge 1).
\end{equation}

In the KvN representation, we evolve a half-density $b_t(y)$ satisfying $\abs{b_t(y)}^2=\rho_t(y)$.
The time derivative of $b_t(y)$ is given by
\begin{equation}\label{eq:kvn-generator}
\partial_t b_t(y)=-F(y)\cdot\nabla b_t(y)-\tfrac12(\nabla\cdot F)(y)\,b_t(y).
\end{equation}
Here, since the phase does not affect the density $\rho_t$, we have taken the phase of $b_t(\Phi_t(x))$ to be the same as that of $b_0(x)$.

We substitute $b_t=\sum_{k=1}^{\infty}c_k(t)\phi_k$ into Eq.~\eqref{eq:kvn-generator}.
Expanding $-F\cdot\nabla\phi_k-\tfrac12(\nabla\cdot F)\phi_k$ in the same basis $\{\phi_j\}$, we obtain
\begin{equation}\label{eq:kvn-basis-action}
-F\cdot\nabla\phi_k-\tfrac12(\nabla\cdot F)\phi_k
 =\sum_{j=1}^{\infty}L_{jk}\phi_j.
\end{equation}
Expanding both sides of Eq.~\eqref{eq:kvn-generator} and using Eq.~\eqref{eq:kvn-basis-action}, we obtain
\begin{equation}\label{eq:kvn-expanded}
\begin{aligned}
 \sum_{j=1}^{\infty}\frac{\mathrm d c_j(t)}{\mathrm d t}\phi_j
 &=\sum_{k=1}^{\infty}c_k(t)\left[-F\cdot\nabla\phi_k-\tfrac12(\nabla\cdot F)\phi_k\right] \\
 &=\sum_{k=1}^{\infty}c_k(t)\left(\sum_{j=1}^{\infty}L_{jk}\phi_j\right) \\
 &=\sum_{j=1}^{\infty}\left(\sum_{k=1}^{\infty}L_{jk}c_k(t)\right)\phi_j.
 \end{aligned}
\end{equation}
Equating the coefficients of $\phi_j$ on both sides, we obtain
\begin{equation}\label{eq:kvn-matrix}
\frac{\mathrm d c_j(t)}{\mathrm d t}=\sum_{k=1}^{\infty}L_{jk}c_k(t)
 \qquad(\forall j\ge 1).
\end{equation}
In the KvN representation, if the time evolution preserves the inner product and the basis $\{\phi_j\}$ is orthonormal, then $L_{jk}=-\overline{L_{kj}}$.

As shown above, all three representations convert the time evolution of a nonlinear system into linear dynamics.
After the basis expansion, the state variables are the components of the coefficient vector $c(t)=(c_1(t),c_2(t),\ldots)^{\mathsf T}$, whose time evolution obeys $\frac{\mathrm d c(t)}{\mathrm d t}=L c(t)$ with $L=(L_{jk})$.
Table~\ref{tab:representation-generators} lists the function expanded in the basis and the action of the generator on it for each representation.

\begin{table*}[!htbp]
\centering
\small
\caption{Functions expanded in the basis and the action of the generator in the three representations.}
\label{tab:representation-generators}
\renewcommand{\arraystretch}{1.14}
\begin{tabular*}{\linewidth}{@{\extracolsep{\fill}}lll@{}}
\toprule
Representation & Function expanded in the basis & Action of the generator \\
\midrule
Koopman & Observable $g_t$ & $F\cdot\nabla_x g_t$ \\
Liouville & Probability density $\rho_t$ & $-\nabla\cdot(F\rho_t)$ \\
KvN & Half-density $b_t$ & $-F\cdot\nabla b_t-\tfrac12(\nabla\cdot F)b_t$ \\
\bottomrule
\end{tabular*}
\end{table*}

\subsection{Finite-dimensional approximation with a fixed basis and the number of basis functions}\label{ss:spaces}

Equations~\eqref{eq:koopman-matrix},~\eqref{eq:liouville-matrix}, and~\eqref{eq:kvn-matrix} derived in the preceding section are infinite-dimensional linear systems whose variables are the infinitely many expansion coefficients $c_1(t),c_2(t),\ldots$.
Since the number of qubits available on a quantum computer is finite, it is necessary to represent this time evolution by a finite-dimensional linear system in order to compute it.
We therefore select $r$ basis functions from a basis for functions of the $N$ state variables obtained by spatial discretization and construct an $r$-dimensional linear system whose variables are the corresponding expansion coefficients.
We renumber the basis functions so that the selected ones are the first $r$.

We take the coefficient vector $\widehat c(t)=(\widehat c_1(t),\ldots,\widehat c_r(t))^{\mathsf T}$ as the state variable of the finite-dimensional linearized model.
Using an $r\times r$ matrix $A=(A_{jk})$, we define the time evolution of each coefficient by
\begin{equation}\label{eq:reduced-dynamics}
\frac{\mathrm d\widehat c_j(t)}{\mathrm d t}
 =\sum_{k=1}^r A_{jk}\widehat c_k(t),\qquad 1\le j\le r.
\end{equation}
For example, we may simply neglect the effects of the basis functions that were not selected and take $A_{jk}=L_{jk}$.
We may also make appropriate corrections to $A_{jk}$.
The basis $\{\phi_i\}_{i=1}^r$ and the matrix $A$ are common to all initial conditions under consideration.

Let $V$ be the $r$-dimensional space spanned by the selected basis functions $\phi_1,\ldots,\phi_r$.
Using the solution $\widehat c(t)$ of Eq.~\eqref{eq:reduced-dynamics}, we define the approximate solution $v(t)$ for the function evolved in each representation by
\begin{equation}\label{eq:dimensions}
 v(t)=\sum_{j=1}^{r}\widehat c_j(t)\phi_j.
\end{equation}

\subsection{Two accuracy requirements}\label{ss:accuracy}

The function $v(t)$ defined in Eq.~\eqref{eq:dimensions} is the approximate solution given by the finite-dimensional linearized model of the nonlinear evolution equation to be solved.
To discuss the accuracy of this solution $v(t)$, we define two measures of accuracy.
The first measures how accurately we reproduce the evolving quantity itself in each representation.
The second measures how accurately we reproduce the expectation values of specified physical quantities.

If two states coincide in their entirety, the expectation values of each observable also coincide.
On the other hand, different states can give the same expectation values for the specified observables.
In this sense, requiring agreement only in the expectation values is a weaker requirement.

We first define the accuracy for the entire state.
We denote by $v_{\mathrm{exact}}(t)$ the true function determined by the flow map $\Phi_t\colon x\mapsto\Phi_t(x)$ that gives the exact solution of the original nonlinear equation.
This function is $g_t$ in the Koopman representation, $\rho_t$ in the Liouville representation, and $b_t$ in the KvN representation (Table~\ref{tab:representation-generators}).

We evaluate the accuracy by the absolute error between this true function $v_{\mathrm{exact}}(t)$ and the approximate solution $v(t)$ in Eq.~\eqref{eq:dimensions}.
With $\mathcal T\subseteq[0,T]$ denoting the set of times at which the accuracy is evaluated, we say that the approximate solution $v(t)$ satisfies the error tolerance $\delta\ge 0$ if
\begin{equation}\label{eq:stateerror}
\sup_{t\in\mathcal T}\norm{v_{\mathrm{exact}}(t)-v(t)}_2\le\delta.
\end{equation}
Here, $\norm{\cdot}_2$ is the $L^2$ norm with respect to the state variables.

We next define the accuracy for the expectation values.
Let $\{g_i(y)\}_{i=1}^{s}$ be the $s$ physical quantities whose expectation values we wish to predict.
We denote by $\mu_i(t)$ the true expectation value obtained by substituting $g_i$ for $g$ in Eq.~\eqref{eq:physical}.
If the state $x$ has the initial density $\rho_0$, then the state $y=\Phi_t(x)$ at time $t$ has density $\rho_t$.
Thus, the same expectation value can also be written as $\mu_i(t)=\int g_i(y)\rho_t(y)\dd y$.
In the KvN representation, we substitute $\rho_t(y)=|b_t(y)|^2$ into this expression.

In the finite-dimensional linearized model, on the other hand, the physical quantities are obtained from the solution $\widehat c_k(t)$.
In the expression for the expectation value in each representation, we replace the function being evolved ($g_i\circ\Phi_t$, $\rho_t$, or $b_t$) by the corresponding approximate solution in Eq.~\eqref{eq:dimensions} to obtain the predicted expectation values
\begin{widetext}
\begin{equation}\label{eq:model-mean}
\widehat\mu_i(t)=
 \begin{cases}
  \displaystyle\int \left(\sum_{k=1}^{r}\widehat c_k^{(i)}(t)\phi_k(x)\right)\rho_0(x)\dd x & \text{(Koopman representation)}\\
  \displaystyle\int g_i(y)\left(\sum_{k=1}^{r}\widehat c_k(t)\phi_k(y)\right)\dd y & \text{(Liouville representation)}\\
  \displaystyle\frac{1}{\norm{v(t)}_2^2}\int g_i(y)\left|\sum_{k=1}^{r}\widehat c_k(t)\phi_k(y)\right|^2\dd y & \text{(KvN representation)}
 \end{cases}.
\end{equation}
\end{widetext}
In the Koopman representation, we specify the initial coefficients for each observable $g_i$ and solve the same finite-dimensional linearized model, so we have denoted the $k$th component of the corresponding solution by $\widehat c_k^{(i)}(t)$.
We assume that the integrals giving the true and predicted expectation values are all finite.

For each observable, we evaluate the accuracy by the absolute error between the true expectation value $\mu_i(t)$ and the predicted value $\widehat\mu_i(t)$ in Eq.~\eqref{eq:model-mean}.
We say that the predicted values $\widehat\mu_i(t)$ satisfy the error tolerance $\varepsilon\ge 0$ for all observables if
\begin{equation}\label{eq:meanerror}
\sup_{t\in\mathcal T}\ \max_{1\le i\le s}
 \abs{\widehat\mu_i(t)-\mu_i(t)}\le\varepsilon.
\end{equation}
For example, when we predict the expectation values of all the variables, the observables are $g_i(y)=y_i$ and their number is $s=N$.

\section{Methods for determining the dimension required by a fixed linear model}

In what follows, we discuss how many basis functions are needed at a minimum for the finite-dimensional linearized model defined in Section~2 to satisfy the prescribed accuracy requirement.
In this section, we introduce the common theory used for this estimate in a form independent of the nonlinear equation under consideration.

\subsection{Best approximation by a sum of products}

Consider approximating a function \(\psi(a,b)\) of two groups of variables \(a,b\), square-integrable with respect to the product measure, by a sum of \(r\) products
\begin{equation}\label{eq:product-sum}
\widehat\psi_r(a,b)=\sum_{k=1}^{r} f_k(a)\,h_k(b),
\end{equation}
where \(f_k(a)\) is a function of \(a\) alone and \(h_k(b)\) is a function of \(b\) alone.

There exist sequences of functions \(\{p_j(a)\}\) and \(\{q_j(b)\}\) such that \(\{p_j(a)\}\) is orthonormal in \(a\), \(\{q_j(b)\}\) is orthonormal in \(b\), and \(\psi(a,b)\) has the expansion
\begin{equation}\label{eq:schmidt-expansion}
\psi(a,b)=\sum_j \sqrt{\lambda_j}\,p_j(a)\,q_j(b).
\end{equation}
Here we take \(\lambda_1\ge\lambda_2\ge\cdots\ge0\).
We call the expansion in Eq.~\eqref{eq:schmidt-expansion} the Schmidt expansion of \(\psi(a,b)\).
Each \(\lambda_j\) is uniquely determined, independently of the pair of sequences of functions giving this expansion.

Then Theorem~\ref{th3-1} below gives the relation among the number \(r\) of terms used in the approximation in Eq.~\eqref{eq:product-sum}, the error tolerance \(\delta\), and the squares \(\{\lambda_j\}\) of the Schmidt coefficients.

\begin{theorem}[Minimum number of terms for approximation by a sum of products]\label{th3-1}
For an error tolerance \(\delta\ge0\), we define
\begin{equation}\label{eq:min-product-rank}
r_{\min}=\operatorname*{arg\,min}_{r'=0,1,2,\ldots}\;r'
\qquad\text{s.t.}\quad \sum_{j=r'+1}^{\infty}\lambda_j\le\delta^2.
\end{equation}
For the approximation \(\widehat\psi_r\) using square-integrable functions \(f_k,h_k\) to satisfy \(\|\psi-\widehat\psi_r\|_2\le\delta\), it is necessary that \(r\ge r_{\min}\).
\end{theorem}

This theorem shows that if a finite-dimensional model with basis functions of the form \(f(a)h(b)\) has fewer than \(r_{\min}\) basis functions, then no choice of basis functions or time-evolution matrix allows it to reproduce \(\psi(a,b)\) with an error of at most \(\delta\).

\subsection{Number of basis functions needed to reproduce expectation values for inputs assigned to all sign vectors}

In this section, we consider the case of predicting the expectation values of observables in the KvN representation.
Let \(g_1,\ldots,g_s\) be the \(s\) observables whose expectation values we wish to predict.
Given one initial distribution for the system of \(N\) variables in Section~2, Eq.~\eqref{eq:physical} determines the \(s\) expectation values at time \(t\).

To compare the expectation values obtained for different inputs, we multiply the expectation value of each \(g_i\) by a sign \(\sigma_i\in\{-1,1\}\) and take the sum.
To evaluate this sum, we assign to each sign vector \(\sigma=(\sigma_1,\ldots,\sigma_s)\) an initial distribution chosen freely from those under consideration for prediction and denote its density, if it exists, by \(\rho_{\sigma,0}\).

With \(\Omega\subseteq\mathbb R^N\) as the state space, the true expectation value of \(g_i\) at time \(t\) is given by
\begin{equation}\label{eq:true-mean-for-input}
\mu_{\sigma,i}(t)=\int_\Omega g_i\!\left(\Phi_t(x)\right)\,\rho_{\sigma,0}(x)\,\mathrm dx.
\end{equation}
When a single initial point is given, we have \(\mu_{\sigma,i}(t)=g_i(\Phi_t(x_\sigma))\) for the initial point \(x_\sigma\in\Omega\) assigned to \(\sigma\).
In what follows, we fix the time \(t\) and write \(\mu_{\sigma,i}\) for \(\mu_{\sigma,i}(t)\).

The sign correlation \(C\), obtained by multiplying each expectation value by \(\sigma_i\) and averaging over all pairs \((\sigma,i)\), is given by
\begin{equation}\label{eq:sign-correlation}
C=\frac{1}{s\,2^s}\sum_{\sigma\in\{-1,1\}^s}\sum_{i=1}^s \sigma_i\,\mu_{\sigma,i}.
\end{equation}
For example, if \(\mu_{\sigma,i}=a \sigma_i\), then \(C=a\).

In the finite-dimensional linearized model, we specify the initial coefficients according to the initial distribution or single initial point assigned to the sign vector \(\sigma\).
We write \(\widehat c_{\sigma,k}(t)\) for the expansion coefficients obtained by solving Eq.~\eqref{eq:reduced-dynamics} and use a basis \(\phi_1,\ldots,\phi_r\) common to all inputs.
Let \(v_\sigma(y)\) be the function obtained by normalizing the approximate half-density \(\sum_{k=1}^r\widehat c_{\sigma,k}(t)\phi_k(y)\) in Eq.~\eqref{eq:dimensions}.
By definition, we have \(\|v_\sigma\|_2=1\).

For the real-valued observable \(g_i\), we denote the predicted mean corresponding to Eq.~\eqref{eq:true-mean-for-input} by \(\widehat\mu_{\sigma,i}\).
Following Eq.~\eqref{eq:model-mean}, we define the mean square \(\mathcal E\in[0,\infty)\) of the observables under the predicted density \(|v_\sigma|^2\) by
\begin{equation}\label{eq:sign-readout}
\begin{aligned}
\widehat\mu_{\sigma,i}&=\int_\Omega g_i(y)\,|v_\sigma(y)|^2\,\mathrm dy,\\
\mathcal E&=\frac{1}{s\,2^s}\sum_\sigma\sum_{i=1}^s
   \int_\Omega g_i(y)^2\,|v_\sigma(y)|^2\,\mathrm dy.
\end{aligned}
\end{equation}

When we reproduce the expectation values of the \(s\) observables within the error tolerance \(\varepsilon\) for the input assigned to each sign vector, Theorem~\ref{th3-2} below gives the relation among the number \(r\) of basis functions common to all inputs, the sign correlation \(C\) in Eq.~\eqref{eq:sign-correlation}, and the mean square \(\mathcal E\) in Eq.~\eqref{eq:sign-readout}.

\begin{theorem}[Average over all sign vectors and common dimension]\label{th3-2}
For the errors in the expectation values of all observables to satisfy \(\max_{\sigma,i}|\widehat\mu_{\sigma,i}-\mu_{\sigma,i}|\le\varepsilon\) for the assigned inputs, the number \(r\) of common basis functions must satisfy
\begin{equation}\label{eq:sign-dimension}
\mathcal E\log r\ \ge\ \frac{s}{2}\bigl(\max\{|C|-\varepsilon,0\}\bigr)^2.
\end{equation}
\end{theorem}

If, for each sign vector \(\sigma\), we can choose an input such that the expectation value of each observable \(g_i\) has the same sign as \(\sigma_i\) and is also large in absolute value, the sign correlation \(C\) in Eq.~\eqref{eq:sign-correlation} becomes large.
Thus, this sign correlation quantifies the variety of combinations of positive and negative signs attainable for the expectation values of the observables by varying the input, taking the magnitudes of the expectation values into account as well.

By Theorem~\ref{th3-2}, if \(|C|-\varepsilon\) is at least a positive constant independent of \(s\) and we keep \(\mathcal E\) bounded independently of \(s\), we can show that the required number of basis functions has an exponential lower bound in \(s\), irrespective of the form of the basis.

\begin{figure*}[t]
\centering
\includegraphics[width=\linewidth,type=pdftex,ext=.pdf,read=.pdf]{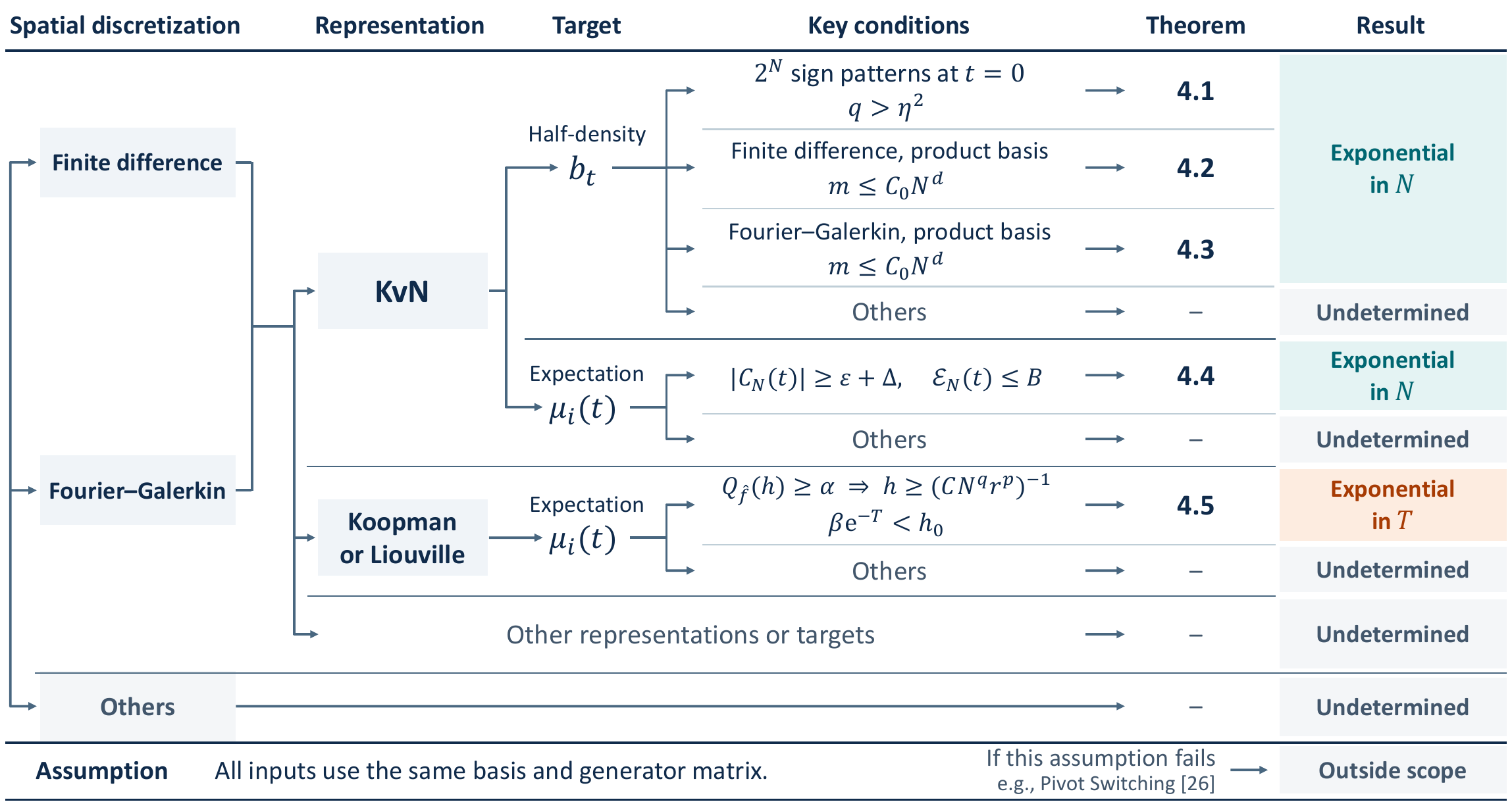}
\caption{Summary of the number of basis functions required to linearize the Allen--Cahn equation.
Under a wide range of conditions, the required number of basis functions grows at least exponentially with the number of variables \(N\) or the prediction horizon \(T\).}
\label{fig:acbranchflow}
\end{figure*}

\subsection{Number of basis functions needed to distinguish inputs}

We specify the state of the original system of \(N\) variables at time \(0\) by the single initial point \(x=(x_1,\ldots,x_N)\in\Omega\subseteq\mathbb R^N\) of Section~2.1.
We fix a function \(\xi:[0,1]\to\Omega\) that takes a real number \(a\in[0,1]\) as input and gives this initial point \(x=\xi(a)\).

We fix an observable \(g:\Omega\to\mathbb R\) and a time \(t\in[0,T]\).
Since the solution of the original system starting from the single initial point \(\xi(a)\) is \(\Phi_t(\xi(a))\), the true value of the observable is \(f(a)=g(\Phi_t(\xi(a)))\).
We assume that the true output \(f\) is bounded on the interval \([0,1]\).
Let \(\widehat f(a)\) be the predicted value given by a finite-dimensional linearized model common to all inputs.

For any input separation \(h\in(0,1]\), we freely choose one or more pairs of inputs \((a,b)\) for comparison from the set
\begin{equation}\label{eq:comparison-pairs}
\{(a,b)\in[0,1]^2:\ |a-b|=h\},
\end{equation}
and denote the set of chosen pairs by \(\mathcal D(h)\).

We fix a finite-dimensional linearized model and denote the number of its basis functions by \(r\).
We define the normalized difference between predicted values on \(\mathcal D(h)\) by
\begin{equation}\label{eq:input-resolution}
Q_{\widehat f}(h)=
\frac{\inf_{(a,b)\in\mathcal D(h)}|\widehat f(a)-\widehat f(b)|}{\|\widehat f\|_\infty}
\quad (0<\|\widehat f\|_\infty<\infty).
\end{equation}
Here we have \(\|\widehat f\|_\infty=\sup_{a\in[0,1]}|\widehat f(a)|\).

We consider the requirement that the absolute error between the predicted value \(\widehat f(a)\) and the true output \(f(a)\) be at most the error tolerance \(\varepsilon\geq0\) for all inputs \(a\in[0,1]\).
Here we define the constant \(\alpha\) by
\begin{equation}\label{eq:normalized-gap-threshold}
\alpha=\frac{\displaystyle\inf_{(a,b)\in\mathcal D(h)}|f(a)-f(b)|-2\varepsilon}{\|f\|_\infty+\varepsilon}
\qquad (\|f\|_\infty+\varepsilon>0).
\end{equation}

For the linearization methods under consideration, let \(\mathcal F_{N,r}\) be the class of prediction functions \(\widehat f\) that can be constructed using finite-dimensional linearized models with \(r\) basis functions.
This class may include prediction functions of models using different representations.

We define \(d_N(r)\) as the infimum of the input separations \(h'\) for which there exists at least one prediction function \(\widehat f\) in the class \(\mathcal F_{N,r}\) such that the normalized difference \(Q_{\widehat f}(h')\) between predicted values is at least \(\alpha\).
That is, we have
\begin{equation}\label{eq:resolution-class}
d_N(r)=\inf_{\substack{0<h'\le1\\ \widehat f\in\mathcal F_{N,r}}} h'
\qquad\text{s.t.}\quad Q_{\widehat f}(h')\ge\alpha.
\end{equation}

When a model with \(r\) basis functions keeps the prediction error at most \(\varepsilon\) for all inputs, Theorem~\ref{th3-3} below gives the relation between the input separation \(h\) and the infimum \(d_N(r)\) defined in Eq.~\eqref{eq:resolution-class}.

\begin{theorem}[Number of basis functions required to distinguish inputs]\label{th3-3}
For an input separation \(h\) such that \(\alpha>0\) in Eq.~\eqref{eq:normalized-gap-threshold}, if the prediction function \(\widehat f\in\mathcal F_{N,r}\) of a model with \(r\) basis functions achieves \(\sup_{a\in[0,1]}|\widehat f(a)-f(a)|\le\varepsilon\), then we have
\begin{equation}\label{eq:necessary-input-width}
d_N(r)\ \le\ h.
\end{equation}
\end{theorem}

For example, take the true output to be \(f(a)=a\) for \(a\in[0,1]\), set the error tolerance to \(\varepsilon=0.1\), and let the prediction function \(\widehat f\) be constant on each of \(r\) equal subintervals (one basis function per subinterval).
Using the separation \(h=0.24\) between inputs \(0\) and \(0.24\) in Eq.~\eqref{eq:normalized-gap-threshold}, we obtain \(\alpha=(0.24-2\times0.1)/(1+0.1)=2/55\).

In Eq.~\eqref{eq:resolution-class}, we fix this value of \(\alpha\) and vary the separation \(h'\) with \(\mathcal D(h')=\{(0,h')\}\).
For \(h'<1/r\), both inputs lie in the same subinterval and hence \(Q_{\widehat f}(h')=0\), so that \(d_1(r)\ge1/r\).
Combining this bound with Eq.~\eqref{eq:necessary-input-width} gives \(1/r\le d_1(r)\le0.24\), so at least five basis functions are required for a prediction function of this form to meet the error tolerance \(\varepsilon=0.1\).
This accuracy can be attained by returning the midpoint of each of the five equal subintervals.

\section{Application to the periodic Allen--Cahn equation}

In this section, we use the methods introduced in the preceding section to discuss the number of basis functions needed to solve the Allen--Cahn equation on a quantum computer by linearization.

The Allen--Cahn equation is a type of nonlinear reac\-tion--diffusion equation that describes such phenomena as interface motion in alloys~\citep{Allen79}.
In this section, we consider in particular the equation
\begin{equation}\label{eq:ac-continuum}
\frac{\partial u}{\partial t}
=\kappa\frac{\partial^2 u}{\partial x^2}+u-u^3,
\end{equation}
which describes the time evolution of the order parameter \(u(x,t)\) in one spatial dimension.
Here \(x\) is the position, \(t\) is the time, and \(\kappa>0\) is the diffusion coefficient.
For a spatially uniform field, \(u=-1\) and \(u=1\) are stable equilibria representing different phases.

We take the interval \(0\le x<L\) of length \(L\) as the spatial domain and impose the periodic boundary condition \(u(x+L,t)=u(x,t)\).
We set the initial condition to \(u(x,0)=u_0(x)\) using an initial field \(u_0(x)\) of period \(L\).
We discretize this equation in space by the finite difference method and by the Fourier--Galerkin method.

In the finite difference method, we divide one period into \(N\) equal parts and take the grid spacing to be \(h_{\rm grid}=L/N\) and the grid points to be \(x_i=(i-1)h_{\rm grid}\) (\(i=1,\ldots,N\)).
Denoting the approximate value at each grid point by \(U_i(t)\) and approximating the second spatial derivative in Eq.~\eqref{eq:ac-continuum} by a centered finite difference, we obtain
\begin{equation}\label{eq:ac-grid-difference}
\frac{\mathrm dU_i}{\mathrm dt}
=\gamma(U_{i-1}-2U_i+U_{i+1})+U_i-U_i^3,
\qquad \gamma=\frac{\kappa}{h_{\rm grid}^2}.
\end{equation}
By the periodic boundary condition, we set \(U_0=U_N\) and \(U_{N+1}=U_1\).

In the Fourier--Galerkin method, we take the maximum order to be \(K=\lfloor N/2\rfloor\) and use the amplitudes of the constant mode and the cosine and sine modes of orders \(n=1,\ldots,K\) as the variables of the discretized system.
For even \(N=2K\), the sine of order \(K\) vanishes at all grid points, so we take only the cosine at this order.
We denote the amplitude of the constant mode by \(z_1(t)\) and those of the cosine and sine modes of order \(n\) by \(z_{2n}(t)\) and \(z_{2n+1}(t)\), respectively.
We set the wavenumber \(q_\ell\) of mode \(\ell\) to \(0\) for the constant mode and to \(2\pi n/L\) for a mode of order \(n\).

Applying the Fourier--Galerkin method to Eq.~\eqref{eq:ac-continuum}, we find that the evolution equation for each amplitude is
\begin{equation}\label{eq:ac-fourier-galerkin}
\frac{\mathrm d z_\ell}{\mathrm d t}
=(1-\kappa q_\ell^2)z_\ell-\sum_{p,q,s=1}^{N} C_{\ell pqs}\,z_p z_q z_s,
\qquad \ell=1,\ldots,N.
\end{equation}
Here \(C_{\ell pqs}\) is a constant determined by
\begin{equation}\label{eq:ac-fourier-cubic}
C_{\ell pqs}=
\frac{\displaystyle\int_0^L \chi_\ell(x)\chi_p(x)\chi_q(x)\chi_s(x)\,\mathrm dx}
     {\displaystyle N\int_0^L\chi_\ell(x)^2\,\mathrm dx}.
\end{equation}
We write mode \(\ell\) as \(\chi_\ell(x)/\sqrt N\), with the modes taken to be orthonormal on the grid, and set \(\chi_1(x)=1\), \(\chi_{2n}(x)=\sqrt{2}\cos(q_{2n}x)\), and \(\chi_{2n+1}(x)=\sqrt{2}\sin(q_{2n+1}x)\).
For even \(N=2K\), we take \(\chi_N(x)=\cos(q_Nx)\) for the highest-order cosine mode.

By applying the theorems of Section~3 to the two systems of ordinary differential equations obtained by these spatial discretizations, we examine the number of basis functions needed to reproduce the time evolution with the prescribed accuracy.
To examine how the required number of basis functions depends on the number \(N\) of variables, we keep the grid spacing \(h_{\rm grid}\) fixed and take the domain length \(L\) to be proportional to \(N\), setting \(L=Nh_{\rm grid}\) (we adopt this setting for both the finite difference method and the Fourier--Galerkin method).

Figure~\ref{fig:acbranchflow} shows the conditions under which we obtain exponential lower bounds on the number of basis functions.

\subsection{Reproduction of the entire half-density in the KvN representation}

Consider the KvN representation.
We represent the initial density \(\rho_0\) by a half-density \(b_0\) (\(|b_0|^2=\rho_0\)) and approximate the half-density \(b_t\) at time \(t>0\) with an error of at most \(\delta\).

For a real number \(u\), we define the sign function \(\operatorname{sgn}(u)\) to be \(-1\) if \(u<0\), \(0\) if \(u=0\), and \(+1\) if \(u>0\).
The sign pattern of the vector \(U=(U_1,\ldots,U_N)\) of values at the grid points is \(\sigma(U)=(\operatorname{sgn}(U_1),\ldots,\operatorname{sgn}(U_N))\in\{-1,0,+1\}^N\).
For a vector \(\tau\in\{-1,+1\}^N\) of positive and negative signs, we define the corresponding region in the space of \(U\) by
\begin{equation}\label{eq:physical-sign-region}
\begin{aligned}
\Omega_\tau&=\{U:\sigma(U)=\tau\}\\
&=\{U\in\mathbb R^N:\ \tau_iU_i>0\ \ (i=1,\ldots,N)\}.
\end{aligned}
\end{equation}

In the Fourier--Galerkin method, we denote the orthonormal \(N\)-point real discrete Fourier transform matrix by \(\mathsf F_N\) and write \(z=\mathsf F_N U\).
We recover the values at the grid points by the inverse transform \(U=\mathsf F_N^{-1}z\) (\((\mathsf F_N^{-1})_{i\ell}=\chi_\ell(x_i)/\sqrt N\)).
Their sign pattern is \(\sigma(\mathsf F_N^{-1}z)\), and the region in coefficient space corresponding to the sign vector \(\tau\) is \(\{z:\sigma(\mathsf F_N^{-1}z)=\tau\}\).

Since the sign specified at each grid point is either positive or negative, there are \(2^N\) possible sign vectors \(\tau\) for \(N\) points.
We denote the initial half-density corresponding to the sign vector \(\tau\) by \(b_\tau\) and its approximating function by \(v_\tau\).
Setting \(t=0\) in Eq.~\eqref{eq:dimensions}, we have \(v_\tau=\sum_{k=1}^r\widehat c_{\tau,k}(0)\phi_k\).
The basis \(\phi_1,\ldots,\phi_r\) and the space \(V\) it spans are common to all sign vectors, and we can choose the initial coefficients \(\widehat c_{\tau,k}(0)\) separately for each sign vector.

By regarding the input index and the state variables as two groups of variables and applying Theorem~\ref{th3-1}, we obtain the following lower bound.

\begin{theorem}[Initial half-densities for all combinations of positive and negative signs]\label{th4-1}
We use the finite difference method or the Fourier--Galerkin method and, for an error tolerance \(\eta\ge0\) for the initial half-density, choose a constant \(q\) such that \(\eta^2<q\le1\).
For any choice of initial half-densities \(b_\tau\) such that, for each sign vector \(\tau\), the probability that \(U\) lies in \(\Omega_\tau\) is at least \(q\), a necessary condition for satisfying \(\max_\tau\|b_\tau-v_\tau\|_2\le\eta\) in a common \(r\)-dimensional space \(V\) is
\begin{equation}\label{eq:ac-initial-dimension}
r\ \ge\ 2^N\left(\sqrt{q(1-\eta^2)}-\eta\sqrt{1-q}\right)^2.
\end{equation}
\end{theorem}

By Theorem~\ref{th4-1}, even if the lower bound on the probability assigned to each region corresponding to a sign vector is an arbitrarily small positive constant, the number of common basis functions needed to approximate all \(2^N\) initial half-densities with a sufficiently small error tolerance grows at least exponentially in the number \(N\) of variables after discretization.

Next, we consider the time evolution of a single initial half-density in the finite difference system.
For the variable \(U_i\) at each grid point \(i\), we choose square-integrable univariate functions \(f_{i,k}(U_i)\) and define the \(r\) basis functions \(\{\phi_k(U)\}_{k=1}^r\) used in the finite-dimensional linearized model by
\begin{equation}\label{eq:ac-grouped-product}
\phi_k(U)=\prod_{i=1}^{N}f_{i,k}(U_i),
\qquad k=1,\ldots,r.
\end{equation}
Here, for each \(i\), the functions \(\{f_{i,k}(U_i)\}_{k=1}^{r}\) need not form an orthonormal system.

Suppose that we can approximate the initial half-density \(b_0\) with an error of at most \(\eta\) by a linear combination of \(m\) of these \(r\) basis functions.
Starting from this initial state \(v(0)\), we evolve the \(r\) expansion coefficients \(\{\widehat c_k(t)\}_{k=1}^{r}\) according to Eq.~\eqref{eq:reduced-dynamics}.
Suppose that, at time \(t_*>0\), the solution \(v(t_*)\) of the finite-dimensional linearized model reproduces the true half-density \(b_{t_*}\) with an error of at most \(\delta\).
Then Theorem~\ref{th3-1} gives the following lower bound on the required number \(r\) of basis functions.

\begin{theorem}[Time evolution for a single input in the finite difference method]\label{th4-2}
Let \(\gamma>0\), \(t_*>0\), \(\eta,\delta\ge0\), \(C_0>0\), and \(d\) be constants, and assume \(\eta^2+\delta^2<1\).
For \(N\ge4\) grid points, we construct a finite-dimensional linearized model with the \(r\) basis functions in Eq.~\eqref{eq:ac-grouped-product}.
For the initial half-density \(b_0\) (\(\|b_0\|_2=1\)), we initialize the model with a linear combination \(v(0)\) of \(m\le C_0N^d\) of these basis functions such that \(\|b_0-v(0)\|_2\le\eta\).

If the approximate solution \(v(t_*)\) obtained from this initial state by the finite-dimensional linearized model satisfies the error bound \(\|b_{t_*}-v(t_*)\|_2\le\delta\) with respect to the true solution \(b_{t_*}\), then there exist constants \(C_1,c>0\) independent of \(N\), the input, and the choice of basis such that, for all \(N\ge4\), the number \(r\) of basis functions used for the time evolution must satisfy
\begin{equation}\label{eq:ac-grid-evolution-rank}
r\ \ge\ C_1 e^{cN}.
\end{equation}
\end{theorem}

Theorem~\ref{th4-2} shows that for basis functions of the form in Eq.~\eqref{eq:ac-grouped-product}, even if polynomially many basis functions suffice to approximate a single initial half-density, the number \(r\) needed to reproduce the half-density at a fixed time \(t_*>0\) with the prescribed accuracy grows at least exponentially in the number \(N\) of grid points.
In the proof, we divided the grid points into two sets, expressed each basis function in the form of the product \(f_k(a)h_k(b)\) in Eq.~\eqref{eq:product-sum}, and used Theorem~\ref{th3-1} to bound the error of approximation with \(r\) basis functions from below.

Next, we consider the time evolution of a single initial half-density for the system discretized by the Fourier--Galerkin method.
For each real Fourier coefficient \(z_\ell\) in Eq.~\eqref{eq:ac-fourier-galerkin}, we likewise use square-integrable univariate functions \(f_{\ell,k}(z_\ell)\) to define the \(r\) basis functions \(\{\phi_k(z)\}_{k=1}^r\) by
\begin{equation}\label{eq:ac-fourier-basis-product}
\phi_k(z)=\prod_{\ell=1}^{N}f_{\ell,k}(z_\ell),
\qquad k=1,\ldots,r.
\end{equation}
Here, for each \(\ell\), the functions \(\{f_{\ell,k}(z_\ell)\}_{k=1}^{r}\) need not form an orthonormal system.

For the field represented by the coefficients \(z_\ell\) in Eq.~\eqref{eq:ac-fourier-galerkin}, let \(S(z)\) be the sum over all orders of the amplitude obtained by combining the cosine and sine of the same order, plus the absolute value of the constant component.
Let \(B(z)\) be the spatial root mean square obtained by squaring this field and retaining only the nonconstant modes used in the calculation.
By Eq.~\eqref{eq:ac-fourier-cubic}, these quantities are given by
\begin{equation}\label{eq:ac-fourier-coefficient-tests}
\begin{aligned}
S(z)&=\frac{|z_1|}{\sqrt N}
 +\sum_{n=1}^{K}\sqrt{2\sum_{\ell:\,q_\ell=2\pi n/L}C_{1\ell\ell1}\,z_\ell^2},\\
B(z)&=\sqrt{N\sum_{\ell=2}^{N}C_{1\ell\ell1}
 \left(\sum_{p,q=1}^{N}C_{\ell pq1}\,z_pz_q\right)^2}.
\end{aligned}
\end{equation}

\begin{theorem}[Time evolution for a single input in the Fourier--Galerkin method]\label{th4-3}
For the periodic Allen--Cahn system in Eq.~\eqref{eq:ac-fourier-galerkin}, we take the diffusion coefficient \(\kappa>0\), the grid spacing \(h_{\rm grid}>0\), and the prediction horizon \(T>0\) to be constants and set \(N\ge2\), \(L=Nh_{\rm grid}\), and \(K=\lfloor N/2\rfloor\).
Using the \(r\) basis functions in Eq.~\eqref{eq:ac-fourier-basis-product}, we construct a finite-dimensional linearized model common to all inputs.

Let the error tolerances at the initial time and after time evolution be \(\eta,\delta\ge0\), respectively.
For constants \(M,\beta>0\) and \(\eta^2+\delta^2<p\le1\), consider any initial half-density \(b_0\) (\(\|b_0\|_2=1\)) satisfying
\begin{equation}\label{eq:ac-fourier-input-variation}
\int_{\{z\in\mathbb R^N:\ S(z)\le M,\ B(z)\ge\beta\}}
       |b_0(z)|^2\,\mathrm dz\ \ge\ p.
\end{equation}

Let \(C_0>0,\ d\ge0\) be constants independent of \(N\).
We initialize the model with a linear combination \(v(0)\) of \mbox{\(m\le C_0N^d\)} of these \(r\) basis functions such that \(\|b_0-v(0)\|_2\le\eta\).

If the approximate solution \(v(t)\) obtained from this initial state by the finite-dimensional linearized model satisfies \(\sup_{0\le t\le T}\|b_t-v(t)\|_2\le\delta\) with respect to the true half-density \(b_t\), then there exist constants \(C_2,c>0\) independent of \(N\), the input, and the choice of basis such that the number \(r\) of basis functions used for the time evolution must satisfy
\begin{equation}\label{eq:ac-fourier-evolution-rank}
r\ \ge\ C_2 e^{cN}.
\end{equation}
\end{theorem}

As we decrease the error tolerances \(\eta,\delta\), the range of initial half-densities \(b_0\) for which we can choose \(p\) satisfying Eq.~\eqref{eq:ac-fourier-input-variation} widens, and in the limit it includes every \(b_0\) that assigns even a small positive probability to the region of integration.
Theorem~\ref{th4-3} shows that for basis functions of the form in Eq.~\eqref{eq:ac-fourier-basis-product}, even if polynomially many basis functions suffice to initialize \(b_0\) satisfying this condition with the same \(M,\beta,p\) for all \(N\), the number \(r\) needed to reproduce the time evolution over the entire interval \([0,T]\) with the prescribed accuracy grows at least exponentially in the number \(N\) of grid points.
In the proof, we estimated the strength of the coupling between different Fourier modes from Eq.~\eqref{eq:ac-fourier-input-variation} and used Theorem~\ref{th3-1} to bound the error of approximation with \(r\) basis functions from below.

\subsection{Reproduction of the expectation value at each grid point in the KvN representation}

Using the KvN representation, we predict, for each grid point \(x_i\) in physical space, only the expectation value of the order parameter at a specified time \(t\).
In the finite difference method, the order parameter \(U_i(t)\) at the grid point \(x_i\) is a variable of the discretized system in Eq.~\eqref{eq:ac-grid-difference}.
In the Fourier--Galerkin method, we recover the value at the grid point \(x_i\) as \(U_i(t)=(\mathsf F_N^{-1}z(t))_i\) from the real Fourier coefficients \(z(t)\) evolving according to Eq.~\eqref{eq:ac-fourier-galerkin}.

For each initial condition, let \(\mu_i(t)=\mathbb E[U_i(t)]\) be the true expectation value at grid point \(i\) and \(\widehat\mu_i(t)\) the value predicted by the finite-dimensional linearized model using Eq.~\eqref{eq:model-mean}.
When calculating \(\widehat\mu_i(t)\) by the Fourier--Galerkin method, we use component \(i\) of the inverse Fourier transform, \((\mathsf F_N^{-1}z)_i\), as the observable in Eq.~\eqref{eq:model-mean}.
Let the error tolerance be \(\varepsilon\ge0\).
Using a basis and a time-evolution matrix common to all inputs, we examine the number \(r\) of basis functions needed to satisfy \(\max_{1\le i\le N}|\widehat\mu_i(t)-\mu_i(t)|\le\varepsilon\) for every input.

To apply Theorem~\ref{th3-2}, let \(\sigma=(\sigma_1,\ldots,\sigma_N)\in\{-1,1\}^N\) be the vector of signs by which we multiply the expectation values at the respective grid points in physical space.
For each sign vector, we choose one input to evaluate the sum \(\sum_{i=1}^N\sigma_i\mu_i(t)\).
We may use the same input for more than one sign vector.
We denote the true expectation value at grid point \(i\) for the chosen input by \(\mu_{\sigma,i}(t)\).

Let \(g_i\) be the observable used to read out the order parameter at grid point \(i\), and denote by \(\widehat{\mathbb E}_{\sigma,t}[g_i^2]\) the expectation value of \(g_i^2\) calculated from the approximate solution of the finite-dimensional linearized model for that input using Eq.~\eqref{eq:model-mean}.
We define the sign correlation \(C_N(t)\) of the true expectation values and the mean square \(\mathcal E_N(t)\) in the finite-dimensional model by
\begin{equation}\label{eq:ac-mean-witness}
\begin{aligned}
C_N(t)&=\frac{1}{N2^N}\sum_{\sigma\in\{-1,1\}^N}
  \sum_{i=1}^N\sigma_i\,\mu_{\sigma,i}(t),\\[3pt]
\mathcal E_N(t)&=\frac{1}{N2^N}\sum_{\sigma\in\{-1,1\}^N}
  \sum_{i=1}^N\widehat{\mathbb E}_{\sigma,t}[g_i^2].
\end{aligned}
\end{equation}

Since there is one observable \(g_i\) to be predicted for each of the \(N\) grid points, the number of observables in Theorem~\ref{th3-2} is \(s=N\).
The same theorem gives the following lower bound on the number of basis functions needed to reproduce the expectation values at all grid points simultaneously.

\begin{theorem}[Number of basis functions needed to reproduce the expectation value at each grid point]\label{th4-4}
Consider the Allen--Cahn equation discretized by the finite difference method or the Fourier--Galerkin method.
Suppose that we can choose the inputs so that \(|C_N(t)|\ge\varepsilon+\Delta\) and \(\mathcal E_N(t)\le B\) hold at the specified time \(t\) for constants \(\Delta,B>0\) independent of \(N\).
To reproduce the expectation value at each grid point with an error of at most \(\varepsilon\) for all inputs under consideration, the number \(r\) of common basis functions must satisfy
\begin{equation}\label{eq:ac-mean-dimension}
r\ \ge\ \exp\!\left(\frac{N\Delta^2}{2B}\right).
\end{equation}
\end{theorem}

For both the finite difference method and the Fourier--Galerkin method, the exponential lower bound in Theorem~\ref{th4-4} holds for a wide class of models that read out the value at each grid point directly to obtain its expectation value.
For example, the number of basis functions needed to reproduce the expectation value at each grid point grows at least exponentially in \(N\), whether we truncate products of standard Hermite functions by total degree (the sum of the degrees in the individual variables)~\citep{Higuchi25}, freely choose a basis from products of Hermite functions of total degree at most a constant times \(N\), or choose arbitrary products from a Gaussian-weighted Fourier basis of fixed width (Eq.~\eqref{eq:num-weighted-fourier}).

If all observables take values in a fixed range independent of \(N\), this range gives an upper bound on the mean square \(\mathcal E_N(t)\).
In this case, if we can choose inputs satisfying the condition on the sign correlation, the exponential lower bound in Theorem~\ref{th4-4} holds for any basis.

\subsection{Long-time prediction in the Koopman and Liouville representations}

Using the Koopman or Liouville representation, we predict the expectation value \(\mathbb E[U_i(t)]\) (\(i=1,\ldots,N\)) at each grid point at all times in the interval \([0,T]\) when the vector \(U(0)\) of initial values at the grid points follows an arbitrary distribution on \([-1,1]^N\).
In either representation, we use a finite-dimensional linearized model common to all inputs and read out each expectation value as a linear function of the expansion coefficients according to Eq.~\eqref{eq:model-mean}.

These inputs include distributions that assign probability \(1\) to an initial state \(U(0)=(u_0,\ldots,u_0)\) with the same value \(u_0\) at all grid points.
In this case, the expectation value at grid point \(i\) is equal to the solution \(U_i(t)\) obtained from this initial state.
In the discretization by the finite difference method (Eq.~\eqref{eq:ac-grid-difference}), the values at adjacent grid points are then equal and the diffusion term vanishes.
Also, in the discretization by the Fourier--Galerkin method (Eq.~\eqref{eq:ac-fourier-galerkin}), only the constant mode evolves because the cube of a constant field is constant.
Thus, the value at every grid point obeys \(\mathrm du/\mathrm dt=u-u^3\) with \(u(0)=u_0\), and the mean at time \(T\) is given by
\begin{equation}\label{eq:ac-uniform-flow}
f_T(u_0)=\frac{u_0e^T}{\sqrt{1+(e^{2T}-1)u_0^2}}.
\end{equation}

Let the error tolerance be \(0<\varepsilon<1\) and choose \(\beta>0\) such that \(\Delta=2\beta/\sqrt{1+\beta^2}>2\varepsilon\).
When \(\beta e^{-T}\le1\), the separation \(h_T\) between the two initial values \(u_\pm=\pm\beta e^{-T}\) and the difference between the true means at time \(T\) are given by
\begin{equation}\label{eq:ac-close-inputs}
\begin{aligned}
h_T&=u_+-u_-=2\beta e^{-T},\\
f_T(u_+)-f_T(u_-)&=\frac{2\beta}{\sqrt{1+\beta^2(1-e^{-2T})}}\ \ge\ \Delta.
\end{aligned}
\end{equation}

In accordance with Section~3.3, we express the initial value in terms of \(a=(u_0+1)/2\in[0,1]\).
We choose one grid point and write \(f(a)=f_T(2a-1)\) for the true mean at time \(T\) and \(\widehat f(a)\) for the mean predicted by the model.
Taking \(\mathcal D(h)=\{((1-h)/2,(1+h)/2)\}\) as the set of pairs to be compared at separation \(h\), we find that the separation between the values of \(a\) corresponding to the two inputs in Eq.~\eqref{eq:ac-close-inputs} is \(h=h_T/2=\beta e^{-T}\).

The difference between the true means for these two inputs is at least \(\Delta\), and Eq.~\eqref{eq:ac-uniform-flow} gives \(\|f\|_\infty=1\).
Thus, to keep the error at most \(\varepsilon\) for all inputs, the normalized difference \(Q_{\widehat f}(h)\) between predicted means in Eq.~\eqref{eq:input-resolution} must be at least \((\Delta-2\varepsilon)/(1+\varepsilon)\).
Using the infimum of the input separations at which the required normalized difference can be reached or exceeded, we obtain the following result from Theorem~\ref{th3-3}.

\begin{theorem}[Number of basis functions required for long-time prediction]\label{th4-5}
We use the finite difference method or the Fourier--Galerkin method and take \(C>0,\ p>0,\ q\ge0,\ 0<h_0\le1\) to be constants independent of \(N,r,T\).
Suppose that, for any number \(r\) of basis functions, every prediction function \(\widehat f\in\mathcal F_{N,r}\) given by the linearization method under consideration and normalizable as in Eq.~\eqref{eq:input-resolution} satisfies, for \(0<h\le h_0\), the implication
\begin{equation}\label{eq:ac-resolution-class}
Q_{\widehat f}(h)\ge\frac{\Delta-2\varepsilon}{1+\varepsilon}
\quad\Longrightarrow\quad
h\ge\frac1{CN^q r^p}.
\end{equation}

When \(\beta e^{-T}<h_0\), reproducing the expectation value at each grid point with an error of at most \(\varepsilon\) at all times in the interval \([0,T]\) for every initial distribution requires that the number \(r\) of common basis functions satisfy
\begin{equation}\label{eq:ac-long-time-rank}
r\ \ge\ c_\varepsilon N^{-q/p}e^{T/p},
\qquad c_\varepsilon=(C\beta)^{-1/p}.
\end{equation}
\end{theorem}

For example, in the Koopman representation, we consider the Carleman method, which truncates monomials by total degree, and the method of projecting \(F\cdot\nabla g\) onto the space spanned by products of Hermite polynomials so that the total degree does not increase.
For either method, if each observable \(g_i\) representing the order parameter at grid point \(i\) can be expressed exactly as a linear combination of the selected basis functions, Eq.~\eqref{eq:ac-resolution-class} holds with \(p=1,\ q=0\) (Eqs.~\eqref{eq:proof-ac-polynomial}--\eqref{eq:proof-bernstein-width} in the Supplementary Information).
By Theorem~\ref{th4-5}, for a prediction horizon \(T\), the number of basis functions required by these methods satisfies \(r\ge c_\varepsilon e^T\).
If we extend \(T\) in proportion to \(N\) in accordance with the domain length, the required number of basis functions is also at least exponential in \(N\).

\section{Numerical experiments on the periodic Allen--Cahn equation}\label{sec:numerics}

In this section, we present numerical experiments using finite-dimensional linearized models of the Allen--Cahn equation introduced in Section~4.
We applied four linearization methods, including methods frequently used in previous studies, to both the finite difference and Fourier--Galerkin discretizations, and we present the results of the numerical simulations here.
All numerical computations were carried out on a classical computer.

\subsection{Parameter settings and numerical computation of the reference solution}

We solved the nonlinear evolution equation in \(N\) variables given by Eq.~\eqref{eq:ac-grid-difference} for the finite difference method and by Eq.~\eqref{eq:ac-fourier-galerkin} for the Fourier--Galerkin method.
We set the length of the system subject to periodic boundary conditions to \(L=16\) and carried out the computation up to \(T=10\).

For the finite difference method, we placed \(N=16\) grid points at a spacing of \(h_{\mathrm{grid}}=1\) and drew samples such that the initial value at grid point \(i\) was \(U_i(0)=a_i+\xi_i\).
Here, \(a_i\) is a constant, and \(\xi_1,\ldots,\xi_N\) are mutually independent random variables uniformly distributed on the interval \([-0.001,0.001]\).
This specifies the probability density of the initial values.
The two combinations of the constants \(a_i\) and the coefficient \(\kappa\) of the Allen--Cahn equation were
\begin{equation}\label{eq:num-inputs}
\begin{array}{lll}
\text{Case~1:} & \kappa=0.5, &
 a_i=\begin{cases}+0.1 &(i\le 8),\\-0.1 &(i>8),\end{cases}\\[1.6em]
\text{Case~2:} & \kappa=2, &
 a_i=\begin{cases}+0.8 &(i\le4),\\-0.8 &(i>4)\end{cases}.
\end{array}
\end{equation}
For the Fourier--Galerkin method, we likewise set \(N=16\) and took as the initial state the discrete Fourier transform \(z(0)=\mathsf F_N U(0)\) of the initial values \(U(0)\) for the finite difference method.

Starting from these initial conditions, we numerically integrated Eqs.~\eqref{eq:ac-grid-difference} and~\eqref{eq:ac-fourier-galerkin} for each sample by the DOP853 method~\citep{Hairer93}.
We used 512 samples for each case and computed the sample mean \(\mu_i^{\mathrm{ref}}(t)\) of the value \(U_i(t)\) at each grid point at time \(t\).
For the Fourier--Galerkin method, we took the mean using \(U_i(t)=(\mathsf F_N^{-1}z(t))_i\).
We used this sample mean as the reference solution for the expectation value at each grid point.

\subsection{Linearization methods}

We adopted four linearization methods for the numerical examples.
First, for the numerical examples using the KvN representation, we considered two cases, one using a Hermite basis for each variable and the other using a Gaussian-weighted Fourier basis for each variable.

In what follows, the variable \(y=(y_1,\ldots,y_N)\) denotes \(U\) for the finite difference method and \(z\) for the Fourier--Galerkin method, and \(d\) denotes the truncation degree for each method.
We define the observable \(g_i\) (\(i=1,\ldots,N\)) representing the order parameter at grid point \(i\) by \(g_i(U)=U_i\) for the finite difference method and by \(g_i(z)=(\mathsf F_N^{-1}z)_i\) for the Fourier--Galerkin method.

We used the same Gaussian function \(q_\sigma(s)=e^{-(s/\sigma)^2}/(\sqrt{\pi}\,\sigma)\) for the Hermite basis and the Gaussian-weighted Fourier basis and set its width to \(\sigma=0.5\).
For the Hermite basis, the basis functions of \(N\) variables are given by
\begin{equation}\label{eq:num-hermite-basis}
\begin{gathered}
\phi^{\mathrm H}_{\boldsymbol n}(y)
 =\prod_{j=1}^{N}
   \frac{\sqrt{q_\sigma(y_j)}\,H_{n_j}(y_j/\sigma)}{\sqrt{2^{n_j}n_j!}},\\
n_j=0,1,\ldots,\quad \sum_{j=1}^{N}n_j\le d.
\end{gathered}
\end{equation}
Here, \(H_n(s)=(-1)^n e^{s^2}\frac{\mathrm d^n}{\mathrm ds^n}e^{-s^2}\) is the Hermite polynomial.
For the Gaussian-weighted Fourier basis, we set
\begin{equation}\label{eq:num-weighted-fourier}
\begin{gathered}
\phi^{\mathrm F}_{\boldsymbol k}(y)
 =\prod_{j=1}^{N}\left[\sqrt{q_\sigma(y_j)}
   \exp\!\left(2\pi\mathrm i k_j\int_{-\infty}^{y_j}q_\sigma(s)\,\mathrm ds\right)\right],\\
k_j\in\mathbb Z,\quad \sum_{j=1}^{N}|k_j|\le d.
\end{gathered}
\end{equation}

The basis functions in Eqs.~\eqref{eq:num-hermite-basis} and~\eqref{eq:num-weighted-fourier} are indexed by the vectors \(\boldsymbol n\) and \(\boldsymbol k\), respectively.
For each method, we reindex the basis functions satisfying the truncation criterion by integers and denote them by \(\phi_1,\ldots,\phi_r\).
We then have \(r=\binom{N+d}{N}\) for the Hermite basis and \(r=\sum_{j=0}^{\min(N,d)}2^j\binom{N}{j}\binom{d}{j}\) for the Gaussian-weighted Fourier basis.
Here, \(j\) is the number of nonzero components of \(\boldsymbol k\).
Thus, for a fixed truncation degree \(d\), the number \(r\) of basis functions for either basis is a polynomial of degree \(d\) in the number of variables \(N\).

For any \(b\in L^2(\mathbb R^N)\), we define the orthogonal projection \(P_r\) onto the space spanned by these orthonormal basis functions by
\begin{equation}\label{eq:num-kvn-projection}
(P_r b)(y)=\sum_{\ell=1}^{r}\langle\phi_\ell,b\rangle\,\phi_\ell(y).
\end{equation}
Here, \(\langle\cdot,\cdot\rangle\) denotes the inner product in \(L^2(\mathbb R^N)\).
We projected the initial half-density \(b_0=\sqrt{\rho_0}\) using this equation and took the normalized projection \(v(0)=P_r b_0/\|P_r b_0\|_2\) as the initial state of the finite-dimensional linearized model.

To evolve this initial state, we construct the generator matrix \(A\) (Eq.~\eqref{eq:reduced-dynamics}) of the finite-dimensional linearized model as follows.
When we apply the KvN generator to the basis function \(\phi_m\) and project the result using Eq.~\eqref{eq:num-kvn-projection}, the coefficient of \(\phi_\ell\) gives the entry in row \(\ell\) and column \(m\) of \(A\).
Thus, we obtain
\begin{equation}\label{eq:num-kvn-generator}
\begin{gathered}
A_{\ell m}
 =\left\langle\phi_\ell,\,-F\cdot\nabla_y\phi_m
       -\frac12(\nabla_y\cdot F)\phi_m\right\rangle,\\
1\le\ell,m\le r.
\end{gathered}
\end{equation}
Here, \(F(y)\) denotes the right-hand side of Eq.~\eqref{eq:ac-grid-difference} for the finite difference method and that of Eq.~\eqref{eq:ac-fourier-galerkin} for the Fourier--Galerkin method.
For either basis, integration by parts gives \(A_{\ell m}=-\overline{A_{m\ell}}\) since the boundary terms at infinity vanish.
Hence, \(e^{tA}\) is unitary and \(\|v(t)\|_2=1\) is maintained.

Using this generator matrix \(A\) and the initial coefficients \(\widehat c_\ell(0)=\langle\phi_\ell,v(0)\rangle\), we obtained the expansion coefficients at time \(t\) from \(\widehat c(t)=e^{tA}\widehat c(0)\).
The approximate solution for the half-density at time \(t\) is then \(v(t,y)=\sum_{\ell=1}^{r}\widehat c_\ell(t)\phi_\ell(y)\).
Substituting this into Eq.~\eqref{eq:model-mean}, we obtain the predicted expectation value of the order parameter at grid point \(i\) as
\begin{equation}\label{eq:num-kvn-mean}
\begin{aligned}
\widehat\mu_i(t)&=\int_{\mathbb R^N}g_i(y)\,|v(t,y)|^2\,\mathrm dy\\
&=\sum_{\ell,m=1}^{r}\overline{\widehat c_\ell(t)}\,
      \langle\phi_\ell,g_i\phi_m\rangle\,\widehat c_m(t).
\end{aligned}
\end{equation}

As a numerical example using the Koopman representation, we adopted Carleman linearization, which uses monomials as basis functions~\citep{Liu21,Liu23}.
As basis functions, we use all monomials of the form
\begin{equation}\label{eq:num-monomial-basis}
p_\alpha(y)=\prod_{j=1}^{N}y_j^{\alpha_j},
\end{equation}
where the indices satisfy \(\sum_{j=1}^{N}\alpha_j\le d\).
We reindex them by integers and denote them by \(\phi_1,\ldots,\phi_r\).
Here, the number of basis functions is \(r=\binom{N+d}{d}\).
Thus, for a fixed truncation degree \(d\), the number \(r\) of basis functions is a polynomial of degree \(d\) in the number of variables \(N\).

In the Koopman representation, we consider the time evolution of the observable \(g_i\) at each grid point separately.
Using the basis functions \(\phi_1,\ldots,\phi_r\), we approximate the observable at time \(t\) as
\begin{equation}\label{eq:num-koopman-expansion}
g_i(\Phi_t(y))\approx\sum_{\ell=1}^{r}\widehat c_\ell^{(i)}(t)\phi_\ell(y),
\end{equation}
and we compute the time evolution of the expansion coefficients \(\widehat c_\ell^{(i)}(t)\) using Eq.~\eqref{eq:reduced-dynamics}.

We obtain the initial values \(\widehat c_\ell^{(i)}(0)\) of the expansion coefficients by setting \(t=0\) in Eq.~\eqref{eq:num-koopman-expansion} and equating the coefficients of the monomials on both sides.
For the finite difference method, since \(g_i(U)=U_i\), we have
\begin{equation}\label{eq:num-koopman-initial-fd}
\widehat c_\ell^{(i)}(0)=
 \begin{cases}
  1 & \phi_\ell(U)\equiv U_i,\\
  0 & \text{otherwise}
 \end{cases}.
\end{equation}

For the Fourier--Galerkin method, since \(g_i(z)=\sum_{j=1}^{N}(\mathsf F_N^{-1})_{ij}z_j\), we have
\begin{equation}\label{eq:num-koopman-initial-fg}
\widehat c_\ell^{(i)}(0)=
 \begin{cases}
  (\mathsf F_N^{-1})_{ij} & \phi_\ell(z)\equiv z_j \quad (j=1,\ldots,N),\\
  0 & \text{otherwise}
 \end{cases}.
\end{equation}

To evolve this initial state, we construct the generator matrix \(A\) (Eq.~\eqref{eq:reduced-dynamics}) of the finite-dimensional linearized model as follows.
Applying the Koopman generator \(F\cdot\nabla_y\) to the basis function \(\phi_m\) and expanding the result in monomials, we obtain
\begin{equation}\label{eq:num-koopman-generator}
F(y)\cdot\nabla_y\phi_m(y)
 =\sum_{k=1}^{r}A_{km}\phi_k(y)+R_m(y).
\end{equation}
Here, \(R_m(y)\) is a sum of monomials of total degree greater than \(d\).
For \(F\), we use the right-hand side of Eq.~\eqref{eq:ac-grid-difference} for the finite difference method and that of Eq.~\eqref{eq:ac-fourier-galerkin} for the Fourier--Galerkin method.
By neglecting \(R_m(y)\) in Eq.~\eqref{eq:num-koopman-generator}, we obtain a finite-dimensional linear evolution equation.
This corresponds to truncation at total degree \(d\) in Carleman linearization.

Let \(\widehat c^{(i)}(t)=(\widehat c_1^{(i)}(t),\ldots,\widehat c_r^{(i)}(t))^{\mathsf T}\) be the vector of expansion coefficients at time \(t\).
Using the initial values \(\widehat c^{(i)}(0)\) obtained from Eq.~\eqref{eq:num-koopman-initial-fd} or Eq.~\eqref{eq:num-koopman-initial-fg} and the generator matrix \(A\) defined by Eq.~\eqref{eq:num-koopman-generator}, we obtain the expansion coefficients at time \(t\) from \(\widehat c^{(i)}(t)=e^{tA}\widehat c^{(i)}(0)\).
When we average the approximate solution for the observable (Eq.~\eqref{eq:dimensions}), expressed in terms of these coefficients, over the initial distribution, Eq.~\eqref{eq:model-mean} gives the predicted expectation value at grid point \(i\) as
\begin{equation}\label{eq:num-koopman-mean}
\widehat\mu_i(t)=\sum_{\ell=1}^{r}\widehat c_\ell^{(i)}(t)
   \int_{\mathbb R^N}\phi_\ell(y)\,\rho_0(y)\,\mathrm dy.
\end{equation}
Here, for either discretization method, the integral on the right-hand side of Eq.~\eqref{eq:num-koopman-mean} can be evaluated analytically from the initial distribution given in Section~5.1.

\begin{table*}[!htbp]
\centering
\small
\caption{Truncation degree and number of basis functions \((d,r)\) for each linearization method.}
\label{tab:num-bases}
\renewcommand{\arraystretch}{1.14}
\setlength{\tabcolsep}{3pt}
\begin{tabular*}{\linewidth}{@{\extracolsep{\fill}}lrrr@{}}
\toprule
Linearization method & \(4N=64\) & \(4N^2=1{,}024\) & \(4N^3=16{,}384\)\\
\midrule
KvN (Hermite) & \((1,17)\) & \((3,969)\) & \((4,4{,}845)\)\\
KvN (Gaussian-weighted Fourier) & \((1,33)\) & \((2,545)\) & \((3,6{,}017)\)\\
Koopman (Carleman) & \((1,17)\) & \((3,969)\) & \((4,4{,}845)\)\\
Liouville & \((1,17)\) & \((3,969)\) & \((4,4{,}845)\)\\
\bottomrule
\end{tabular*}
\end{table*}
As a numerical example using the Liouville representation, we used Gaussian-weighted monomials as basis functions.
Since we expand the probability density in a basis in the Liouville representation, we multiply the monomials by a weight to make them integrable on \(\mathbb R^N\).
Here, we adopted a Gaussian function as the weight because the integrals required to construct the generator matrix can be evaluated analytically.

To obtain each basis function \(w_{\mathrm G}(y)p_\alpha(y)\), we multiply the monomial \(p_\alpha(y)\) defined in Eq.~\eqref{eq:num-monomial-basis} by the weight
\begin{equation}\label{eq:num-liouville-weight}
w_{\mathrm G}(y)
 =\left(\frac{2}{\pi}\right)^{N/2}
 \exp\left(-2\sum_{j=1}^{N}y_j^2\right),
\end{equation}
which is the product over all variables of the probability densities of normal distributions with mean \(0\) and standard deviation \(0.5\).
We reindex these basis functions by integers and denote them by \(\phi_1,\ldots,\phi_r\).
As in the Koopman representation, the number of basis functions is \(r=\binom{N+d}{d}\).

Following Eq.~\eqref{eq:dimensions}, we approximate the probability density \(\rho_t\) at time \(t\) by
\begin{equation}\label{eq:num-liouville-density}
v(t,y)=\sum_{k=1}^r\widehat c_k(t)\phi_k(y).
\end{equation}

To preserve the integral of the probability density also in the finite-dimensional linearized model, we define the orthogonal projection onto the space spanned by the basis functions using the inner product with weight \(1/w_{\mathrm G}\) given by
\begin{equation}\label{eq:num-liouville-inner-product}
\langle f,h\rangle_{1/w_{\mathrm G}}
 =\int_{\mathbb R^N}
 \frac{\overline{f(y)}h(y)}{w_{\mathrm G}(y)}\,\mathrm dy.
\end{equation}
Since \(w_{\mathrm G}\) is the basis function corresponding to total degree \(0\) and we have \(\langle w_{\mathrm G},f\rangle_{1/w_{\mathrm G}}=\int_{\mathbb R^N}f(y)\,\mathrm dy\), this orthogonal projection preserves the integral of a function.

By orthogonally projecting the initial density \(\rho_0\), we obtain the initial values \(\widehat c_k(0)\) of the expansion coefficients from the system of linear equations
\begin{equation}\label{eq:num-liouville-coefficients}
\sum_{k=1}^{r}
 \langle\phi_\ell,\phi_k\rangle_{1/w_{\mathrm G}}
 \widehat c_k(0)
 =\langle\phi_\ell,\rho_0\rangle_{1/w_{\mathrm G}},
 \qquad 1\leq\ell\leq r.
\end{equation}

To evolve this initial state, we construct the generator matrix \(A\) (Eq.~\eqref{eq:reduced-dynamics}) of the finite-dimensional linearized model as follows.
When we apply the Liouville generator to the basis function \(\phi_m\) and orthogonally project the result using the inner product in Eq.~\eqref{eq:num-liouville-inner-product}, the finite-dimensional expansion coefficients \(A_{km}\) corresponding to Eq.~\eqref{eq:liouville-basis-action} are obtained from
\begin{equation}\label{eq:num-liouville-evolution}
\begin{aligned}
 &\sum_{k=1}^{r}
 \langle\phi_\ell,\phi_k\rangle_{1/w_{\mathrm G}} A_{km}\\
 &\qquad=\left\langle\phi_\ell,
 -\nabla_y\cdot(F\phi_m)
 \right\rangle_{1/w_{\mathrm G}},
 \qquad 1\leq\ell,m\leq r.
 \end{aligned}
\end{equation}
Here, for \(F\), we use the right-hand side of Eq.~\eqref{eq:ac-grid-difference} for the finite difference method and that of Eq.~\eqref{eq:ac-fourier-galerkin} for the Fourier--Galerkin method.

Using this generator matrix \(A\) and the initial values \(\widehat c(0)\) of the expansion coefficients, we obtain the expansion coefficients at time \(t\) from \(\widehat c(t)=e^{tA}\widehat c(0)\).
Substituting this into Eq.~\eqref{eq:model-mean}, we obtain the predicted expectation value of the order parameter at grid point \(i\) as
\begin{equation}\label{eq:num-liouville-mean}
\widehat\mu_i(t)
 =\int_{\mathbb R^N}g_i(y)v(t,y)\,\mathrm dy
 =\sum_{k=1}^{r}\widehat c_k(t)
 \int_{\mathbb R^N}g_i(y)\phi_k(y)\,\mathrm dy.
\end{equation}

\subsection{Predictions of the expectation value at each grid point}

We carried out numerical simulations using the four linearization methods described above.
For each linearization method, we varied the number \(r\) of basis functions used and compared the prediction accuracy.
Specifically, we set three upper limits, \(4N\), \(4N^2\), and \(4N^3\), on the number of basis functions and chose the largest truncation degree \(d\) for which this number did not exceed the respective limit.
Table~\ref{tab:num-bases} shows the resulting truncation degree \(d\) and the actual number of basis functions \(r\).

\begin{figure*}[!htbp]
\centering
\includegraphics[width=\linewidth]{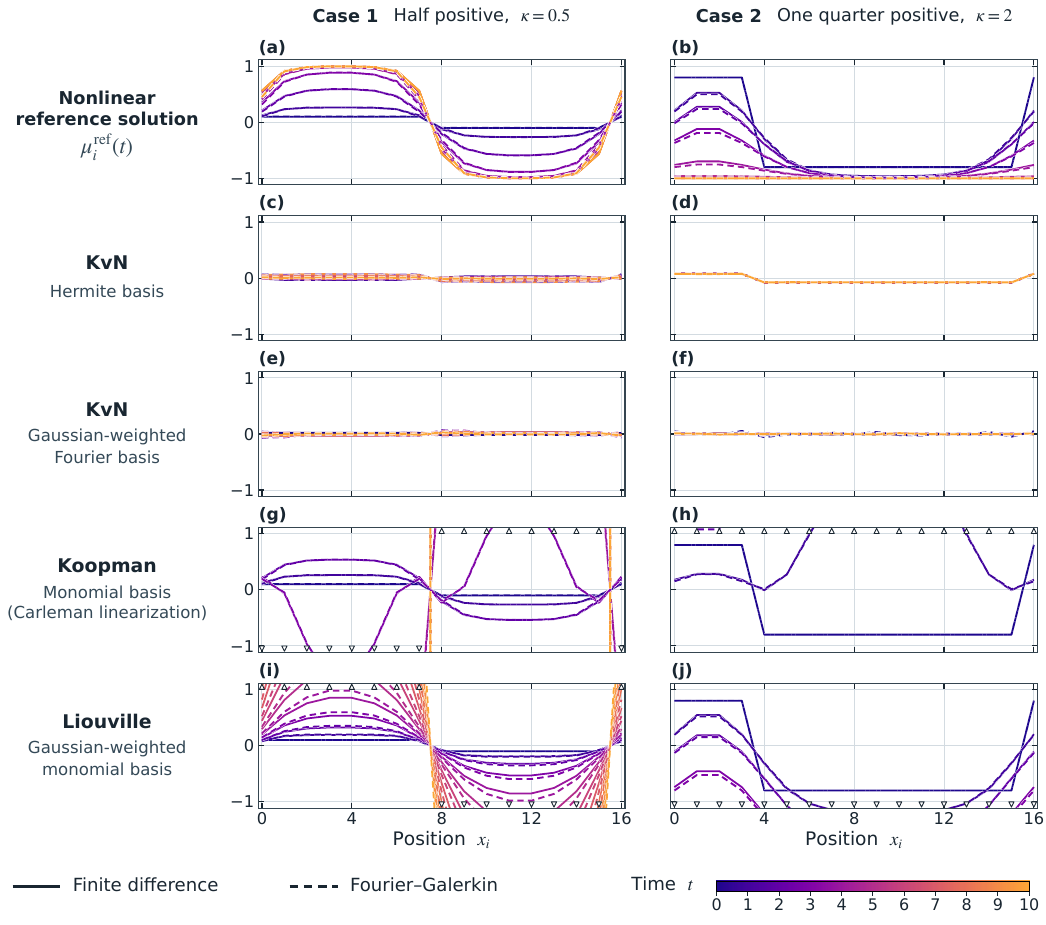}
\caption{Time evolution of the expectation value of the order parameter in the Allen--Cahn equation.
The left and right columns show Cases~1 and~2, respectively.
In each panel, solid and dashed lines represent the finite difference and Fourier--Galerkin methods, respectively, and the results at different times are plotted in different colors.
(a,~b)~Reference solutions of the nonlinear systems.
(c,~d)~KvN representation (Hermite basis).
(e,~f)~KvN representation (Gaussian-weighted Fourier basis).
(g,~h)~Koopman representation (Carleman linearization using a monomial basis).
(i,~j)~Liouville representation (Gaussian-weighted monomial basis).
Grid points at which the predicted value exceeded \(1\) or fell below \(-1\) at one or more of the times shown are marked by triangles at the upper and lower edges of the frames, respectively.}
\label{fig:num-profiles}
\end{figure*}

Figure \ref{fig:num-profiles} shows the numerical simulation results for the upper limit \(4N^3\) on the number of basis functions, one of the three limits in Table~\ref{tab:num-bases}.
We plotted the spatial profiles with the grid point positions \(x_i=i-1\) (\(i=1,\ldots,16\)) in physical space on the horizontal axis and the expectation value \(\widehat\mu_i(t)\) of the order parameter \(U_i(t)\) on the vertical axis, using a different color for each time \(t=0,1,\ldots,10\).
The top row, however, shows the sample mean \(\mu_i^{\mathrm{ref}}(t)\) obtained in Section~5.1 as the reference solution.
In each row, we superposed the results of the finite difference method and the Fourier--Galerkin method, shown by solid and dashed lines, respectively.

In the reference solution for Case~1 [Fig.~\ref{fig:num-profiles}(a)], both the positive and negative regions remained, and by \(t=10\) the expectation values in the interiors of these regions had approached \(+1\) and \(-1\), respectively.
In Case~2 [Fig.~\ref{fig:num-profiles}(b)], the expectation values had become negative by \(t=3\) even at the four points where they were initially positive, and had approached \(-1\) at all 16 points by \(t=10\).

In all eight combinations using the KvN representation shown in Fig.~\ref{fig:num-profiles}(c)--(f), the predicted values at each grid point remained near \(0\) from the initial time onward.
At the initial time, the squared norm \(\|P_rb_0\|_2^2\) of the projection in Eq.~\eqref{eq:num-kvn-projection} before normalization was less than \(2\times10^{-39}\) in all eight combinations, so that the projection reproduced almost none of the initial half-density.

If we keep the absolute value of the initial expectation value at each grid point fixed in the initial distributions of Section~5.1 and consider all \(2^N\) combinations of positive and negative signs, this corresponds to \(q=1\) in Theorem~4.1.
Thus, to reproduce these initial half-densities accurately with a common basis, we need exponentially many basis functions in the number of variables \(N\).

Under the upper limits on the number of basis functions in Table~\ref{tab:num-bases}, the mean square \(\mathcal E_N(t)\) in Eq.~\eqref{eq:ac-mean-witness} is bounded independently of \(N\) for both the Hermite basis and the Gaussian-weighted Fourier basis with either spatial discretization method (Supplementary Information, Section~B.4).
Also, for the diffusion coefficients in both cases, we can choose inputs satisfying \(C_N(t)>0.25\) at time \(t=0.1\) (Supplementary Information, Section~C.1).
Hence, by Theorem~\ref{th4-4}, even to reproduce only the expectation value at each grid point with an error of at most \(\varepsilon=0.1\) for every initial distribution, we need exponentially many basis functions in the number of variables \(N\).

For the Carleman method in the Koopman representation and for the Liouville representation, the spatial profiles of the expectation values at \(t=0\) agreed closely with the reference solution [Fig.~\ref{fig:num-profiles}(g)--(j)].
Subsequently, in both Case~1 and Case~2, the predicted values fell outside the range \([-1,1]\) at some grid points.

With these methods, if we give the same initial value \(u_0\) to all grid points, the predicted value is a polynomial in \(u_0\) of degree at most \(d\), so that the conditions for applying Theorem~\ref{th4-5} are satisfied.
In this case, the lower bound on the required truncation degree increases exponentially with the prediction horizon \(T\).
In fact, setting \(\beta=1\) in the proof of this theorem, we find that the truncation degree \(d\) must be at least 6,079 for the prediction error at time \(T=10\) to be at most \(0.1\) for all \(u_0\in[-1,1]\) (Eq.~\eqref{si:eq:degree} in the Supplementary Information).
In comparison, the largest truncation degree used in these numerical experiments was 4, which was insufficient to meet the accuracy requirement for all initial values.
Thus, the failure to reproduce the correct time evolution in these numerical experiments is consistent with Theorem~\ref{th4-5}.

We compared the predicted values of each method with the reference solution for the same spatial discretization method and initial conditions.
Following Eq.~\eqref{eq:meanerror}, we show in Table~\ref{tab:num-results} the maximum of the absolute error \(|\widehat\mu_i(t)-\mu_i^{\mathrm{ref}}(t)|\) over all grid points and all evaluation times for each upper limit on the number of basis functions.

\begin{table*}[!htbp]
\centering
\footnotesize
\caption{Maximum absolute errors in the expectation values for different upper limits on the number of basis functions.
The evaluation times were \(t=0,0.1,\ldots,10\).
For the upper limit \(4N^3\), the upper and lower rows for each method correspond to the solid and dashed lines in Fig.~\ref{fig:num-profiles}, respectively.}
\label{tab:num-results}
\renewcommand{\arraystretch}{1.13}
\setlength{\tabcolsep}{2.3pt}
\begin{tabular*}{\linewidth}{@{\extracolsep{\fill}}llrrrrrr@{}}
\toprule
Linearization & Spatial & \multicolumn{3}{c}{Case 1 \(\ (\kappa=0.5)\)} & \multicolumn{3}{c}{Case 2 \(\ (\kappa=2)\)}\\
\cmidrule(lr){3-5}\cmidrule(l){6-8}
method & discretization & \(4N\) & \(4N^2\) & \(4N^3\) & \(4N\) & \(4N^2\) & \(4N^3\)\\
\midrule
KvN & Finite difference & \(0.909\) & \(0.954\) & \(1.012\) & \(1.019\) & \(1.060\) & \(1.080\)\\
(Hermite) & Fourier--Galerkin & \(0.911\) & \(0.953\) & \(1.024\) & \(1.019\) & \(1.060\) & \(1.081\)\\
\addlinespace[3pt]
KvN & Finite difference & \(1.054\) & \(1.035\) & \(1.023\) & \(1.008\) & \(1.014\) & \(1.008\)\\
(weighted Fourier) & Fourier--Galerkin & \(1.007\) & \(1.009\) & \(1.011\) & \(1.021\) & \(1.025\) & \(1.025\)\\
\addlinespace[3pt]
Koopman & Finite difference & \(1.29\times10^{3}\) & \(1.11\times10^{9}\) & \(1.11\times10^{9}\) & \(9.56\times10^{3}\) & \(4.37\times10^{11}\) & \(4.37\times10^{11}\)\\
(Carleman) & Fourier--Galerkin & \(1.28\times10^{3}\) & \(1.07\times10^{9}\) & \(1.07\times10^{9}\) & \(9.53\times10^{3}\) & \(4.33\times10^{11}\) & \(4.33\times10^{11}\)\\
\addlinespace[3pt]
Liouville & Finite difference & \(0.742\) & \(10.7\) & \(10.7\) & \(4.29\) & \(73.9\) & \(73.9\)\\
& Fourier--Galerkin & \(0.721\) & \(14.6\) & \(14.6\) & \(5.66\) & \(48.6\) & \(48.6\)\\
\bottomrule
\end{tabular*}
\end{table*}

Table~\ref{tab:num-results} shows that for every combination of linearization method, spatial discretization method, and initial condition, there was little, if any, decrease in the maximum absolute error even when the upper limit on the number of basis functions was increased from \(4N\) to \(4N^2\) and then to \(4N^3\).

\subsection{Time evolution when the initial half-density is represented exactly}\label{sec:num-half}

In the numerical experiments using the KvN representation in Section~5.3, the initial half-density was represented so poorly that we could not examine how the error changed with time evolution.
Therefore, in numerical experiments corresponding to Theorems~\ref{th4-2} and~\ref{th4-3}, we chose an initial state for which the initial half-density could be represented exactly by a single basis function and examined how the error changed.

For both discretization methods, we set \(N=16\), \(h_{\mathrm{grid}}=1\), and \(\kappa=0.5\).
We used a Hermite basis centered at \(\bar y\), obtained by replacing \(y\) in Eq.~\eqref{eq:num-hermite-basis} with \(y-\bar y\).
Each basis function is then given by
\begin{equation}\label{eq:num-half-hermite-basis}
\begin{gathered}
\phi^{\mathrm H}_{\boldsymbol n}(y-\bar y)
 =\prod_{j=1}^{N}
   \frac{\sqrt{q_\sigma(y_j-\bar y_j)}\,H_{n_j}\!\left(\frac{y_j-\bar y_j}{\sigma}\right)}
        {\sqrt{2^{n_j}n_j!}},\\
n_j=0,1,\ldots,\quad \sum_{j=1}^{N}n_j\le d.
\end{gathered}
\end{equation}
We specified the center \(\bar y\) and the basis width \(\sigma\) by
\begin{equation}\label{eq:num-half-initial}
\begin{aligned}
 a_i&=0.8\cos\left(\frac{2\pi(i-1)}{N}\right),\\
 \bar y&=
 \begin{cases}
 a & \text{(finite difference method)},\\
 \mathsf F_Na & \text{(Fourier--Galerkin method)},
 \end{cases}\\
 \sigma&=0.05\sqrt{\frac{2}{N}}.
 \end{aligned}
\end{equation}
Here, \(a=(a_1,\ldots,a_N)^{\mathsf T}\).

\begin{table*}[!htbp]
\centering
\small
\caption{\(L^2\) errors when the initial half-density is represented exactly.}
\label{tab:num-half}
\renewcommand{\arraystretch}{1.11}
\begin{tabular*}{\linewidth}{@{\extracolsep{\fill}}lrrrrr@{}}
\toprule
Spatial discretization & Degree \(d\) & Basis functions \(r\) & \(t=0\) & \(t=0.025\) & \(t=0.05\)\\
\midrule
Finite difference & 1 & 17 & 0 & 0.63 & 1.32\\
& 3 & 969 & 0 & 0.19 & 1.07\\
& 4 & 4,845 & 0 & 0.08 & 0.88\\
\midrule
Fourier--Galerkin & 1 & 17 & 0 & 0.64 & 1.32\\
& 3 & 969 & 0 & 0.20 & 1.08\\
& 4 & 4,845 & 0 & 0.09 & 0.90\\
\bottomrule
\end{tabular*}
\end{table*}
\begin{figure*}[!htbp]
\centering
\includegraphics[width=\linewidth]{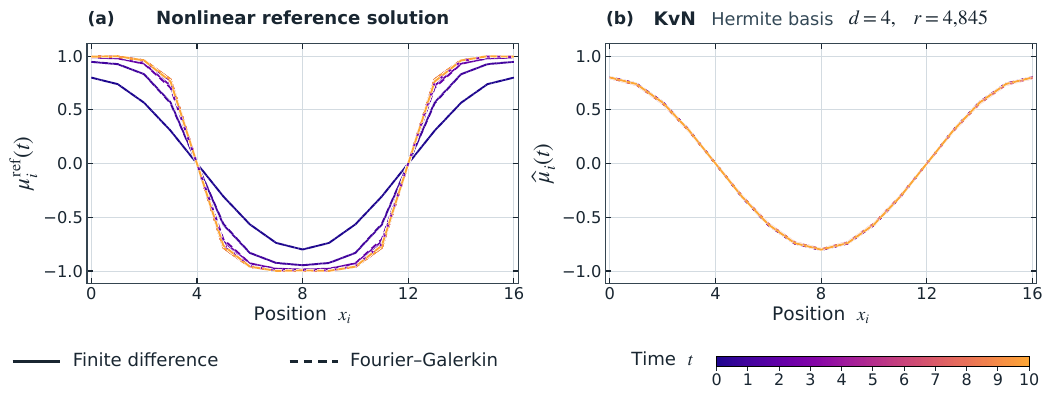}
\caption{Time evolution of the expectation value of the order parameter when the initial half-density is represented exactly.
Panel (a) shows the reference solutions of the nonlinear systems, and panel (b) shows the predictions in the KvN representation (Hermite basis, truncation degree~\(d=4\)).
Solid and dashed lines represent the finite difference and Fourier--Galerkin methods, respectively, and the results at different times are plotted in different colors.}
\label{fig:num-half-means}
\end{figure*}
We reindex the basis functions in Eq.~\eqref{eq:num-half-hermite-basis} by integers and denote them by \(\phi_1(y),\ldots,\phi_r(y)\).
For the basis function of total degree 0, we set \(\phi_1(y)=\phi_{\boldsymbol 0}^{\mathrm H}(y-\bar y)\) and took
\begin{equation}\label{eq:num-half-coefficients}
\widehat{\boldsymbol c}(0)=(1,0,\ldots,0)^{\mathsf T}
\end{equation}
as the initial values of the expansion coefficients in Eq.~\eqref{eq:reduced-dynamics}.
Equation~\eqref{eq:dimensions} then gives \(v(0,y)=\phi_1(y)\).

Accordingly, we set the initial probability density for the discretized Allen--Cahn equation to
\begin{equation}\label{eq:num-half-density}
\rho_0(y)=|\phi_1(y)|^2
 =\prod_{j=1}^{N}
 \frac{1}{\sqrt{\pi}\sigma}
 \exp\left[-\frac{(y_j-\bar y_j)^2}{\sigma^2}\right].
\end{equation}
Since the initial half-density corresponding to this initial probability density is \(b_0(y)=\sqrt{\rho_0(y)}=\phi_1(y)\), it agrees exactly with the initial state \(v(0,y)\) of the finite-dimensional linearized model.
Thus, in the notation of Theorems~\ref{th4-2} and~\ref{th4-3}, we use only \(m=1\) of the \(r\) basis functions for time evolution to represent the initial half-density, and we can set the error tolerance for initialization to \(\eta=0\).

By Eq.~\eqref{eq:num-half-density}, the variables \(y_j\) are mutually independent and normally distributed with mean \(\bar y_j\) and standard deviation \(\sigma/\sqrt{2}\).
Since the transformation matrix \(\mathsf F_N\) is orthogonal, for both discretization methods the initial values \(U_i(0)\) at the grid points in physical space are mutually independent and normally distributed with mean \(a_i\) and standard deviation \(\sigma/\sqrt{2}\).

For the Fourier--Galerkin method, we further verify that Eq.~\eqref{eq:ac-fourier-input-variation}, a condition for applying Theorem~\ref{th4-3}, is satisfied.
If \(\|z-\bar y\|_2\le0.1\), Eq.~\eqref{eq:ac-fourier-coefficient-tests} gives \(S(z)\le0.9\) and \(B(z)\ge0.32/\sqrt{2}-0.1(0.9+0.8)>0.05\).
Since \(\mathbb E[\|z(0)-\bar y\|_2^2]=N\sigma^2/2=0.0025\), Markov's inequality shows that the probability of falling within this range is at least \(0.75\).
Thus, Eq.~\eqref{eq:ac-fourier-input-variation} holds with \(M=1,\ \beta=0.05,\ p=0.75\).

We obtained the generator matrix \(A\) of the finite-dimensional linearized model from Eq.~\eqref{eq:num-kvn-generator} and solved Eq.~\eqref{eq:reduced-dynamics} with the initial values given by Eq.~\eqref{eq:num-half-coefficients}.
We took the same values \(1,3,4\) for the truncation degree \(d\) as for the Hermite basis in Table~\ref{tab:num-bases}.

Following Eq.~\eqref{eq:stateerror}, we evaluated the \(L^2\) error \(\|b_t-v(t)\|_2\) between the true half-density \(b_t\) and the solution \(v(t)\) of the finite-dimensional linearized model.
For comparison with the true half-density \(b_t\), we solved the original nonlinear equation for 32,768 samples drawn from the initial probability density in Eq.~\eqref{eq:num-half-density} and used the results to estimate the inner product of \(b_t\) and \(v(t)\) (Supplementary Information, Section~C.2).
Table~\ref{tab:num-half} shows the \(L^2\) error in the half-density for each truncation degree \(d=1,3,4\) and each time \(t=0,0.025,0.05\).

As shown in Table~\ref{tab:num-half}, even for \(d=4\), the error was zero at \(t=0\) but far exceeded the error tolerance \(\delta=0.1\) at \(t=0.05\) for both discretization methods.
This is consistent with Theorems~\ref{th4-2} and~\ref{th4-3}, which show that even when the initial half-density can be represented exactly, it is difficult to reproduce the time evolution of the half-density to the prescribed accuracy with only polynomially many basis functions in the number of variables \(N\).

Figure \ref{fig:num-half-means} also shows how the error in the half-density is reflected in the expectation value at each grid point.
Figure~\ref{fig:num-half-means}(a) shows the reference solution obtained from the same 32,768 initial samples as in Table~\ref{tab:num-half}, and Fig.~\ref{fig:num-half-means}(b) shows the predicted values obtained from Eq.~\eqref{eq:num-kvn-mean} for \(d=4\).
The horizontal axis represents the grid point position \(x_i\), and the vertical axis represents the expectation value of the order parameter.
Solid lines represent the finite difference method and dashed lines the Fourier--Galerkin method, with different colors corresponding to different times.

Figure \ref{fig:num-half-means} shows that, as time passes, the expectation values in the interiors of the positive and negative regions in the reference solution approach \(+1\) and \(-1\), respectively, whereas the finite-dimensional linearized model reproduces the initial expectation values accurately but shows almost no subsequent change in the spatial profile.
This means that the time evolution of the expectation value at each grid point is not reproduced accurately either.

\section{Conclusions}\label{sec:conclusion}

In this study, we have constructed a general framework for discussing the number of basis functions required to make accurate predictions in simulations of nonlinear dynamics by linearization.
We have applied this framework to the periodic Allen--Cahn equation discretized by the finite difference and Fourier--Galerkin methods and have clarified the conditions under which the number of basis functions required in each of the KvN, Koopman, and Liouville representations grows at least exponentially with the number of variables or the prediction horizon.

In the KvN representation, we found that a common basis for reproducing the initial half-densities corresponding to all combinations of positive and negative signs of the initial values at the grid points must contain exponentially many functions in the number of variables even at the initial time (Theorem~\ref{th4-1}).
We also showed that, when products of univariate functions are used as basis functions, there are cases in which the time evolution of a single initial half-density requires exponentially many basis functions even if the initial half-density can be represented by a small number of basis functions (Theorems~\ref{th4-2} and~\ref{th4-3}).
Furthermore, even when only the expectation value at each grid point is predicted, the number of basis functions in a common basis must grow at least exponentially with the number of variables if the sign correlation and the mean square in Eq.~\eqref{eq:ac-mean-witness} satisfy the conditions of Theorem~\ref{th4-4}.

In the Koopman and Liouville representations, we found that, for linearization methods satisfying the condition in Eq.~\eqref{eq:ac-resolution-class}, including Carleman linearization, the number of basis functions must grow at least exponentially with the prediction horizon \(T\) if a common model is to predict the expectation value at each grid point to the prescribed accuracy throughout the interval \([0,T]\) for every initial distribution (Theorem~\ref{th4-5}).

The exponential lower bounds on the number of basis functions shown in Section~4 are widely applicable to representative linearization methods and basis functions proposed in previous studies.
Thus, with these methods, it is difficult to reproduce the time evolution of the Allen--Cahn equation accurately with only polynomially many basis functions in the number of variables or the prediction horizon.
Behavior consistent with this result was also observed in the numerical experiments with the four linearization methods presented in Section~\ref{sec:numerics}.

Therefore, to simulate the time evolution of various nonlinear systems on quantum computers, we believe it will be important to develop new linearization methods, such as the pivot-switching Carleman (PSC) method~\citep{Endo26}, which switches the center of expansion as the system evolves, and to design basis functions that make use of properties specific to the nonlinear system under consideration.
With such methods, we should aim to keep the number of basis functions required for computations of sufficient accuracy polynomial in both the number of variables and the prediction horizon.

\section*{Acknowledgements}
In this study, we used AI (ChatGPT) to derive and verify the theorems and their proofs, design and implement numerical experiments, analyze and visualize the numerical results, review the literature, and prepare the manuscript and translate it into English.
We take full responsibility for the scientific content of this paper.

This work was partially supported by JST [Moonshot R\&D] [Grant Number JPMJMS256J].

\bibliography{references}

\clearpage
\appendix
\renewcommand{\thesection}{\Alph{section}}
\renewcommand{\thesubsection}{\thesection.\arabic{subsection}}
\renewcommand{\theequation}{\thesection.\arabic{equation}}
\phantomsection
\pdfbookmark[0]{Supplementary Information}{supplementary}
\begin{center}
{\Large\bfseries Supplementary Information}
\end{center}
\section{Theorems and proofs for Section~3}

\subsection{Theorem~\ref{th3-1}. Minimum number of terms for approximation by a sum of products}

We approximate the square-integrable function \(\psi(a,b)\) by the sum \(\widehat\psi_r\) of \(r\) products \(f_k(a)h_k(b)\) in Eq.~\eqref{eq:product-sum}.
Let \(\sqrt{\lambda_j}\) be the coefficients of the Schmidt expansion in Eq.~\eqref{eq:schmidt-expansion}, with \(\lambda_1\ge\lambda_2\ge\cdots\ge0\).

\begin{restatement}{th3-1}
For an error tolerance \(\delta\ge0\), we define
\begin{equation*}
r_{\min}=\operatorname*{arg\,min}_{r'=0,1,2,\ldots}\;r'
\qquad\text{s.t.}\quad \sum_{j=r'+1}^{\infty}\lambda_j\le\delta^2.
\tag{3.3}
\end{equation*}
For the approximation \(\widehat\psi_r\) using square-integrable functions \(f_k,h_k\) to satisfy \(\|\psi-\widehat\psi_r\|_2\le\delta\), it is necessary that \(r\ge r_{\min}\).
\end{restatement}

\begin{proof}
Since the products \(p_jq_j\) in Eq.~\eqref{eq:schmidt-expansion} are orthonormal, we have \(\sum_j\lambda_j=\|\psi\|_2^2\).
If we denote by \(\psi_r^\star\) the sum obtained by retaining the terms with \(j\le r\), the squared error is given by
\begin{equation}\label{eq:schmidt-tail}
\|\psi-\psi_r^\star\|_2^2
=\left\|\sum_{j>r}\sqrt{\lambda_j}\,p_jq_j\right\|_2^2
=\sum_{j=r+1}^{\infty}\lambda_j.
\end{equation}

Next, consider an arbitrary approximation \(\widehat\psi_r\) of the form in Eq.~\eqref{eq:product-sum}.
In the space of functions of \(a\), let \(P\) be the orthogonal projection onto the subspace spanned by \(f_1,\ldots,f_r\).
Let \(\psi_P\) be the function obtained by replacing each \(p_j\) in Eq.~\eqref{eq:schmidt-expansion} by \(Pp_j\).
Then \(\psi-\psi_P\) and \(\psi_P-\widehat\psi_r\) are orthogonal.
From this orthogonality and the orthonormality of the functions \(q_j\) in Eq.~\eqref{eq:schmidt-expansion}, we obtain
\begin{equation}\label{eq:product-lower-bound}
\begin{aligned}
\|\psi-\widehat\psi_r\|_2^2
&=\|\psi-\psi_P\|_2^2+\|\psi_P-\widehat\psi_r\|_2^2\\
&\ge \|\psi-\psi_P\|_2^2\\
&=\|\psi\|_2^2-\|\psi_P\|_2^2\\
&=\|\psi\|_2^2-\sum_j\lambda_j\|Pp_j\|_2^2\\
&=\|\psi\|_2^2-\sum_j(\lambda_j-\lambda_{r+1})\|Pp_j\|_2^2\\
&\qquad -\lambda_{r+1}\sum_j\|Pp_j\|_2^2\\
&\ge\|\psi\|_2^2-\sum_{j=1}^r(\lambda_j-\lambda_{r+1})-r\lambda_{r+1}\\
&=\|\psi\|_2^2-\sum_{j=1}^r\lambda_j=\sum_{j>r}\lambda_j.
\end{aligned}
\end{equation}
In the last inequality, we used the facts that \(\lambda_j-\lambda_{r+1}\ge0\) for \(j\le r\) and \(\lambda_j-\lambda_{r+1}\le0\) for \(j>r\), together with \(0\le\|Pp_j\|_2^2\le1\).
Also, since \(\{p_j\}\) is an orthonormal system, Bessel's inequality gives \(\sum_j\|Pp_j\|_2^2\le\operatorname{rank}P\le r\).
This proves the theorem.
\end{proof}

\subsection{Theorem~\ref{th3-2}. Average over all sign vectors and common dimension}

In the KvN representation, we assign one input to each sign vector \(\sigma\in\{-1,1\}^s\) whose components are the signs by which we multiply the expectation values of the \(s\) observables \(g_1,\ldots,g_s\).
In the \(r\)-dimensional space common to all inputs, let \(v_\sigma\) be the normalized half-density corresponding to the sign vector \(\sigma\).

Let \(\Omega\) be the state space, and let \(\mu_{\sigma,i}\) and \(\widehat\mu_{\sigma,i}=\int_\Omega g_i(y)\,|v_\sigma(y)|^2\,\mathrm dy\) be the true and predicted expectation values of the observable \(g_i\), respectively.
We define the sign correlation \(C\) and the mean square \(\mathcal E\) by Eqs.~\eqref{eq:sign-correlation} and~\eqref{eq:sign-readout}, respectively, and take the error tolerance to be \(\varepsilon\ge0\).

\begin{restatement}{th3-2}
For the errors in the expectation values of all observables to satisfy \(\max_{\sigma,i}|\widehat\mu_{\sigma,i}-\mu_{\sigma,i}|\le\varepsilon\) for the assigned inputs, the number \(r\) of common basis functions must satisfy
\begin{equation*}
\mathcal E\log r\ \ge\ \frac{s}{2}\bigl(\max\{|C|-\varepsilon,0\}\bigr)^2.
\tag{3.7}
\end{equation*}
\end{restatement}

\begin{proof}
Let \(e_1,\ldots,e_r\) be an orthonormal basis of the \(r\)-dimensional space common to all inputs.
Expanding the half-density \(v_\sigma\) in this basis, we have \(\sum_{k=1}^r|\langle e_k,v_\sigma\rangle|^2=\|v_\sigma\|_2^2=1\).
Thus, the Cauchy--Schwarz inequality gives \(|v_\sigma(y)|^2\le\sum_{k=1}^r|e_k(y)|^2\).

For any real number \(\theta\), set \(X_\sigma(y)=\theta\sum_{i=1}^s\sigma_i g_i(y)-(\theta^2/2)\sum_{i=1}^s g_i(y)^2\).
Averaging over the two values \(+1\) and \(-1\) of each \(\sigma_i\), we obtain
\begin{equation}\label{eq:proof-sign-average}
\begin{aligned}
\frac1{2^s}\sum_\sigma e^{X_\sigma(y)}
&=\prod_{i=1}^s\left(e^{-\theta^2 g_i(y)^2/2}
  \frac{e^{\theta g_i(y)}+e^{-\theta g_i(y)}}{2}\right)\\
&=\prod_{i=1}^s\left(e^{-\theta^2 g_i(y)^2/2}\cosh(\theta g_i(y))\right)\le1.
\end{aligned}
\end{equation}
In the last inequality, we used \(\cosh x\le e^{x^2/2}\).

Let \(\widehat C\) be the sign correlation obtained by replacing \(\mu_{\sigma,i}\) in Eq.~\eqref{eq:sign-correlation} by the predicted value \(\widehat\mu_{\sigma,i}\).
We choose a sign vector uniformly at random and then choose \(y\) according to the predicted density \(|v_\sigma|^2\) for that sign vector.
Then, estimating the mean of \(X_\sigma(y)\), we obtain
\begin{equation}\label{eq:proof-sign-trace}
\begin{aligned}
s\theta\widehat C-\frac{s\theta^2}{2}\mathcal E
&=\frac1{2^s}\sum_\sigma\int_\Omega X_\sigma(y)|v_\sigma(y)|^2\,\mathrm dy\\
&\le\log\!\left(\frac1{2^s}\sum_\sigma\int_\Omega e^{X_\sigma(y)}|v_\sigma(y)|^2\,\mathrm dy\right)\\
&\le\log\!\int_\Omega\left(\frac1{2^s}\sum_\sigma e^{X_\sigma(y)}\right)
                 \sum_{k=1}^r|e_k(y)|^2\,\mathrm dy\\
&\le\log\!\left(\sum_{k=1}^r\|e_k\|_2^2\right)=\log r.
\end{aligned}
\end{equation}
Here the equality in the first line follows from the definitions of \(\widehat C\) and \(\mathcal E\).
In passing from the first to the second line, we used Jensen's inequality.
In passing from the second to the third line, we used the fact that the upper bound \(\sum_{k=1}^{r}|e_k(y)|^2\) on \(|v_\sigma(y)|^2\) obtained from the Cauchy--Schwarz inequality is independent of \(\sigma\).
In passing from the third to the fourth line, we used Eq.~\eqref{eq:proof-sign-average} and the normalization condition for the basis functions \(e_k\).

When \(\mathcal E>0\), substituting \(\theta=\widehat C/\mathcal E\), which maximizes the left-hand side of Eq.~\eqref{eq:proof-sign-trace}, gives \(\mathcal E\log r\ge s\widehat C^2/2\).
Since the error in each expectation value is at most \(\varepsilon\), Eq.~\eqref{eq:sign-correlation} and the triangle inequality give \(|\widehat C-C|\le\varepsilon\).
Therefore, we have \(|\widehat C|\ge\max\{|C|-\varepsilon,0\}\).
When \(\mathcal E=0\), all the predicted values are zero, and we have \(|C|\le\varepsilon\).
Thus, Eq.~\eqref{eq:sign-dimension} holds.
\end{proof}

\subsection{Theorem~\ref{th3-3}. Number of basis functions required to distinguish inputs}

For an input \(a\in[0,1]\), let \(f(a)\) be the true output, \(\widehat f(a)\) the predicted value, and \(\varepsilon\ge0\) the error tolerance, and assume that \(f\) is bounded.
For any input separation \(h\in(0,1]\), we freely choose one or more pairs of inputs \((a,b)\) satisfying \(|a-b|=h\) and denote the set of chosen pairs by \(\mathcal D(h)\).
We define the constant \(\alpha\) by Eq.~\eqref{eq:normalized-gap-threshold}.

Let \(\mathcal F_{N,r}\) be the class of prediction functions that can be constructed with \(r\) basis functions, and let \(d_N(r)\) be the infimum of the separations \(h'\) for which there exists a function \(\widehat f\in\mathcal F_{N,r}\) such that \(Q_{\widehat f}(h')\) in Eq.~\eqref{eq:input-resolution} is at least \(\alpha\) (Eq.~\eqref{eq:resolution-class}).

\begin{restatement}{th3-3}
For an input separation \(h\) such that \(\alpha>0\) in Eq.~\eqref{eq:normalized-gap-threshold}, if the prediction function \(\widehat f\in\mathcal F_{N,r}\) of a model with \(r\) basis functions achieves \(\sup_{a\in[0,1]}|\widehat f(a)-f(a)|\le\varepsilon\), then we have
\begin{equation*}
d_N(r)\ \le\ h.
\tag{3.12}
\end{equation*}
\end{restatement}

\begin{proof}
If the prediction error is at most \(\varepsilon\) for all inputs, then for any \((a,b)\in\mathcal D(h)\) we have
\begin{equation}\label{eq:proof-output-difference}
\begin{aligned}
|\widehat f(a)-\widehat f(b)|
&\ge |f(a)-f(b)|-|\widehat f(a)-f(a)|\\
&\qquad -|\widehat f(b)-f(b)|\\
&\ge |f(a)-f(b)|-2\varepsilon.
\end{aligned}
\end{equation}
The first inequality follows from the triangle inequality.
The second follows from the fact that the prediction errors for inputs \(a\) and \(b\) are each at most \(\varepsilon\).

Since \(\alpha>0\) by hypothesis, we have \(|f(a)-f(b)|-2\varepsilon>0\) in Eq.~\eqref{eq:proof-output-difference} and hence \(0<\|\widehat f\|_\infty\leq\|f\|_\infty+\varepsilon\).
Dividing both sides of Eq.~\eqref{eq:proof-output-difference} by \(\|\widehat f\|_\infty\), taking the infimum over \(\mathcal D(h)\), and using Eqs.~\eqref{eq:input-resolution} and~\eqref{eq:normalized-gap-threshold}, we obtain
\begin{equation}\label{eq:proof-normalized-output-gap}
\begin{aligned}
Q_{\widehat f}(h)
&=\frac{\displaystyle\inf_{(a,b)\in\mathcal D(h)}|\widehat f(a)-\widehat f(b)|}{\|\widehat f\|_\infty}\\
&\geq\frac{\displaystyle\inf_{(a,b)\in\mathcal D(h)}|f(a)-f(b)|-2\varepsilon}{\|\widehat f\|_\infty}\\
&\geq\frac{\displaystyle\inf_{(a,b)\in\mathcal D(h)}|f(a)-f(b)|-2\varepsilon}{\|f\|_\infty+\varepsilon}\\
&=\alpha.
\end{aligned}
\end{equation}
It follows that if the prediction function \(\widehat f\in\mathcal F_{N,r}\) of a finite-dimensional linearized model with \(r\) basis functions keeps the prediction error at most \(\varepsilon\) for all inputs, then it satisfies \(Q_{\widehat f}(h)\geq\alpha\).

If \(h<d_N(r)\), then by the definition in Eq.~\eqref{eq:resolution-class}, no finite-dimensional linearized model with \(r\) basis functions could satisfy \(Q_{\widehat f}(h)\geq\alpha\), which would contradict Eq.~\eqref{eq:proof-normalized-output-gap}.
Therefore, we must have \(d_N(r)\leq h\).
This proves the theorem.
\end{proof}

\section{Theorems and proofs for Section~4}

\subsection{Theorem~\ref{th4-1}. Initial half-densities for all combinations of positive and negative signs}

In the KvN representation, for \(\tau\in\{-1,1\}^N\), let \(\Omega_\tau\) be the region in which \(\tau_i U_i>0\) holds at all grid points (Eq.~\eqref{eq:physical-sign-region}).
In the Fourier--Galerkin method, we use \(U=\mathsf F_N^{-1}z\).
Let \(V\) be an \(r\)-dimensional space common to all sign vectors, and denote the approximation of the initial half-density \(b_\tau\) by \(v_\tau\in V\).

\begin{restatement}{th4-1}
We use the finite difference method or the Fourier--Galerkin method and, for an error tolerance \(\eta\ge0\) for the initial half-density, choose a constant \(q\) such that \(\eta^2<q\le1\).
For any choice of initial half-densities \(b_\tau\) such that, for each sign vector \(\tau\), the probability that \(U\) lies in \(\Omega_\tau\) is at least \(q\), a necessary condition for satisfying \(\max_\tau\|b_\tau-v_\tau\|_2\le\eta\) in a common \(r\)-dimensional space \(V\) is
\begin{equation*}
r\ \ge\ 2^N\left(\sqrt{q(1-\eta^2)}-\eta\sqrt{1-q}\right)^2.
\tag{4.6}
\end{equation*}
\end{restatement}

\begin{proof}
Since the inverse transform \(U=\mathsf F_N^{-1}z\) in the Fourier--Galerkin method preserves probabilities and the norm of the half-density, we use \(U\) as the variable for both discretization methods.
Let \(q_\tau=\int_{\Omega_\tau}|b_\tau(U)|^2\,\mathrm dU\) be the probability assigned to \(\Omega_\tau\) by the initial distribution.
Let \(a_\tau=\mathbf 1_{\Omega_\tau}b_\tau/\sqrt{q_\tau}\) be the function obtained by restricting \(b_\tau\) to \(\Omega_\tau\) and normalizing it.
Since the regions \(\Omega_\tau\) are pairwise disjoint, \(\{a_\tau\}\) is an orthonormal system.

We put the \(M=2^N\) sign vectors \(\tau\) in one-to-one correspondence with the standard basis \(|0\rangle,\ldots,|M-1\rangle\) of \(\mathbb R^M\) and denote the basis vector corresponding to each \(\tau\) by \(e_\tau\).
With \(P\) denoting the orthogonal projection onto the space \(V\) used to approximate the half-densities, we combine the \(M\) functions \(a_\tau\) into one vector-valued function and their projections \(Pa_\tau\) into another, defining
\begin{equation}\label{eq:proof-input-family}
\Psi=\frac{1}{\sqrt M}\sum_\tau e_\tau\otimes a_\tau,\qquad
\widehat\Psi=\frac{1}{\sqrt M}\sum_\tau e_\tau\otimes Pa_\tau.
\end{equation}

Writing the component of \(\Psi\) corresponding to \(\tau\) as \(\Psi(\tau,U)=a_\tau(U)/\sqrt M\), we regard the sign vector \(\tau\) and the state variable \(U\) as the two groups of variables in Theorem~\ref{th3-1}.
Since \(\{e_\tau\}\) and \(\{a_\tau\}\) are both orthonormal systems, \(\Psi\) in Eq.~\eqref{eq:proof-input-family} is already in the form of the Schmidt expansion in Eq.~\eqref{eq:schmidt-expansion}, and the squares of the coefficients are \(\lambda_1=\cdots=\lambda_M=1/M\).

On the other hand, if we take \(\phi_1,\ldots,\phi_r\) as a basis of \(V\) and write the expansion \(Pa_\tau=\sum_{k=1}^r c_{\tau,k}\phi_k\), Eq.~\eqref{eq:proof-input-family} gives
\begin{equation}\label{eq:proof-input-products}
\begin{aligned}
\widehat\Psi
&=\frac{1}{\sqrt M}\sum_\tau e_\tau\otimes
\left(\sum_{k=1}^{r}c_{\tau,k}\phi_k\right)\\
&=\sum_{k=1}^{r}
\left(\frac{1}{\sqrt M}\sum_\tau c_{\tau,k}e_\tau\right)
\otimes\phi_k.
\end{aligned}
\end{equation}
Thus, as in Eq.~\eqref{eq:product-sum}, \(\widehat\Psi\) is expressed as a sum of at most \(r\) terms, each of which is the product of a function of \(\tau\) alone and a function of \(U\) alone.

Setting \(\delta=\|\Psi-\widehat\Psi\|_2\) in Theorem~\ref{th3-1}, we have \(r\ge r_{\min}\), so Eq.~\eqref{eq:min-product-rank} gives
\begin{equation}\label{eq:proof-input-tail}
\begin{aligned}
\|\Psi-\widehat\Psi\|_2^2
&\geq\sum_{j=r+1}^{\infty}\lambda_j\\
&=1-\sum_{j=1}^{r}\lambda_j\\
&\geq1-\frac{r}{M}.
\end{aligned}
\end{equation}

On the other hand, substituting Eq.~\eqref{eq:proof-input-family} into the left-hand side of Eq.~\eqref{eq:proof-input-tail}, we obtain
\begin{equation}\label{eq:proof-input-error}
\begin{aligned}
\|\Psi-\widehat\Psi\|_2^2
&=\frac1M\left\|\sum_\tau e_\tau\otimes(a_\tau-Pa_\tau)\right\|_2^2\\
&=\frac1M\sum_\tau\|a_\tau-Pa_\tau\|_2^2\\
&=\frac1M\sum_\tau\left(1-\|Pa_\tau\|_2^2\right)\\
&=1-\frac1M\sum_\tau\|Pa_\tau\|_2^2.
\end{aligned}
\end{equation}
Here, in the second line, we used the orthonormality of \(\{e_\tau\}\), and in the third line, we used the orthogonality of \(Pa_\tau\) and \(a_\tau-Pa_\tau\) and the identity \(\|a_\tau\|_2=1\).
Thus, from Eqs.~\eqref{eq:proof-input-tail} and~\eqref{eq:proof-input-error}, we obtain
\begin{equation}\label{eq:proof-input-dimension}
r\geq\sum_\tau\|Pa_\tau\|_2^2.
\end{equation}

We derive a lower bound for each \(\|Pa_\tau\|_2\).
From the assumption \(\|b_\tau-v_\tau\|_2\le\eta\), we have
\begin{equation}\label{eq:proof-initial-projection-error}
\begin{aligned}
\|b_\tau-Pb_\tau\|_2^2
&=\|b_\tau-v_\tau\|_2^2-\|Pb_\tau-v_\tau\|_2^2\\
&\leq\eta^2.
\end{aligned}
\end{equation}
Here, in the first line, we used the orthogonality of \(b_\tau-Pb_\tau\) and \(Pb_\tau-v_\tau\).
Since \(b_\tau-Pb_\tau\) is also orthogonal to \(Pb_\tau\), we have \(\|Pb_\tau\|_2^2+\|b_\tau-Pb_\tau\|_2^2=\|b_\tau\|_2^2=1\).
Thus, from Eq.~\eqref{eq:proof-initial-projection-error}, we obtain \(\|Pb_\tau\|_2\geq\sqrt{1-\eta^2}>0\).

Applying the Cauchy--Schwarz inequality to \(Pa_\tau\) and \(Pb_\tau\), we obtain
\begin{equation}\label{eq:proof-sign-cauchy}
|\langle Pa_\tau,Pb_\tau\rangle|\leq\|Pa_\tau\|_2\|Pb_\tau\|_2.
\end{equation}
Dividing both sides of Eq.~\eqref{eq:proof-sign-cauchy} by \(\|Pb_\tau\|_2\), we have
\begin{widetext}
\begin{equation}\label{eq:proof-sign-region-projection}
\begin{aligned}
\|Pa_\tau\|_2
&\ge \frac{|\langle Pa_\tau,Pb_\tau\rangle|}{\|Pb_\tau\|_2}
=\frac{|\langle a_\tau,Pb_\tau\rangle|}{\|Pb_\tau\|_2}\\
&=\frac{\bigl|\bigl\langle
\underbrace{\sqrt{q_\tau}\,b_\tau+(a_\tau-\sqrt{q_\tau}\,b_\tau)}_{a_\tau},\,
\underbrace{\|Pb_\tau\|_2^2 b_\tau+(Pb_\tau-\|Pb_\tau\|_2^2 b_\tau)}_{Pb_\tau}
\bigr\rangle\bigr|}{\|Pb_\tau\|_2}\\
&=\frac{\left|\sqrt{q_\tau}\,\|Pb_\tau\|_2^2+
\left\langle a_\tau-\sqrt{q_\tau}\,b_\tau,\,
Pb_\tau-\|Pb_\tau\|_2^2 b_\tau\right\rangle\right|}{\|Pb_\tau\|_2}\\
&\ge\frac{\sqrt{q_\tau}\,\|Pb_\tau\|_2^2
-\sqrt{1-q_\tau}\,\sqrt{\|Pb_\tau\|_2^2-\|Pb_\tau\|_2^4}}{\|Pb_\tau\|_2}\\
&=\frac{\|Pb_\tau\|_2\left(\sqrt{q_\tau}\,\|Pb_\tau\|_2
-\sqrt{1-q_\tau}\,\|b_\tau-Pb_\tau\|_2\right)}{\|Pb_\tau\|_2}\\
&=\sqrt{q_\tau}\,\|Pb_\tau\|_2-\sqrt{1-q_\tau}\,\|b_\tau-Pb_\tau\|_2\\
&\ge \sqrt{q(1-\eta^2)}-\eta\sqrt{1-q}.
\end{aligned}
\end{equation}
\end{widetext}
Here, for the equality in the first line, we used the orthogonality of \(a_\tau-Pa_\tau\) and \(Pb_\tau\).
In the second line, we used \(\langle a_\tau,b_\tau\rangle=\sqrt{q_\tau}\) and \(\langle Pb_\tau,b_\tau\rangle=\|Pb_\tau\|_2^2\) to decompose each of \(a_\tau\) and \(Pb_\tau\) into components parallel and orthogonal to \(b_\tau\).
In the third line, we used the fact that the inner product of a parallel component and an orthogonal component is zero.
In the fourth line, we used the reverse triangle inequality and the Cauchy--Schwarz inequality for the orthogonal components, and in the fifth line, we used \(1-\|Pb_\tau\|_2^2=\|b_\tau-Pb_\tau\|_2^2\).
In the last line, we used \(q_\tau\ge q\) and Eq.~\eqref{eq:proof-initial-projection-error}.

Since \(q(1-\eta^2)-\eta^2(1-q)=q-\eta^2>0\), the last line of Eq.~\eqref{eq:proof-sign-region-projection} is positive.
Thus, we have
\begin{equation}\label{eq:proof-sign-dimension}
\begin{aligned}
r&\ge\sum_\tau\|Pa_\tau\|_2^2\\
 &\ge\sum_\tau\left(\sqrt{q(1-\eta^2)}-\eta\sqrt{1-q}\right)^2\\
 &=2^N\left(\sqrt{q(1-\eta^2)}-\eta\sqrt{1-q}\right)^2,
\end{aligned}
\end{equation}
which gives Eq.~\eqref{eq:ac-initial-dimension}.
Here, in the first line, we used Eq.~\eqref{eq:proof-input-dimension}, and in the second line, we used the inequality obtained by squaring both sides of Eq.~\eqref{eq:proof-sign-region-projection}.
The last equality follows from the fact that there are \(2^N\) possible sign vectors \(\tau\) and that each term is independent of \(\tau\).
\end{proof}

\subsection{Theorem~\ref{th4-2}. Time evolution for a single input in the finite difference method}

In the KvN representation, we consider the finite difference system in Eq.~\eqref{eq:ac-grid-difference} and set \(\gamma=\kappa/h_{\rm grid}^2\).
We assume that the univariate functions used in the basis functions \(\phi_k(U)=\prod_{i=1}^N f_{i,k}(U_i)\) in Eq.~\eqref{eq:ac-grouped-product} are square-integrable, but we do not assume orthonormality.

\begin{restatement}{th4-2}
Let \(\gamma>0\), \(t_*>0\), \(\eta,\delta\ge0\), \(C_0>0\), and \(d\) be constants, and assume \(\eta^2+\delta^2<1\).
For \(N\ge4\) grid points, we construct a finite-dimensional linearized model with the \(r\) basis functions in Eq.~\eqref{eq:ac-grouped-product}.
For the initial half-density \(b_0\) (\(\|b_0\|_2=1\)), we initialize the model with a linear combination \(v(0)\) of \(m\le C_0N^d\) of these basis functions such that \(\|b_0-v(0)\|_2\le\eta\).

If the approximate solution \(v(t_*)\) obtained from this initial state by the finite-dimensional linearized model satisfies the error bound \(\|b_{t_*}-v(t_*)\|_2\le\delta\) with respect to the true solution \(b_{t_*}\), then there exist constants \(C_1,c>0\) independent of \(N\), the input, and the choice of basis such that, for all \(N\ge4\), the number \(r\) of basis functions used for the time evolution must satisfy
\begin{equation*}
r\ \ge\ C_1 e^{cN}.
\tag{4.8}
\end{equation*}
\end{restatement}

\begin{proof}
First, let \(P_m,P_r\) be the orthogonal projections onto the spaces spanned by the \(m\) basis functions used for initialization and the \(r\) basis functions used for time evolution, respectively.
Since the approximate solutions \(v(0)\) and \(v(t_*)\) obtained with the finite-dimensional linearized model belong to the ranges of the respective projections, we have
\begin{equation}\label{projection-errors}
\begin{aligned}
\|b_0-P_m b_0\|_2 &\le \|b_0-v(0)\|_2 \le \eta,\\
\|b_{t_*}-P_r b_{t_*}\|_2 &\le \|b_{t_*}-v(t_*)\|_2 \le \delta.
\end{aligned}
\end{equation}

Let \(U\) be the initial value in Eq.~\eqref{eq:ac-grid-difference} and \(Y=\Phi_t(U)\) the solution at time \(t\), and set \(J_{ij}=\partial Y_i/\partial U_j\).
Since Eq.~\eqref{eq:ac-grid-difference} gives \(\frac{\mathrm d}{\mathrm dt}\|Y\|_2^2\le2\|Y\|_2^2\), the solution exists for all \(t\ge0\) for every initial value.
By uniqueness of solutions, \(\Phi_t\) is injective.
For an initial function \(f\), we define the time evolution in the KvN representation by \((\mathcal U_t f)(Y)\sqrt{\det J}=f(U)\) on the image of the flow map and by \(\mathcal U_t f=0\) outside the image.
The change of variables \(\mathrm dY=\det J\,\mathrm dU\) shows that \(\mathcal U_t\) preserves the \(L^2\) inner product.
Thus, \(\|\mathcal U_t f\|_2=\|f\|_2\).
We also have \(b_t=\mathcal U_t b_0\).

Since \(\|b_0\|_2=1\), it follows from orthogonality and Eq.~\eqref{projection-errors} that \(\|P_r b_{t_*}\|_2^2=1-\|b_{t_*}-P_r b_{t_*}\|_2^2\ge1-\delta^2>0\).
We then have
\begin{equation}\label{lower}
\begin{aligned}
&|\langle P_r b_{t_*},\mathcal U_{t_*}P_m b_0\rangle|\\
&\quad=\left|\langle P_r b_{t_*},b_{t_*}\rangle
-\langle P_r b_{t_*},\mathcal U_{t_*}(b_0-P_m b_0)\rangle\right|\\
&\quad\ge\|P_r b_{t_*}\|_2^2-\|P_r b_{t_*}\|_2\,\|b_0-P_m b_0\|_2\\
&\quad\ge(\sqrt{1-\delta^2}-\eta)\|P_r b_{t_*}\|_2.
\end{aligned}
\end{equation}
In the third line, we used the identity \(\langle P_r b_{t_*},b_{t_*}\rangle=\|P_r b_{t_*}\|_2^2\), which follows from orthogonality, together with the reverse triangle inequality and the Cauchy--Schwarz inequality.

Next, we derive an upper bound for the left-hand side of Eq.~\eqref{lower}.
Taking the partial derivative of Eq.~\eqref{eq:ac-grid-difference} with respect to the initial value \(U_j\), we obtain
\begin{equation}\label{jac}
\begin{aligned}
\frac{\mathrm dJ}{\mathrm dt}&=HJ,\qquad J(0)=I_N,\\
H_{ij}&=\begin{cases}
1-2\gamma-3Y_i^2 &(j=i),\\
\gamma &(j=i\pm1),\\
0 &(\text{otherwise})
\end{cases}.
\end{aligned}
\end{equation}
Here, \(I_N\) is the identity matrix, and the indices are taken according to the periodic boundary conditions.
By Jacobi's formula, we have \(\det J=\exp(\int_0^t\operatorname{tr}H(s)\,\mathrm ds)>0\).

To change some of the variables of integration from \(U_i\) to \(Y_i\) later, we estimate the minors of \(J\).
Let \(R,S\subseteq\{1,\ldots,N\}\) be sets of grid point indices satisfying \(0<|R|=|S|<N\), with \(|S|\) odd.
Let \(J_{RS}\) be the submatrix of \(J\) with row indices in \(R\) and column indices in \(S\), both in increasing order, and write \(M_{R,S}=\det J_{RS}\).

The family of all sets obtained by swapping a grid point \(i\in R\) with an adjacent grid point \(j\notin R\) is defined by
\begin{equation}\label{neighbors}
\begin{gathered}
\mathcal N(R)=\\
\left\{(R\setminus\{i\})\cup\{j\}\ \middle|\
\begin{array}{l}
 i\in R,\quad j\in\{1,\ldots,N\}\setminus R,\\
 j\equiv i\pm1\pmod N
\end{array}\right\}.
\end{gathered}
\end{equation}
Since the periodic grid is connected and \(0<|R|<N\), we have \(\mathcal N(R)\ne\varnothing\).

Differentiating \(M_{R,S}\) one row at a time using Eq.~\eqref{jac}, we have
\begin{equation}\label{minor}
\begin{gathered}
\frac{\mathrm dM_{R,S}}{\mathrm dt}
=\left(\sum_{i\in R}H_{ii}\right)M_{R,S}
+\gamma\sum_{R'\in\mathcal N(R)}M_{R',S},\\
M_{R,S}(0)=\mathbf1_{\{R=S\}}.
\end{gathered}
\end{equation}
Terms in which the same row appears twice vanish, and the sign arising from reordering the rows after a swap across the periodic boundary is \((-1)^{|R|-1}=1\).

First, we show that \(M_{R,S}(t)\ge0\).
Fix \(S\) and consider the minimum of \(e^{-Nt}M_{R,S}(t)\) over all \(R\) satisfying \(|R|=|S|\) and over \(0\le t\le t_*\).

Suppose that this minimum is negative.
At the minimizing pair \(R,t\), we have \(t>0\), and \(M_{R',S}(t)\ge M_{R,S}(t)\) holds for every \(R'\in\mathcal N(R)\).
Thus, from Eq.~\eqref{minor}, we have
\begin{equation}\label{positive}
\begin{aligned}
0&\ge e^{Nt}\frac{\mathrm d}{\mathrm dt}\bigl(e^{-Nt}M_{R,S}\bigr)\\
&=\left(\sum_{i\in R}H_{ii}-N\right)M_{R,S}
   +\gamma\sum_{R'\in\mathcal N(R)}M_{R',S}\\
&\ge\left(\sum_{i\in R}H_{ii}+\gamma|\mathcal N(R)|-N\right)M_{R,S}\\
&\ge (|R|-N)M_{R,S}>0,
\end{aligned}
\end{equation}
a contradiction.
In the first inequality, we used the fact that the left derivative at the minimum is nonpositive, and in the last line, we used \(H_{ii}\le1-2\gamma\), \(|\mathcal N(R)|\le2|R|\), and \(M_{R,S}<0\).

Thus, setting \(R=S\) in Eq.~\eqref{minor}, we have
\begin{equation}\label{diagonal}
\begin{gathered}
\frac{\mathrm d M_{S,S}}{\mathrm dt}
\ge\left(\sum_{i\in S}H_{ii}\right) M_{S,S}
\\
\Longrightarrow\quad
M_{S,S}(t)\ge\exp\!\left(\int_0^t\sum_{i\in S}H_{ii}(s)\,\mathrm ds\right)>0.
\end{gathered}
\end{equation}

On the other hand, if \(M_{R,S}(t)=0\) at \(t>0\), it follows from Eq.~\eqref{minor} and the nonnegativity of each term that
\begin{equation}\label{zeros}
\begin{aligned}
0\ge\frac{\mathrm d M_{R,S}}{\mathrm dt}
  &=\gamma\sum_{R'\in\mathcal N(R)}M_{R',S}(t)\ge0\\
&\Longrightarrow\quad M_{R',S}(t)=0\quad(R'\in\mathcal N(R)).
\end{aligned}
\end{equation}

Suppose that \(R\) is obtained from \(S\) by \(k\) swaps of adjacent grid points, and write this sequence as
\begin{equation}\label{swap-path}
S=R_0\longrightarrow R_1\longrightarrow\cdots\longrightarrow R_k=R.
\end{equation}
Since each swap can be reversed, we have \(R_{j-1}\in\mathcal N(R_j)\) (\(j=1,\ldots,k\)).

Now suppose that \(M_{R,S}(t)=0\) at some time \(t>0\).
Repeated application of Eq.~\eqref{zeros} gives
\begin{equation}\label{zero-propagation}
\begin{aligned}
M_{R_k,S}(t)=0
&\Longrightarrow M_{R_{k-1},S}(t)=0\\
&\Longrightarrow\cdots\\
&\Longrightarrow M_{R_0,S}(t)=M_{S,S}(t)=0,
\end{aligned}
\end{equation}
which contradicts Eq.~\eqref{diagonal}.
Therefore, \(M_{R,S}(t)>0\).

Next, we estimate the effect of the coupling between adjacent grid points on the determinants.
Set \(n=\lfloor(N-2)/2\rfloor\) and designate the adjacent grid points \((2p-1,2p)\) as pair \(p\) (\(p=1,\ldots,n\)).
We choose sets \(S_1,\ldots,S_4\), each of odd cardinality and containing exactly one point from each pair, so that each grid point appears exactly twice.

We divide the grid point indices into sets by taking
\begin{equation}\label{partition}
\begin{aligned}
B&=\begin{cases}
\{2,4,\ldots,2n\} &(n\text{ odd}),\\
\{2,4,\ldots,2n\}\cup\{2n+1\} &(n\text{ even}),
\end{cases}\\
(C,D)&=\begin{cases}
(\varnothing,\varnothing)&(N\text{ even}),\\
(\{N-1\},\{N\})&(N\text{ odd}),
\end{cases}\\
A&=\{1,\ldots,N\}\setminus(B\cup C\cup D),
\end{aligned}
\end{equation}
and we define
\begin{equation}\label{four}
(S_1,S_2,S_3,S_4)=(A\cup C,\ A\cup D,\ B,\ B\cup C\cup D).
\end{equation}
If \(N\) is even, the resulting quadruple is \((A,A,B,B)\), and the two cardinalities \(|A|,|B|\) are both odd.
If \(N\) is odd, \(|A|\) is even, \(|B|\) is odd, and \(|C|=|D|=1\).

Let \(\Lambda\subseteq\{1,\ldots,n\}\) be the set of indices of the pairs in which the two points are swapped.
Denote the result of these swaps in \(S_\nu\) by \(S_{\nu,\Lambda}\) and the set of pair indices after an additional swap in pair \(p\) by \(\Lambda^{(p)}\).
That is, we have
\begin{equation}\label{swaps}
S_{\nu,\Lambda}=S_\nu\mathbin{\triangle}\Bigl(\bigcup_{p\in \Lambda}\{2p-1,2p\}\Bigr),
\qquad \Lambda^{(p)}=\Lambda\mathbin{\triangle}\{p\}.
\end{equation}
Here, \(X\mathbin{\triangle}Z=(X\setminus Z)\cup(Z\setminus X)\) is the symmetric difference of the two sets.
Since exactly one point of each pair belongs to \(S_{\nu,\Lambda}\), we have \(S_{\nu,\Lambda^{(p)}}\in\mathcal N(S_{\nu,\Lambda})\).

We define the quantity obtained by dividing the geometric mean of the four determinants by \(\sqrt{\det J}\) as
\begin{equation}\label{geom}
G_\Lambda(t)=\frac{\bigl(\prod_{\nu=1}^4 M_{S_{\nu,\Lambda},S_\nu}(t)\bigr)^{1/4}}{\sqrt{\det J(t)}}.
\end{equation}
Since each point still appears exactly twice after the swaps, we have \(\tfrac14\sum_{\nu=1}^4\sum_{i\in S_{\nu,\Lambda}}H_{ii}=\tfrac12\operatorname{tr}H\).
Also, since \(S_{\nu,\Lambda}\) is obtained from \(S_\nu\) by successive swaps, we have \(M_{S_{\nu,\Lambda},S_\nu}(t)>0\) for \(t>0\).

In Eq.~\eqref{minor}, set \(R=S_{\nu,\Lambda}\) and \(S=S_\nu\).
Since each term in the sum is nonnegative and the sets \(S_{\nu,\Lambda^{(p)}}\) for \(p=1,\ldots,n\) are pairwise distinct, we have
\begin{equation}\label{swap-sum}
\underbrace{\sum_{R'\in\mathcal N(S_{\nu,\Lambda})}M_{R',S_\nu}}_{\text{all swaps}}
\ge
\underbrace{\sum_{p=1}^{n}M_{S_{\nu,\Lambda^{(p)}},S_\nu}}_{\text{swaps within the selected pairs}}.
\end{equation}

Logarithmic differentiation of Eq.~\eqref{geom} gives
\begin{equation}\label{amgm}
\begin{aligned}
\frac{1}{G_\Lambda}\frac{\mathrm dG_\Lambda}{\mathrm dt}
&=\frac14\sum_{\nu=1}^4
\frac{\mathrm dM_{S_{\nu,\Lambda},S_\nu}/\mathrm dt}{M_{S_{\nu,\Lambda},S_\nu}}
-\frac12\operatorname{tr}H\\
&\ge\gamma\sum_{p=1}^{n}\frac14\sum_{\nu=1}^4
\frac{M_{S_{\nu,\Lambda^{(p)}},S_\nu}}{M_{S_{\nu,\Lambda},S_\nu}}\\
&\ge\gamma\sum_{p=1}^{n}\frac{G_{\Lambda^{(p)}}}{G_\Lambda}.
\end{aligned}
\end{equation}
In the second line, we substituted Eq.~\eqref{minor} to cancel the contributions from the diagonal entries and used Eq.~\eqref{swap-sum}.
In the last line, we used the arithmetic--geometric mean inequality for four terms.

Set \(K_\Lambda(t)=\cosh(\gamma t)^{n-|\Lambda|}\sinh(\gamma t)^{|\Lambda|}\).
Since differentiation interchanges \(\cosh\) and \(\sinh\) and introduces a factor of \(\gamma\), we have
\begin{equation}\label{compare}
\frac{\mathrm dK_\Lambda}{\mathrm dt}=\gamma\sum_{p=1}^n K_{\Lambda^{(p)}},
\qquad K_\Lambda(0)=G_\Lambda(0)=\mathbf1_{\{\Lambda=\varnothing\}}.
\end{equation}
Multiplying Eq.~\eqref{amgm} by \(G_\Lambda\) and subtracting Eq.~\eqref{compare}, we obtain
\begin{equation}\label{difference}
\begin{gathered}
\frac{\mathrm d}{\mathrm dt}(G_\Lambda-K_\Lambda)
\ge\gamma\sum_{p=1}^n\bigl(G_{\Lambda^{(p)}}-K_{\Lambda^{(p)}}\bigr),\\
G_\Lambda(0)-K_\Lambda(0)=0.
\end{gathered}
\end{equation}

We consider the minimum of \(e^{-(n\gamma+1)t}(G_\Lambda(t)-K_\Lambda(t))\) over all \(\Lambda\subseteq\{1,\ldots,n\}\) and \(0\le t\le t_*\).
Suppose that this minimum is negative.
Since the initial value in Eq.~\eqref{difference} is zero, we have \(t>0\) at the minimizing pair \(\Lambda,t\).
Also, \(G_{\Lambda^{(p)}}(t)-K_{\Lambda^{(p)}}(t)\ge G_\Lambda(t)-K_\Lambda(t)\) holds for every \(p\in\{1,\ldots,n\}\).
As in Eq.~\eqref{positive}, this inequality and Eq.~\eqref{difference} give
\begin{equation}\label{comparison-min}
\begin{aligned}
0&\ge e^{(n\gamma+1)t}\frac{\mathrm d}{\mathrm dt}\left[e^{-(n\gamma+1)t}(G_\Lambda-K_\Lambda)\right]\\
&\ge n\gamma(G_\Lambda-K_\Lambda)-(n\gamma+1)(G_\Lambda-K_\Lambda)\\
&=-(G_\Lambda-K_\Lambda)>0,
\end{aligned}
\end{equation}
a contradiction.
Hence, the minimum is nonnegative, and \(G_\Lambda(t)\ge K_\Lambda(t)\) holds.
In particular, setting \(\Lambda=\varnothing\) in Eq.~\eqref{geom}, we obtain
\begin{equation}\label{ratio}
\left(\prod_{\nu=1}^4 M_{S_\nu,S_\nu}\right)^{1/4}
=\sqrt{\det J}\,G_{\varnothing}(t)
\ge\sqrt{\det J}\,\cosh(\gamma t)^n.
\end{equation}

Here, we partition the variables according to the determinants in Eq.~\eqref{ratio} and apply Theorem~\ref{th3-1}.
Let \(x=(x_1,\ldots,x_N)\) be the vector of values of the order parameter at the grid points.
For a set \(X\subseteq\{1,\ldots,N\}\) and its complement \(X^c=\{1,\ldots,N\}\setminus X\), we write
\begin{equation}\label{state-components}
x_X=(x_i)_{i\in X},\qquad x_{X^c}=(x_i)_{i\in X^c}.
\end{equation}

We integrate the squared modulus of \(P_r b_{t_*}\) with respect to \(x_{X^c}\) to define the function
\begin{equation}\label{density}
\rho_X(x_X)=\int |(P_r b_{t_*})(x)|^2\,\mathrm dx_{X^c}.
\end{equation}

Using \(S_\nu\) (\(\nu=1,2\)) in Eq.~\eqref{four}, we partition the variables into \(x_{S_\nu}\) and \(x_{S_\nu^c}\).
By Eq.~\eqref{eq:ac-grouped-product}, \(P_r b_{t_*}\) is a sum of at most \(r\) terms, each of which is the product of a function of \(x_{S_\nu}\) and a function of \(x_{S_\nu^c}\).
Applying Theorem~\ref{th3-1} with zero error to each partition, we find that the number \(s_\nu\) of terms with nonzero coefficients in the Schmidt expansion is at most \(r\).
Including each coefficient in the second factor, we write
\begin{equation}\label{expansion}
(P_r b_{t_*})(x)=\sum_{j=1}^{s_\nu}u_{\nu,j}(x_{S_\nu})v_{\nu,j}(x_{S_\nu^c}),
\end{equation}
and the orthonormality of \(\{u_{\nu,j}\}_{j=1}^{s_\nu}\) gives
\begin{equation}\label{orthogonality}
\begin{aligned}
\rho_{S_\nu^c}(x_{S_\nu^c})
&=\int\left|\sum_{j=1}^{s_\nu}u_{\nu,j}(x_{S_\nu})v_{\nu,j}(x_{S_\nu^c})\right|^2\,\mathrm dx_{S_\nu}\\
&=\sum_{j=1}^{s_\nu}|v_{\nu,j}(x_{S_\nu^c})|^2.
\end{aligned}
\end{equation}

Using \(u_{\nu,j}\) in Eq.~\eqref{expansion}, we define \(p_1,p_2\) by
\begin{equation}\label{first-factors}
p_\nu(x_{S_\nu})=\sum_{j=1}^{s_\nu}|u_{\nu,j}(x_{S_\nu})|^2
\qquad(\nu=1,2).
\end{equation}
The orthonormality of the functions \(u_{\nu,j}\) gives \(\int p_\nu(x_{S_\nu})\,\mathrm dx_{S_\nu}=s_\nu\), and Theorem~\ref{th3-1} gives \(s_\nu\le r\).
Applying the Cauchy--Schwarz inequality to Eq.~\eqref{expansion} and using Eqs.~\eqref{orthogonality} and~\eqref{first-factors}, we obtain
\begin{equation}\label{schmidt}
\begin{aligned}
|(P_r b_{t_*})(x)|^2&\le p_1(x_{A\cup C})\,\rho_{B\cup D}(x_{B\cup D}),\\
|(P_r b_{t_*})(x)|^2&\le p_2(x_{A\cup D})\,\rho_{B\cup C}(x_{B\cup C}).
\end{aligned}
\end{equation}
Here, by Eq.~\eqref{four}, we have \(S_1^c=B\cup D,\ S_2^c=B\cup C\).

We factor \(\rho_{B\cup D}\rho_{B\cup C}\), which appears when the two inequalities are multiplied together, into a product of functions corresponding to \(S_3=B\) and \(S_4=B\cup C\cup D\).
For this purpose, we define \(p_3,p_4\) by
\begin{equation}\label{marginal}
\begin{aligned}
&p_3(x_B)=\rho_B(x_B),\\
&p_4(x_{B\cup C\cup D})\\
&\quad=
\begin{cases}
\displaystyle\frac{\rho_{B\cup D}(x_{B\cup D})\,\rho_{B\cup C}(x_{B\cup C})}{\rho_B(x_B)}
 &(\rho_B(x_B)>0),\\[6pt]
0 &(\rho_B(x_B)=0)
\end{cases}.
\end{aligned}
\end{equation}

When \(\rho_B(x_B)=0\), it follows from Eq.~\eqref{density} that
\begin{equation}\label{zero-marginal}
\begin{aligned}
\int\rho_{B\cup D}(x_{B\cup D})\,\mathrm dx_D
&=\int\rho_{B\cup C}(x_{B\cup C})\,\mathrm dx_C\\
&=\rho_B(x_B)=0.
\end{aligned}
\end{equation}
Since the two integrands are nonnegative, each vanishes except on a set of measure zero.
Thus, \(\rho_{B\cup D}\rho_{B\cup C}=p_3p_4\) holds almost everywhere, including the case \(\rho_B(x_B)=0\).
Multiplying the two inequalities in Eq.~\eqref{schmidt}, we obtain
\begin{equation}\label{four-factors}
|(P_r b_{t_*})(x)|^4
\le p_1p_2\,\rho_{B\cup D}\rho_{B\cup C}
=\prod_{\nu=1}^4 p_\nu(x_{S_\nu}).
\end{equation}

When \(\rho_B(x_B)>0\), it follows from Eqs.~\eqref{marginal} and~\eqref{density} that
\begin{equation}\label{integrate}
\begin{aligned}\\
&\quad \int p_4(x_{B\cup C\cup D})\,\mathrm dx_C\,\mathrm dx_D\\
&\quad =\frac{\displaystyle\left(\int\rho_{B\cup D}\,\mathrm dx_D\right)
       \left(\int\rho_{B\cup C}\,\mathrm dx_C\right)}{\rho_B(x_B)}\\\\
&\quad =\frac{\rho_B(x_B)^2}{\rho_B(x_B)}=\rho_B(x_B).
\end{aligned}
\end{equation}
The left-hand side is also equal to \(\rho_B(x_B)\) when \(\rho_B(x_B)=0\), since \(p_4=0\).
Integrating further with respect to \(x_B\), we obtain
\begin{equation}\label{factor-mass}
\begin{aligned}
\int p_4(x_{B\cup C\cup D})\,\mathrm dx_{B\cup C\cup D}
&=\int \rho_B(x_B)\,\mathrm dx_B\\
&=\int p_3(x_B)\,\mathrm dx_B\\
&=\int |(P_r b_{t_*})(x)|^2\,\mathrm dx\\
&=\|P_r b_{t_*}\|_2^2.
\end{aligned}
\end{equation}
In the case \(C=D=\varnothing\), we have \(p_3=p_4=\rho_B\).

For \(P_m b_0\), we use the same argument with the sets \(A,B\) interchanged.
After this interchange, the quadruple in Eq.~\eqref{four} becomes \((S_2^c,S_1^c,S_4^c,S_3^c)\).
Since \(P_m b_0\) is a linear combination of \(m\) basis functions and \(\|P_m b_0\|_2\le\|b_0\|_2=1\), we obtain nonnegative functions \(p_\nu,q_\nu\) satisfying
\begin{equation}\label{products}
\begin{aligned}
|(P_r b_{t_*})(Y)|^4&\le\prod_{\nu=1}^4 p_\nu(Y_{S_\nu}),\\
\prod_{\nu=1}^4\int p_\nu(Y_{S_\nu})\,\mathrm dY_{S_\nu}&\le r^2\|P_r b_{t_*}\|_2^4,\\
|(P_m b_0)(U)|^4&\le\prod_{\nu=1}^4 q_\nu(U_{S_\nu^c}),\\
\prod_{\nu=1}^4\int q_\nu(U_{S_\nu^c})\,\mathrm dU_{S_\nu^c}&\le m^2\|P_m b_0\|_2^4\le m^2.
\end{aligned}
\end{equation}

For each \(\nu=1,\ldots,4\), to change variables from \(U_{S_\nu}\) to \(Y_{S_\nu}\) while keeping \(U_{S_\nu^c}\) fixed, we show that the map \(U_{S_\nu}\mapsto Y_{S_\nu}\) is injective.
Let \(Y=\Phi_t(U),\widetilde Y=\Phi_t(\widetilde U)\) be the solutions for the two initial values \(U,\widetilde U\), respectively.
Taking the difference between the two instances of Eq.~\eqref{eq:ac-grid-difference}, we have
\begin{equation}\label{diagonal-difference}
\begin{aligned}
\frac{\mathrm d}{\mathrm dt}(Y-\widetilde Y)&=H^\Delta(Y-\widetilde Y),\\
H^\Delta_{ij}&=
\begin{cases}
1-2\gamma-(Y_i^2+Y_i\widetilde Y_i+\widetilde Y_i^2)&(i=j),\\
H_{ij}&(i\ne j)
\end{cases}.
\end{aligned}
\end{equation}
Denoting the fundamental matrix of this system by \(J^\Delta\) (\(J^\Delta(0)=I_N\)), we have \(Y-\widetilde Y=J^\Delta(U-\widetilde U)\).
Since \(H^\Delta_{ii}\le1-2\gamma\), we obtain \(\det J^\Delta_{S_\nu S_\nu}>0\) as in Eqs.~\eqref{positive} and~\eqref{diagonal}.
Thus, when \(U_{S_\nu^c}=\widetilde U_{S_\nu^c}\), we have
\begin{equation}\label{injective}
\begin{aligned}
&Y_{S_\nu}=\widetilde Y_{S_\nu}
\\
&\quad\Longrightarrow\quad
0=Y_{S_\nu}-\widetilde Y_{S_\nu}=J^\Delta_{S_\nu S_\nu}(U_{S_\nu}-\widetilde U_{S_\nu})
\\
&\quad\Longrightarrow\quad U_{S_\nu}=\widetilde U_{S_\nu}.
\end{aligned}
\end{equation}

Finally, we set \(t=t_*\) and estimate the inner product in Eq.~\eqref{lower}.
Changing variables from \(U_{S_\nu}\) to \(Y_{S_\nu}\) and extending the domain of integration to the entire space, we have
\begin{equation}\label{change}
\begin{aligned}
&\int M_{S_\nu,S_\nu}\,p_\nu(Y_{S_\nu})q_\nu(U_{S_\nu^c})\,\mathrm dU\\
&\quad\le\int p_\nu(Y_{S_\nu})\,\mathrm dY_{S_\nu}\int q_\nu(U_{S_\nu^c})\,\mathrm dU_{S_\nu^c}.
\end{aligned}
\end{equation}

Making the change of variables \(Y=\Phi_{t_*}(U)\) in the inner product in Eq.~\eqref{lower}, we obtain
\begin{widetext}
\begin{equation}\label{upper}
\begin{aligned}
&(\sqrt{1-\delta^2}-\eta)\|P_r b_{t_*}\|_2\\
&\quad\le |\langle P_r b_{t_*},\mathcal U_{t_*}P_m b_0\rangle|\\
&\quad\le \int\sqrt{\det J}\,|(P_r b_{t_*})(Y)\,(P_m b_0)(U)|\,\mathrm dU\\
&\quad\le \frac{1}{\cosh(\gamma t_*)^n}\int\prod_{\nu=1}^4
\bigl[M_{S_\nu,S_\nu}\,p_\nu(Y_{S_\nu})q_\nu(U_{S_\nu^c})\bigr]^{1/4}\,\mathrm dU\\
&\quad\le\frac{1}{\cosh(\gamma t_*)^n}
\left(\prod_{\nu=1}^4
\left[\int p_\nu(Y_{S_\nu})\,\mathrm dY_{S_\nu}\right]
\left[\int q_\nu(U_{S_\nu^c})\,\mathrm dU_{S_\nu^c}\right]\right)^{1/4}\\
&\quad\le\frac{\sqrt{mr}}{\cosh(\gamma t_*)^n}\|P_r b_{t_*}\|_2.
\end{aligned}
\end{equation}
\end{widetext}
Here, in the third line, we used \((\mathcal U_{t_*}P_m b_0)(Y)\sqrt{\det J}=(P_m b_0)(U)\).
We used Eqs.~\eqref{ratio} and~\eqref{products} in the fourth line, H{\"o}lder's inequality and Eq.~\eqref{change} in the fifth line, and the upper bounds on the products of integrals in Eq.~\eqref{products} in the last line.

Dividing both sides of Eq.~\eqref{upper} by \(\|P_r b_{t_*}\|_2>0\) and solving for \(r\) using the fact that \(\sqrt{1-\delta^2}>\eta\) follows from \(\eta^2+\delta^2<1\), we obtain
\begin{equation}\label{result}
\begin{aligned}
r&\ge\frac{(\sqrt{1-\delta^2}-\eta)^2}{m}\cosh(\gamma t_*)^{2n}\\
 &\ge\frac{(\sqrt{1-\delta^2}-\eta)^2}{C_0N^d}\cosh(\gamma t_*)^{N-3}
 \ge C_1 e^{cN}.
\end{aligned}
\end{equation}
Here, we used \(2n\ge N-3\) and \(m\le C_0N^d\).
If we choose \(0<c<\log\cosh(\gamma t_*)\), there exists a constant \(C_1>0\) such that the last inequality holds for all \(N\ge4\).
\end{proof}

\subsection{Theorem~\ref{th4-3}. Time evolution for a single input in the Fourier--Galerkin method}

In the KvN representation, we take each real Fourier coefficient \(z_\ell\) as a variable.
We assume that the univariate functions used in the basis functions \(\phi_k(z)=\prod_{\ell=1}^N f_{\ell,k}(z_\ell)\) in Eq.~\eqref{eq:ac-fourier-basis-product} are square-integrable, but we do not assume orthonormality.
Equation~\eqref{eq:ac-fourier-coefficient-tests} defines the sum \(S(z)\) of the amplitudes of the field and the spatial root mean square \(B(z)\) of the nonconstant modes extracted from the square of the field.

\begin{restatement}{th4-3}
For the periodic Allen--Cahn system in Eq.~\eqref{eq:ac-fourier-galerkin}, we take the diffusion coefficient \(\kappa>0\), the grid spacing \(h_{\rm grid}>0\), and the prediction horizon \(T>0\) to be constants and set \(N\ge2\), \(L=Nh_{\rm grid}\), and \(K=\lfloor N/2\rfloor\).
Using the \(r\) basis functions in Eq.~\eqref{eq:ac-fourier-basis-product}, we construct a finite-dimensional linearized model common to all inputs.

Let the error tolerances at the initial time and after time evolution be \(\eta,\delta\ge0\), respectively.
For constants \(M,\beta>0\) and \(\eta^2+\delta^2<p\le1\), consider any initial half-density \(b_0\) (\(\|b_0\|_2=1\)) satisfying
\begin{equation*}
\int_{\{z\in\mathbb R^N:\ S(z)\le M,\ B(z)\ge\beta\}}
       |b_0(z)|^2\,\mathrm dz\ \ge\ p.
\tag{4.11}
\end{equation*}

Let \(C_0>0,\ d\ge0\) be constants independent of \(N\).
We initialize the model with a linear combination \(v(0)\) of \mbox{\(m\le C_0N^d\)} of these \(r\) basis functions such that \(\|b_0-v(0)\|_2\le\eta\).

If the approximate solution \(v(t)\) obtained from this initial state by the finite-dimensional linearized model satisfies \(\sup_{0\le t\le T}\|b_t-v(t)\|_2\le\delta\) with respect to the true half-density \(b_t\), then there exist constants \(C_2,c>0\) independent of \(N\), the input, and the choice of basis such that the number \(r\) of basis functions used for the time evolution must satisfy
\begin{equation*}
r\ \ge\ C_2 e^{cN}.
\tag{4.12}
\end{equation*}
\end{restatement}

\begin{proof}
For the sum of the squares of the first \(r\) Schmidt coefficients of the true half-density, we derive a lower bound using Theorem~\ref{th3-1} and an upper bound using the coupling between Fourier modes.

Let \(z\in\mathbb R^N\) be the vector of initial values of the real Fourier coefficients in Eq.~\eqref{eq:ac-fourier-galerkin} and \(y(t)=\Phi_t(z)\) the solution at time \(t\).
For an index set \(R\subseteq\{1,\ldots,N\}\), we write \(z_R=(z_i)_{i\in R}\) and \(y_R=(y_i)_{i\in R}\).

First, we partition \(\{1,\ldots,N\}\) into two sets \(\mathcal A,\mathcal B\).
At an arbitrary time \(t_*\in(0,T]\), we write the Schmidt expansion of the half-density \(b_{t_*}\) as
\begin{equation}\label{eq:proof-fourier-schmidt}
b_{t_*}(y)=\sum_j\sqrt{\lambda_j}\,h_j(y),
\qquad h_j(y)=h_{j,\mathcal A}(y_{\mathcal A})h_{j,\mathcal B}(y_{\mathcal B}).
\end{equation}
Here, \(\{h_{j,\mathcal A}\}_j\) and \(\{h_{j,\mathcal B}\}_j\) are both orthonormal systems, and we assume \(\lambda_1\ge\lambda_2\ge\cdots\ge0\).
In what follows, we add terms with zero coefficients to the Schmidt expansion as needed.

By Eq.~\eqref{eq:ac-fourier-basis-product}, for any partition, the approximate solution \(v(t_*)\) can be written as a sum of at most \(r\) terms, each of which is the product of a function of \(y_{\mathcal A}\) and a function of \(y_{\mathcal B}\).
From Theorem~\ref{th3-1} and \(\|b_{t_*}\|_2=1\), we have
\begin{equation}\label{eq:proof-fourier-necessary}
\sum_{j>r}\lambda_j\le\|b_{t_*}-v(t_*)\|_2^2\le\delta^2
\quad\Longrightarrow\quad
\sum_{j=1}^r\lambda_j\ge1-\delta^2.
\end{equation}

Next, to derive an upper bound for the same sum of squares, we find a single partition for which the coupling between the two sets \(\mathcal A,\mathcal B\) can be bounded from below throughout the domain of integration \(E=\{z:S(z)\le M,\ B(z)\ge\beta\}\) in Eq.~\eqref{eq:ac-fourier-input-variation}.

We define the field \(u(x,t)\) expressed in terms of the modes \(\chi_\ell\) in Eq.~\eqref{eq:ac-fourier-cubic} and the complex Fourier coefficients \(\widehat g_j\) of a function \(g(x)\) of period \(L\), respectively, by
\begin{equation}\label{eq:proof-fourier-field}
\begin{gathered}
u(x,t)=\frac1{\sqrt N}\sum_{\ell=1}^N y_\ell(t)\chi_\ell(x),\\
\widehat g_j=\frac1L\int_0^L g(x)e^{-2\pi\mathrm i jx/L}\,\mathrm dx
\quad(j\in\mathbb Z).
\end{gathered}
\end{equation}
In what follows, \(\widehat u_j\) and \(\widehat{u^2}_j\) are the coefficients obtained by setting \(g(x)=u(x,0)\) and \(g(x)=u(x,0)^2\), respectively, in Eq.~\eqref{eq:proof-fourier-field}.

For \(z\in E\), Eq.~\eqref{eq:ac-fourier-coefficient-tests} and the orthogonality of the Fourier modes give
\begin{equation}\label{eq:proof-fourier-amplitudes}
\sum_{j\in\mathbb Z}|\widehat u_j|=S(z)\le M,
\qquad
2\sum_{\nu=1}^{K}|\widehat{u^2}_\nu|^2\ge B(z)^2\ge\beta^2.
\end{equation}
For even \(N\), the only contribution to \(B(z)\) at the highest order comes from the cosine component.

To make the mean square of each mode over one period equal to one, we replace \((\chi_N,z_N,y_N)\) by \((\sqrt2\,\chi_N,z_N/\sqrt2,y_N/\sqrt2)\) in the matrix estimates only when \(N\) is even.
This replacement leaves the field \(u(x,t)\) unchanged.
We also express \(S,B,E\) in the new coordinates for the same field.

In these coordinates, we write Eq.~\eqref{eq:ac-fourier-galerkin} as \(\mathrm dy/\mathrm dt=F(y)\).
The \(i\)th component is \(F_i(y)=(1-\kappa q_i^2)y_i-\sum_{p,q,s=1}^{N}C_{ipqs}y_py_qy_s\).
Here, \(q_i\) is the wavenumber of the \(i\)th mode, and \(C_{ipqs}\) is obtained from Eq.~\eqref{eq:ac-fourier-cubic} using the normalized modes \(\chi_\ell\).

If we change each coefficient \(y_\ell(t)\) by \(\Delta y_\ell\) at time \(t\), it follows from Eq.~\eqref{eq:proof-fourier-field} that the change in the field is \(w(x)=N^{-1/2}\sum_{\ell=1}^N\Delta y_\ell\chi_\ell(x)\).
Let the entries of the Jacobian matrix \(H(t)\) of \(F\) be \(H_{ij}(t)=(\partial F_i/\partial y_j)(y(t))\).
With \(\Pi_N\) denoting the orthogonal projection in \(L^2(0,L)\) onto the space spanned by \(\chi_1,\ldots,\chi_N\), \(H(t)\) is the matrix representing the map
\begin{equation}\label{eq:proof-fourier-variation}
w\longmapsto \kappa\,\partial_x^2w+w-3\Pi_N\bigl(u(\cdot,t)^2w\bigr),
\end{equation}
and this matrix is real and symmetric owing to the periodic boundary conditions and the properties of the orthogonal projection.
In the third term on the right-hand side, we used the fact that the term in \(-(u+w)^3\) that is linear in \(w\) is \(-3u^2w\).

For two index sets \(R,R'\subseteq\{1,\ldots,N\}\), we denote the submatrix with row indices in \(R\) and column indices in \(R'\) by \(H_{RR'}=(H_{ij})_{i\in R,\,j\in R'}\).
We use the same notation for other matrices.

Let \(\mathcal I_j=\{2j,2j+1\}\) be the set of indices of the cosine and sine modes of order \(j\) (\(1\le j<K\)), and let \(\|\cdot\|_{\rm F}\) denote the Frobenius norm (the square root of the sum of the squared moduli of the entries).
For \(1\le j<\ell<K\), we have
\begin{equation}\label{eq:proof-fourier-frequency-coupling}
\begin{aligned}
\|H_{\mathcal I_j\mathcal I_\ell}(0)\|_{\rm F}^2
&=9\sum_{a\in\{-j,j\}}\sum_{b\in\{-\ell,\ell\}}|\widehat{u^2}_{a-b}|^2\\
&=18\bigl(|\widehat{u^2}_{\ell-j}|^2+|\widehat{u^2}_{\ell+j}|^2\bigr).
\end{aligned}
\end{equation}
In the first line, we used the fact that changing the basis from cosines and sines to complex exponentials leaves the Frobenius norm unchanged and that the matrix entry for the contribution from order \(b=\pm\ell\) to order \(a=\pm j\) is \(-3\widehat{u^2}_{a-b}\).
In the second line, we used the fact that \(u(x,0)^2\) is real.

For each integer \(\nu=1,\ldots,K\), denoting by \(\mathcal P_\nu\) the set of pairs of orders \((j,\ell)\) for which \(|\widehat{u^2}_\nu|^2\) appears in Eq.~\eqref{eq:proof-fourier-frequency-coupling}, we have
\begin{equation}\label{eq:proof-fourier-pairs}
\begin{aligned}
\mathcal P_\nu&=\{(j,\ell):1\le j<\ell<K,\ \ell-j=\nu\ \text{or}\ \ell+j=\nu\},\\
|\mathcal P_\nu|&=\max\{K-1-\nu,0\}+\left\lfloor\frac{\nu-1}{2}\right\rfloor
\ge K/2-2.
\end{aligned}
\end{equation}
The first term in the second line corresponds to the difference and the second to the sum.

Each time we choose a pair from \(\mathcal P_\nu\), we remove all pairs containing at least one of the two selected orders.
We repeat this procedure until no pair remains.
Since order \(j\) can be paired only with \(j+\nu\) or \(|j-\nu|\), at most three pairs are removed at a time.
If \(n_\nu\) is the number of pairs chosen in this way, with no order shared by two pairs, then \(n_\nu\ge|\mathcal P_\nu|/3\ge K/12\) for \(K\ge8\).

We group the indices of the same order and assign each group to one of the two sets \(\mathcal A,\mathcal B\), independently and with equal probability for each order.
Since no two of the \(n_\nu\) pairs share an order, the number \(X_\nu\) of these pairs whose two orders are assigned to different sets follows the binomial distribution \(\mathrm{Bin}(n_\nu,1/2)\).
Thus, we have
\begin{equation}\label{eq:proof-fourier-partition}
\begin{aligned}
\Pr\!\left(\min_{1\le\nu\le K}X_\nu<\frac K{48}\right)
&\le\sum_{\nu=1}^{K}\Pr(X_\nu<n_\nu/4)\\
&\le\sum_{\nu=1}^{K}2^{n_\nu/4}\,\mathbb E[2^{-X_\nu}]\\
&=\sum_{\nu=1}^{K}\left(2^{1/4}\frac34\right)^{n_\nu}\\
&\le K\left(2^{1/4}\frac34\right)^{K/12}\longrightarrow0.
\end{aligned}
\end{equation}
We used \(n_\nu/4\ge K/48\) in the first line, Markov's inequality for \(2^{-X_\nu}\) in the second line, and \(\mathbb E[2^{-X_\nu}]=(1/2+1/4)^{n_\nu}\) in the third line.

For \(K\ge8\) such that the upper bound in the last line is less than one, we can choose a single partition for which \(X_\nu\ge K/48\) holds for all \(\nu\).
For this partition and all \(z\in E\), Eqs.~\eqref{eq:proof-fourier-frequency-coupling} and~\eqref{eq:proof-fourier-amplitudes} give
\begin{equation}\label{eq:proof-fourier-cross}
\|H_{\mathcal A\mathcal B}(0)\|_{\rm F}^2
\ge 18\,\frac K{48}\sum_{\nu=1}^K|\widehat{u^2}_\nu|^2
\ge\frac{3K}{16}\beta^2\ge\frac{\beta^2}{16}N.
\end{equation}
Even when the same pair is counted for both the difference and the sum, two distinct terms in Eq.~\eqref{eq:proof-fourier-frequency-coupling} contribute.

Next, using Eq.~\eqref{eq:proof-fourier-cross}, we compare the determinant of the Jacobian matrix with the determinants of its principal submatrices.
Let \(J(t;z)=(\partial y_i(t)/\partial z_j)_{i,j=1}^N\) be the Jacobian matrix of the solution with respect to the initial value \(z\), and write \(J(t)\) with the initial value omitted.
Differentiating the equation \(\mathrm dy_i/\mathrm dt=F_i(y)\) with respect to \(z_j\), we have
\begin{equation}\label{eq:proof-fourier-flow-jacobian}
\frac{\mathrm dJ}{\mathrm dt}=H(t)J(t),\qquad J(0)=I_N.
\end{equation}
Here, \(I_N\) is the identity matrix.

Denoting the sum of the moduli of the complex Fourier coefficients of the field at time \(t\) by \(S_t=\sum_{j\in\mathbb Z}|\widehat{u(\cdot,t)}_j|\), we have \(S_0=S(z)\).
The maximum wavenumber is at most \(\pi/h_{\rm grid}\).
Since \(\Pi_N\) removes the modes with \(|j|>K\) and, for even \(N\), replaces both coefficients of orders \(\pm K\) by their average, it does not increase the sum of the moduli of the coefficients.
Thus, if \(S(z)\le M\), expressing the Fourier coefficients of the cube of the field by convolution gives
\begin{equation}\label{eq:proof-fourier-uniform}
\begin{aligned}
S_t&\le M+\int_0^t\sum_{j\in\mathbb Z}|\widehat{\partial_s u(\cdot,s)}_j|\,\mathrm ds\\
&\le M+\int_0^t\left[\left(1+\frac{\kappa\pi^2}{h_{\rm grid}^2}\right)S_s+S_s^3\right]\mathrm ds.
\end{aligned}
\end{equation}
Since the coefficients on the right-hand side are independent of \(N,z\), we can take a common time interval on which \(S_t\le2M\).

On this interval, the functions \(u(\cdot,t),\partial_tu(\cdot,t)\) are uniformly bounded, and by Eqs.~\eqref{eq:proof-fourier-variation} and~\eqref{eq:proof-fourier-flow-jacobian}, the operator norms of the matrices \(H,\partial_tH,J\) are also uniformly bounded.
Using \(\partial_t^2J=(\partial_tH+H^2)J\) and estimating the remainder term in the operator norm, we obtain
\begin{equation}\label{eq:proof-fourier-op}
W=J(t)-I_N=tH(0)+O(t^2).
\end{equation}

Let \(\|\cdot\|_{\rm op}\) denote the operator norm induced by the Euclidean norm.
If we take the time interval so that \(\|W\|_{\rm op}<1/2\), the determinants of \(J\) and its principal submatrices are positive.
With \(I\) denoting the identity matrix of the appropriate size in each case, we use \(\log\det(I+W)=\operatorname{tr}(W-W^2/2)+O(Nt^3)\) to obtain
\begin{equation}\label{eq:proof-fourier-short-jacobian}
\begin{aligned}\\
&\quad \log\frac{\det J_{\mathcal A\mathcal A}\det J_{\mathcal B\mathcal B}}{\det J}\\
&\quad =\tfrac12\bigl(\operatorname{tr}W^2-\operatorname{tr}W_{\mathcal A\mathcal A}^2-\operatorname{tr}W_{\mathcal B\mathcal B}^2\bigr)+O(Nt^3)\\\\
&\quad =\operatorname{tr}(W_{\mathcal A\mathcal B}W_{\mathcal B\mathcal A})+O(Nt^3)\\\\
&\quad =t^2\|H_{\mathcal A\mathcal B}(0)\|_{\rm F}^2+O(Nt^3).
\end{aligned}
\end{equation}
In the first equality, the linear terms cancel.
For each logarithm, the sum of the absolute values of the terms of order three and higher is bounded by \(N\sum_{j\ge3}\|W\|_{\rm op}^j/j\le 2N\|W\|_{\rm op}^3\).
We expanded the diagonal blocks of \(W^2\) in the second equality and used Eq.~\eqref{eq:proof-fourier-op} and the symmetry of \(H(0)\) in the third equality.

The constant in the remainder term \(O(Nt^3)\) in the last line is independent of \(N,z\).
Thus, we can choose a common time \(t_*\in(0,T]\) such that the absolute value of the remainder term is at most \(\beta^2Nt_*^2/32\).
Using Eq.~\eqref{eq:proof-fourier-cross} to bound the leading term from below and setting \(J=J(t_*)\) and \(\alpha=\beta^2t_*^2/64\), we find that on \(E\) we have
\begin{equation}\label{eq:proof-fourier-jacobian}
\frac{\det J_{\mathcal A\mathcal A}\det J_{\mathcal B\mathcal B}}{\det J}
\ge e^{2\alpha N}.
\end{equation}

For \(R\in\{\mathcal A,\mathcal B\}\), set \(R^c=\{1,\ldots,N\}\setminus R\).
If the two points \(z,\widetilde z\in E\) satisfy \(z_{R^c}=\widetilde z_{R^c}\), the line segment joining them is contained in the convex set \(\{S\le M\}\).
Writing \(y=\Phi_{t_*}(z),\ \widetilde y=\Phi_{t_*}(\widetilde z)\) and integrating along this line segment, we obtain
\begin{equation}\label{eq:proof-fourier-injective}
\begin{aligned}
&\|y_R-\widetilde y_R\|_2\\
&\quad\ge\left(1-\sup_{\substack{\xi\in\mathbb R^N:\\ S(\xi)\le M}}\|J(t_*;\xi)-I_N\|_{\rm op}\right)\|z_R-\widetilde z_R\|_2\\
&\quad\ge\tfrac12\|z_R-\widetilde z_R\|_2.
\end{aligned}
\end{equation}
Hence, for fixed \(z_{R^c}\), the map \(z_R\mapsto y_R\) is injective on the set where \((z_R,z_{R^c})\in E\).
For even \(N\), returning to the original coordinates preserves injectivity, and Eq.~\eqref{eq:proof-fourier-jacobian} also remains unchanged because the matrices \(J,J_{RR}\) undergo similarity transformations by diagonal matrices.

Finally, using Eq.~\eqref{eq:proof-fourier-jacobian} and a change of variables, we derive an upper bound for the sum of squares in Eq.~\eqref{eq:proof-fourier-necessary}.
In what follows, we express \(y=\Phi_{t_*}(z)\) and \(J=J(t_*;z)\) in the original coordinates.

Consider the two products \(f(z)=f_{\mathcal A}(z_{\mathcal A})f_{\mathcal B}(z_{\mathcal B})\) and \(h(y)=h_{\mathcal A}(y_{\mathcal A})h_{\mathcal B}(y_{\mathcal B})\), each of whose factors has unit \(L^2\) norm.
Changing variables from \(z_R\) to \(y_R\) while keeping \(z_{R^c}\) fixed and extending the domain of integration to the entire space, we have
\begin{equation}\label{eq:proof-fourier-change}
\begin{aligned}
&\int_E\det J_{RR}\,|h_R(y_R)f_{R^c}(z_{R^c})|^2\,\mathrm dz\\
&\quad\le\int |h_R(y_R)|^2\,\mathrm dy_R
\int |f_{R^c}(z_{R^c})|^2\,\mathrm dz_{R^c}=1.
\end{aligned}
\end{equation}

Let \(\mathbf1_E\) be the indicator function of \(E\) and \(\mathcal U_t\) the evolution operator in the KvN representation.
From Eq.~\eqref{eq:proof-fourier-jacobian}, we obtain
\begin{widetext}
\begin{equation}\label{eq:proof-fourier-overlap}
\begin{aligned}
|\langle h,\mathcal U_{t_*}(\mathbf1_E f)\rangle|
&\le\int_E\sqrt{\det J}\,|h(y)f(z)|\,\mathrm dz\\
&\le e^{-\alpha N}\int_E\sqrt{\det J_{\mathcal A\mathcal A}\det J_{\mathcal B\mathcal B}}\,|h(y)f(z)|\,\mathrm dz\\
&\le e^{-\alpha N}\prod_{R\in\{\mathcal A,\mathcal B\}}
\left(\int_E\det J_{RR}\,|h_R(y_R)f_{R^c}(z_{R^c})|^2\,\mathrm dz\right)^{1/2}\\
&\le e^{-\alpha N}.
\end{aligned}
\end{equation}
\end{widetext}
In the first line, we made the change of variables \(y=\Phi_{t_*}(z)\) and used \((\mathcal U_{t_*}f)(y)\sqrt{\det J}=f(z)\).
Here, we set \(\mathcal U_{t_*}f\) equal to zero outside the image of \(\Phi_{t_*}\).
We used the Cauchy--Schwarz inequality in the third line and Eq.~\eqref{eq:proof-fourier-change} in the last line.

Let \(P_m\) be the orthogonal projection onto the space spanned by the \(m\) basis functions used for initialization.
Since \(P_m b_0\) is a sum of at most \(m\) terms, each of which is the product of a function of \(z_{\mathcal A}\) and a function of \(z_{\mathcal B}\), Theorem~\ref{th3-1} applied with zero error shows that its Schmidt expansion also has at most \(m\) nonzero terms.
Denoting the Schmidt coefficient of the \(k\)th term by \(\sqrt{\mu_k}\) and the product of the two corresponding functions by \(f_k\), we obtain from the Cauchy--Schwarz inequality
\begin{equation}\label{eq:proof-fourier-initial}
P_m b_0=\sum_{k=1}^m\sqrt{\mu_k}\,f_k,
\qquad
\sum_{k=1}^m\sqrt{\mu_k}\le\sqrt m\,\|P_m b_0\|_2\le\sqrt m.
\end{equation}
Applying Eq.~\eqref{eq:proof-fourier-overlap} to \(h_j\) in Eq.~\eqref{eq:proof-fourier-schmidt} and \(f_k\) in Eq.~\eqref{eq:proof-fourier-initial}, we obtain
\begin{equation}\label{eq:proof-fourier-coefficient}
\begin{aligned}
&|\langle h_j,\mathcal U_{t_*}(\mathbf1_E P_m b_0)\rangle|\\
&\quad\le\sum_{k=1}^m\sqrt{\mu_k}\,|\langle h_j,\mathcal U_{t_*}(\mathbf1_E f_k)\rangle|
\le\sqrt m\,e^{-\alpha N}.
\end{aligned}
\end{equation}

On the other hand, if we set \(E^c=\mathbb R^N\setminus E\), Eq.~\eqref{eq:ac-fourier-input-variation} and the properties of the orthogonal projection give
\begin{equation}\label{eq:proof-fourier-residual}
\begin{aligned}
\|b_0-\mathbf1_E P_m b_0\|_2^2
&=\int_{E^c}|b_0(z)|^2\,\mathrm dz\\
&\qquad +\int_E|b_0(z)-(P_m b_0)(z)|^2\,\mathrm dz\\
&\le 1-p+\|b_0-P_m b_0\|_2^2\\
&\le 1-p+\|b_0-v(0)\|_2^2\le1-p+\eta^2.
\end{aligned}
\end{equation}

Substituting \(\lambda_j=|\langle h_j,b_{t_*}\rangle|^2\) into Eq.~\eqref{eq:proof-fourier-necessary} and using \(b_{t_*}=\mathcal U_{t_*}b_0\), we have
\begin{equation}\label{eq:proof-fourier-short-projection}
\begin{aligned}
\sqrt{1-\delta^2}
&\le\left(\sum_{j=1}^r|\langle h_j,b_{t_*}\rangle|^2\right)^{1/2}\\
&\le\left(\sum_{j=1}^r|\langle h_j,\mathcal U_{t_*}(\mathbf1_E P_m b_0)\rangle|^2\right)^{1/2}\\
&\qquad +\|b_0-\mathbf1_E P_m b_0\|_2\\
&\le\sqrt{mr}\,e^{-\alpha N}+\sqrt{1-p+\eta^2}.
\end{aligned}
\end{equation}
In the second inequality, we used the decomposition \(b_0=\mathbf1_E P_m b_0+(b_0-\mathbf1_E P_m b_0)\) and the triangle inequality, and for the second term, we used Bessel's inequality and the fact that \(\mathcal U_{t_*}\) preserves the norm.
In the last inequality, we used Eqs.~\eqref{eq:proof-fourier-coefficient} and~\eqref{eq:proof-fourier-residual}.

Since \(p>\eta^2+\delta^2\), \(\sqrt{1-\delta^2}-\sqrt{1-p+\eta^2}\) is a positive constant independent of \(N\).
Solving Eq.~\eqref{eq:proof-fourier-short-projection} for \(r\), we obtain
\begin{equation}\label{eq:proof-fourier-rank}
r\ge \frac{\bigl(\sqrt{1-\delta^2}-\sqrt{1-p+\eta^2}\bigr)^2}{m}\,e^{2\alpha N}
\ge C_2 e^{cN}.
\end{equation}
In the last inequality, we used \(m\le C_0N^d\) and the fact that \(e^{(2\alpha-c)N}/N^d\to\infty\) for \(0<c<2\alpha\).
Since \(r\ge1\) holds even for the finitely many values of \(N\) for which we did not use the above partition, we can choose a constant \(C_2>0\) common to all \(N\ge2\).
\end{proof}

\subsection{Theorem~\ref{th4-4}. Number of basis functions needed to reproduce the expectation value at each grid point}

In the KvN representation, we predict the expectation value of the order parameter at each grid point with error tolerance \(\varepsilon\ge0\).
We assign one input to each sign vector \(\sigma\in\{-1,1\}^N\) and define the sign correlation \(C_N(t)\) of the true expectation values and the mean square \(\mathcal E_N(t)\) of the finite-dimensional model by Eq.~\eqref{eq:ac-mean-witness}.

\begin{restatement}{th4-4}
Consider the Allen--Cahn equation discretized by the finite difference method or the Fourier--Galerkin method.
Suppose that we can choose the inputs so that \(|C_N(t)|\ge\varepsilon+\Delta\) and \(\mathcal E_N(t)\le B\) hold at the specified time \(t\) for constants \(\Delta,B>0\) independent of \(N\).
To reproduce the expectation value at each grid point with an error of at most \(\varepsilon\) for all inputs under consideration, the number \(r\) of common basis functions must satisfy
\begin{equation*}
r\ \ge\ \exp\!\left(\frac{N\Delta^2}{2B}\right).
\tag{4.14}
\end{equation*}
\end{restatement}

\begin{proof}
Since there is one observable at each grid point, we substitute \(s=N\), \(C=C_N(t)\), and \(\mathcal E=\mathcal E_N(t)\) into Eq.~\eqref{eq:sign-dimension} of Theorem~\ref{th3-2}.
If the error in the expectation value at each grid point is at most \(\varepsilon\) for every input, we have
\begin{equation}\label{eq:proof-mean-lower}
\begin{aligned}
 B\log r&\ge\mathcal E_N(t)\log r\\
 &\ge\frac N2\bigl(\max\{|C_N(t)|-\varepsilon,0\}\bigr)^2\\
 &\ge\frac{N\Delta^2}{2}.
\end{aligned}
\end{equation}
We used \(\mathcal E_N(t)\le B\) in the first line and \(|C_N(t)|-\varepsilon\ge\Delta>0\) in the third line.
Dividing both sides by \(B\) gives \(\log r\ge N\Delta^2/(2B)\), from which we obtain Eq.~\eqref{eq:ac-mean-dimension}.

In what follows, we examine the condition on the mean square in the theorem for the bases in Eqs.~\eqref{eq:num-hermite-basis} and~\eqref{eq:num-weighted-fourier}.
We have \(y=U\) and \(g_i(y)=U_i\) for the finite difference method, and \(y=z\) and \(g_i(y)=(\mathsf F_N^{-1}z)_i\) for the Fourier--Galerkin method.
Since the inverse Fourier transform is an orthogonal transformation, we have \(\sum_i g_i(y)^2=\|y\|_2^2\) in both cases.
We normalize the approximate solution of the finite-dimensional linearized model for the sign vector \(\sigma\) and denote it by \(v_\sigma\).
From Eq.~\eqref{eq:ac-mean-witness}, we have
\begin{equation}\label{eq:proof-mean-energy}
\begin{aligned}
\mathcal E_N(t)
&=\frac{1}{N2^N}\sum_\sigma\int\sum_{i=1}^N g_i(y)^2\,|v_\sigma(y)|^2\,\mathrm dy\\
&=\frac1{2^N}\sum_\sigma\frac1N\int\|y\|_2^2|v_\sigma(y)|^2\,\mathrm dy.
\end{aligned}
\end{equation}

We write the normalized approximate solution for one input as \(v=\sum_{k=1}^r c_k\phi_k\).
Since both bases are orthonormal, we have \(\sum_k|c_k|^2=\|v\|_2^2=1\).
In what follows, \(\sigma\) denotes the width of the Gaussian function \(q_\sigma(x)=e^{-x^2/\sigma^2}/(\sqrt\pi\,\sigma)\) and is taken to be a constant independent of \(N\).

For the Hermite basis in Eq.~\eqref{eq:num-hermite-basis}, the basis function \(\phi_k\) of total degree \(j_k\) is an eigenfunction of the operator \(-\sigma^2\Delta_y+\|y\|_2^2/\sigma^2\) with eigenvalue \(N+2j_k\).
If each \(j_k\) is at most \(d\), we have
\begin{equation}\label{eq:proof-hermite-energy}
\begin{aligned}
\frac1N\int\|y\|_2^2|v(y)|^2\,\mathrm dy
&\le \frac{\sigma^2}{N}\left\langle v,
  \left(-\sigma^2\Delta_y+\frac{\|y\|_2^2}{\sigma^2}\right)v\right\rangle\\
&=\frac{\sigma^2}{N}\sum_{k=1}^r (N+2j_k)|c_k|^2\\
&\le \sigma^2\left(1+\frac{2d}{N}\right).
\end{aligned}
\end{equation}
In the first line, we used \(\langle v,-\Delta_y v\rangle=\|\nabla_y v\|_2^2\ge0\).
It follows from Eq.~\eqref{eq:proof-mean-energy} that if \(d/N\) is bounded, then \(\mathcal E_N(t)\) is also bounded.
Also, if \(d>N\) and we take all products of total degree at most \(d\), these already include the \(2^N\) basis functions for which the degree in each variable is either 0 or 1.

For the Gaussian-weighted Fourier basis in Eq.~\eqref{eq:num-weighted-fourier}, the squared modulus of each basis function is equal to \(\prod_j q_\sigma(y_j)\).
By the Cauchy--Schwarz inequality, we have
\begin{equation}\label{eq:proof-weighted-density}
|v(y)|^2
\le\left(\sum_{k=1}^r|c_k|^2\right)\left(\sum_{k=1}^r|\phi_k(y)|^2\right)
=r\prod_{j=1}^N q_\sigma(y_j).
\end{equation}

Applying Jensen's inequality to the expectation with respect to the probability density \(|v|^2\), we obtain
\begin{equation}\label{eq:proof-weighted-energy}
\begin{aligned}\\
&\quad \exp\!\left(\frac{1}{2\sigma^2}\int\|y\|_2^2|v(y)|^2\,\mathrm dy\right)\\
&\quad \le \int e^{\|y\|_2^2/(2\sigma^2)}|v(y)|^2\,\mathrm dy\\\\
&\quad \le r\left(\int_{\mathbb R}e^{x^2/(2\sigma^2)}q_\sigma(x)\,\mathrm dx\right)^N\\\\
&\quad =r\,2^{N/2}.
\end{aligned}
\end{equation}
We used Eq.~\eqref{eq:proof-weighted-density} in the second inequality and \(e^{x^2/(2\sigma^2)}q_\sigma(x)=\sqrt2\,q_{\sqrt2\,\sigma}(x)\) in the last equality.
Taking the logarithm of both sides and averaging over all sign vectors as in Eq.~\eqref{eq:proof-mean-energy}, we obtain
\begin{equation}\label{eq:proof-weighted-bound}
\mathcal E_N(t)\le\frac{2\sigma^2}{N}\left(\log r+\frac N2\log 2\right)
=\sigma^2\left(\log 2+\frac{2\log r}{N}\right).
\end{equation}

Suppose that we can choose the inputs so as to satisfy the condition \(|C_N(t)|\ge\varepsilon+\Delta\) on the sign correlation.
If \(\log r\le N\), Eq.~\eqref{eq:proof-weighted-bound} gives
\begin{equation*}\label{eq:proof-weighted-uniform}
\mathcal E_N(t)\le\sigma^2(\log 2+2).
\tag{B.74a}
\end{equation*}
Thus, substituting \(B=\sigma^2(\log 2+2)\) into Eq.~\eqref{eq:ac-mean-dimension}, we obtain
\begin{equation*}\label{eq:proof-weighted-rank}
r\ge\exp\!\left(\frac{N\Delta^2}{2\sigma^2(\log 2+2)}\right).
\tag{B.74b}
\end{equation*}

On the other hand, if \(\log r>N\), we already have \(r>e^N\).
Thus, in either case, to reproduce the expectation value at each grid point with an error of at most \(\varepsilon\) using the Gaussian-weighted Fourier basis, we need exponentially many basis functions in \(N\).
\end{proof}

\subsection{Theorem~\ref{th4-5}. Number of basis functions required for long-time prediction}

In the Koopman or Liouville representation, we consider an arbitrary initial distribution of \(U(0)\in[-1,1]^N\).
We choose one grid point.
When the initial value at all points is \(u_0=2a-1\) (\(0\le a\le1\)), let \(f(a)\) and \(\widehat f(a)\) denote the true expectation value and the predicted mean, respectively, at the chosen point at time \(T\).

Let \(\mathcal F_{N,r}\) be the class of prediction functions that can be constructed with \(r\) basis functions, and define the normalized difference \(Q_{\widehat f}(h)\) between predicted means by setting \(\mathcal D(h)=\{((1-h)/2,(1+h)/2)\}\) in Eq.~\eqref{eq:input-resolution}.
For an error tolerance \(0<\varepsilon<1\), we choose \(\beta>0\) such that \(\Delta=2\beta/\sqrt{1+\beta^2}>2\varepsilon\).

\begin{restatement}{th4-5}
We use the finite difference method or the Fourier--Galerkin method and take \(C>0,\ p>0,\ q\ge0,\ 0<h_0\le1\) to be constants independent of \(N,r,T\).
Suppose that, for any number \(r\) of basis functions, every prediction function \(\widehat f\in\mathcal F_{N,r}\) given by the linearization method under consideration and normalizable as in Eq.~\eqref{eq:input-resolution} satisfies, for \(0<h\le h_0\), the implication
\begin{equation*}
Q_{\widehat f}(h)\ge\frac{\Delta-2\varepsilon}{1+\varepsilon}
\quad\Longrightarrow\quad
h\ge\frac1{CN^q r^p}.
\tag{4.17}
\end{equation*}

When \(\beta e^{-T}<h_0\), reproducing the expectation value at each grid point with an error of at most \(\varepsilon\) at all times in the interval \([0,T]\) for every initial distribution requires that the number \(r\) of common basis functions satisfy
\begin{equation*}
r\ \ge\ c_\varepsilon N^{-q/p}e^{T/p},
\qquad c_\varepsilon=(C\beta)^{-1/p}.
\tag{4.18}
\end{equation*}
\end{restatement}

\begin{proof}
For both discretization methods, when we give the same initial value \(u_0=2a-1\) to all grid points, the true mean is \(f(a)=f_T(2a-1)\) as given by Eq.~\eqref{eq:ac-uniform-flow}.
Let \(a_\pm=(1+u_\pm)/2\) be the inputs corresponding to the two initial values \(u_\pm=\pm\beta e^{-T}\).
From Eq.~\eqref{eq:ac-close-inputs}, we obtain
\begin{equation}\label{eq:proof-ac-time-gap}
\begin{aligned}
h&=a_+-a_-=\frac{u_+-u_-}{2}=\beta e^{-T},\\
\alpha&=\frac{|f(a_+)-f(a_-)|-2\varepsilon}{\|f\|_\infty+\varepsilon}\\
&=\frac{f_T(u_+)-f_T(u_-)-2\varepsilon}{1+\varepsilon}
 \ge\frac{\Delta-2\varepsilon}{1+\varepsilon}>0.
\end{aligned}
\end{equation}
In the second line, we set \(\mathcal D(h)=\{(a_-,a_+)\}\) in Eq.~\eqref{eq:normalized-gap-threshold}, and in the third line, we used \(\|f\|_\infty=1\).

In Eq.~\eqref{eq:resolution-class}, we take the infimum over the input separations \(h'\) for which there exists a prediction function \(\widehat f\in\mathcal F_{N,r}\) satisfying \(Q_{\widehat f}(h')\ge\alpha\).
For \(0<h'\le h_0\), Eqs.~\eqref{eq:proof-ac-time-gap} and~\eqref{eq:ac-resolution-class} give
\begin{equation}\label{eq:proof-ac-time-condition}
Q_{\widehat f}(h')\ge\alpha\ge\frac{\Delta-2\varepsilon}{1+\varepsilon}
\quad\Longrightarrow\quad h'\ge\frac1{CN^q r^p}.
\end{equation}
Taking the infimum over these separations, including the case \(h'>h_0\), and assuming that the prediction error can be kept at most \(\varepsilon\) for all inputs, we obtain
\begin{equation}\label{eq:proof-ac-time-width}
\min\!\left\{h_0,\frac1{CN^q r^p}\right\}
\le d_N(r)\le h=\beta e^{-T}<h_0.
\end{equation}
Here, we used Theorem~\ref{th3-3} to obtain \(d_N(r)\le h\).

Since the left-hand side of Eq.~\eqref{eq:proof-ac-time-width} is less than \(h_0\), the minimum is attained by \(1/(CN^q r^p)\).
Thus, we have
\begin{equation}\label{eq:proof-ac-time-rank}
\begin{aligned}
&\frac{1}{CN^q r^p}\le\beta e^{-T}\\[4pt]
\Longleftrightarrow\quad &r^p\ge\frac{e^T}{C\beta N^q}\\[4pt]
\Longleftrightarrow\quad &r\ge(C\beta)^{-1/p}N^{-q/p}e^{T/p},
\end{aligned}
\end{equation}
which gives Eq.~\eqref{eq:ac-long-time-rank}.

We verify Eq.~\eqref{eq:ac-resolution-class} when the polynomials are truncated by degree.
The vector field \(F\) in Eqs.~\eqref{eq:ac-grid-difference} and~\eqref{eq:ac-fourier-galerkin} is of degree at most three, so that, denoting the total degree of the polynomial \(g\) by \(\deg g\), we have \(\deg(F\cdot\nabla g)\le\deg g-1+3=\deg g+2\).

Let \(c\) be the vector of expansion coefficients of the linear function representing the value at one grid point, and let \(A\) be the matrix obtained by projecting the Koopman generator.
If the projection does not increase the total degree, the polynomial represented by \(A^jc\) has total degree at most \(1+2j\).
If \(D\) denotes the degree of the prediction function \(\widehat f\), the Cayley--Hamilton theorem gives
\begin{equation}\label{eq:proof-ac-polynomial}
e^{TA}c\in\operatorname{span}\{c,Ac,\ldots,A^{r-1}c\}
\quad\Longrightarrow\quad D\le 1+2(r-1).
\end{equation}
Here, since each component of the initial state is an affine function of \(a\), substitution does not increase the degree.

Suppose that \(0<\|\widehat f\|_\infty<\infty\).
For any \(0<h'\le1/2\), Eq.~\eqref{eq:input-resolution} gives
\begin{equation}\label{eq:proof-bernstein}
\begin{aligned}
 Q_{\widehat f}(h')
 &=\frac{|\widehat f((1+h')/2)-\widehat f((1-h')/2)|}{\|\widehat f\|_\infty}\\
 &\le\int_{(1-h')/2}^{(1+h')/2}\frac{|\widehat f'(a)|}{\|\widehat f\|_\infty}\,\mathrm da\\
 &\le D\int_{(1-h')/2}^{(1+h')/2}\frac{\mathrm da}{\sqrt{a(1-a)}}\\
 &\le 4Dh'\le 8rh'.
\end{aligned}
\end{equation}
In the second line, we expressed the difference between the values at the two points as the integral of the derivative, and in the third line, we used Bernstein's inequality.
In the fourth line, we used Eq.~\eqref{eq:proof-ac-polynomial} and the fact that \(1/\sqrt{a(1-a)}\le4\) since the interval of integration is contained in \([1/4,3/4]\).
Thus, we have
\begin{equation}\label{eq:proof-bernstein-width}
Q_{\widehat f}(h')\ge\frac{\Delta-2\varepsilon}{1+\varepsilon}
\quad\Longrightarrow\quad
h'\ge\frac{\Delta-2\varepsilon}{8r(1+\varepsilon)},
\end{equation}
and Eq.~\eqref{eq:ac-resolution-class} holds with \(p=1,\ q=0,\ h_0=1/2,\ C=8(1+\varepsilon)/(\Delta-2\varepsilon)\).

For the Carleman method and the Liouville representation in Section~5.3, we can bound the degree of the prediction function directly in terms of the truncation degree \(d\).
When the initial value at all grid points is \(u_0=2a-1\), the initial values of the discretized variables are given by
\begin{equation}\label{eq:proof-degree-start}
y_0=
\begin{cases}
(2a-1)(1,\ldots,1)^{\mathsf T}&(\text{finite difference}),\\
(2a-1)(\sqrt N,0,\ldots,0)^{\mathsf T}&(\text{Fourier--Galerkin})
\end{cases}.
\end{equation}
For each monomial \(p_{\boldsymbol\alpha}\) of total degree at most \(d\), as the support of the initial distribution shrinks to the single point \(y_0\), we have
\begin{equation}\label{eq:proof-degree-input}
\begin{aligned}
\int p_{\boldsymbol\alpha}(y)\rho_0(y)\,\mathrm dy
 &\longrightarrow p_{\boldsymbol\alpha}(y_0),\\
\langle w_{\mathrm G}p_{\boldsymbol\alpha},\rho_0\rangle_{1/w_{\mathrm G}}
 &=\int\frac{w_{\mathrm G}(y)p_{\boldsymbol\alpha}(y)\rho_0(y)}{w_{\mathrm G}(y)}\,\mathrm dy
 \longrightarrow p_{\boldsymbol\alpha}(y_0).
\end{aligned}
\end{equation}
The first line corresponds to the integral in Eq.~\eqref{eq:num-koopman-mean} for the Carleman method, and the second line to the right-hand side of Eq.~\eqref{eq:num-liouville-coefficients} for the Liouville representation.

In the Liouville representation, the inverse of the coefficient matrix in Eq.~\eqref{eq:num-liouville-coefficients}, the generator matrix \(A\), and the coefficients used to obtain the expectation value in Eq.~\eqref{eq:num-liouville-mean} are all independent of the input \(a\).
Therefore, for both methods, the predicted value is a linear combination of the values \(p_{\boldsymbol\alpha}(y_0)\), and Eq.~\eqref{eq:proof-degree-start} gives \(D\le d\).
If we use all monomials of total degree at most \(d\), we have \(r=\binom{N+d}{d}\ge d+1\), so that Eq.~\eqref{eq:proof-bernstein} gives \(Q_{\widehat f}(h')\le4dh'\le4rh'\) for both methods.

Setting \(\beta=1\), \(T=10\), and \(\varepsilon=0.1\) gives \(\Delta=\sqrt2\) and \(h=e^{-10}\).
By Eqs.~\eqref{eq:proof-normalized-output-gap},~\eqref{eq:proof-ac-time-gap}, and~\eqref{eq:proof-bernstein}, a necessary condition for achieving this accuracy for all \(u_0\in[-1,1]\) is
\begin{equation}\label{si:eq:degree}
\begin{aligned}
&\frac{\sqrt2-0.2}{1.1}\le\alpha\le Q_{\widehat f}(e^{-10})\le 4d\,e^{-10}\\[4pt]
\Longrightarrow\quad &d\ge\left\lceil\frac{e^{10}(\sqrt2-0.2)}{4.4}\right\rceil=6{,}079.
\end{aligned}
\end{equation}
\end{proof}

\section{Supplementary results for the numerical experiments in Section~5}\label{si:numerics}

\subsection{Inputs satisfying the sign correlation condition in Theorem~4.4}\label{si:sign}

We show that the sign correlation satisfies \(C_N(0.1)>0.25\) as stated in Section~5.3.
We take \(N\ge16\) and \(h_{\mathrm{grid}}=1\), with \(\kappa=0.5\) or \(2\).
In Fig.~\ref{fig:num-profiles}, we used one initial distribution for each case.
Here, to verify the assumptions of Theorem~\ref{th4-4}, we set \(U_i(0)=0.8\sigma_i+\xi_i\) for each sign vector \(\sigma\in\{-1,1\}^N\).
The random variables \(\xi_i\) are mutually independent and uniformly distributed on the interval \([-0.001,0.001]\).

If we choose a sign vector uniformly at random from all sign vectors and average also over the variables \(\xi_i\), which are independent of the sign vector, Eq.~\eqref{eq:ac-mean-witness} gives
\begin{equation}\label{si:eq:sign}
\begin{aligned}
 C_N(t)&=\frac1{N2^N}\sum_\sigma\sum_{i=1}^{N}\sigma_i\mu_{\sigma,i}(t)
        =\frac1N\mathbb E[\sigma^{\mathsf T}U(t)],\\
 C_N(0)&=\frac1N\sum_{i=1}^N\mathbb E[0.8\sigma_i^2+\sigma_i\xi_i]=0.8.
\end{aligned}
\end{equation}
In the second line, we used \(\sigma_i^2=1\) and \(\mathbb E[\sigma_i\xi_i]=0\).

We estimate the change in this sign correlation with time from the decrease in the energy of the Allen--Cahn equation.
For the two discretization methods, we define \(u\), \(Du\), and the spatial average \(\langle w\rangle\) of an arbitrary function \(w\) by
\begingroup\small
\begin{equation}\label{si:eq:spatial-average}
\setlength{\arraycolsep}{1.5pt}\begin{array}{@{}c|ccc@{}}
 &u&Du&\langle w\rangle\\ \hline
 \text{finite difference}& U_i & U_{i+1}-U_i &\displaystyle\frac1N\sum_{i=1}^N w_i\\[6pt]
 \text{Fourier--Galerkin}&
 \displaystyle\frac1{\sqrt N}\sum_{\ell=1}^N z_\ell\chi_\ell(x)
 &\partial_x u&\displaystyle\frac1L\int_0^L w(x)\,\mathrm dx
\end{array}.
\end{equation}
\endgroup
For either discretization method, the energy \(E(t)\) and its time derivative are given by
\begin{equation}\label{si:eq:energy}
\begin{aligned}
 E(t)&=\frac{\kappa}{2}\langle|Du|^2\rangle+\frac14\langle(u^2-1)^2\rangle,\\
 \frac{\mathrm dE}{\mathrm dt}
 &=\kappa\langle Du\,D(\partial_t u)\rangle+\langle(u^3-u)\partial_t u\rangle\\
 &=-\langle|\partial_tu|^2\rangle.
\end{aligned}
\end{equation}
To obtain the last equality under periodic boundary conditions, we shifted the summation index for the finite difference method and integrated by parts for the Fourier--Galerkin method, using the respective evolution equations.
In the Fourier--Galerkin method, since \(\partial_tu\) belongs to the space onto which we project, the orthogonal projection of \(u^3\) leaves this inner product unchanged.

At each grid point, we have \(|U_i(0)|\le b=0.801\).
When we average over the signs as well, the initial values at the different points are mutually independent with mean zero, so that for the finite difference method we have
\begin{equation}\label{si:eq:grid-energy}
\begin{aligned}
\mathbb E[(U_{i+1}(0)-U_i(0))^2]
&=\mathbb E[U_{i+1}(0)^2]+\mathbb E[U_i(0)^2]\\
&\le 2b^2.
\end{aligned}
\end{equation}

For the Fourier--Galerkin method, it follows from \(z(0)=\mathsf F_N U(0)\) that
\begin{equation}\label{si:eq:mode-variance}
\mathbb E[z_\ell(0)^2]=\sum_{i=1}^N(\mathsf F_N)_{\ell i}^2\,\mathbb E[U_i(0)^2]
\le b^2\sum_{i=1}^N(\mathsf F_N)_{\ell i}^2=b^2.
\end{equation}
Here, we used the independence and zero mean of the initial values at the different points and the orthogonality of \(\mathsf F_N\).
From the orthogonality of the modes, we obtain
\begin{equation}\label{si:eq:wave-energy}
\begin{aligned}
 \mathbb E\langle|Du(0)|^2\rangle
 &=\frac{1}{N}\sum_{\ell=1}^N q_\ell^2\langle\chi_\ell^2\rangle\,\mathbb E[z_\ell(0)^2]\\
 &\le\frac{b^2}{N}\sum_{\ell=1}^N q_\ell^2\langle\chi_\ell^2\rangle\\
 &=\frac{\pi^2 b^2}{3}\begin{cases}
 1-1/N^2 & (N\ \text{odd}),\\
 1-3/(2N)+2/N^2 & (N\ \text{even})
 \end{cases}\\
 &\le\frac{\pi^2 b^2}{3}.
\end{aligned}
\end{equation}
In the third line, we used \(L=N\) and \(\sum_{j=1}^K j^2=K(K+1)(2K+1)/6\).
Only for the mode of highest order with even \(N\) do we have \(\langle\chi_N^2\rangle=1/2\).

Next, we write the initial value at each position as \(u(0)=\sum_{i=1}^N c_i U_i(0)\).
When we consider grid point \(j\) in the finite difference method, we have \(c_j=1\) and all other coefficients are zero.
For the Fourier--Galerkin method, substituting \(z(0)=\mathsf F_N U(0)\) into Eq.~\eqref{si:eq:spatial-average} gives
\begin{equation}\label{si:eq:initial-weights}
\begin{aligned}
c_i&=\frac1{\sqrt N}\sum_{\ell=1}^N\chi_\ell(x)(\mathsf F_N)_{\ell i},\\
\sum_{i=1}^N c_i^2
 &=\frac1N\sum_{\ell=1}^N\chi_\ell(x)^2\\
&=\begin{cases}
 1 &(N\text{ odd}),\\
 (N-1+\cos^2(q_Nx))/N &(N\text{ even})
 \end{cases}.
\end{aligned}
\end{equation}
In the second line, we used the orthogonality of \(\mathsf F_N\).

Since \(\sum_i c_i^2\le1\) for either discretization method, we have
\begin{equation}\label{si:eq:fourth-moment}
\begin{aligned}
\mathbb E[u(0)^4]
 &=\sum_i c_i^4\mathbb E[U_i(0)^4]
  +6\sum_{i<j}c_i^2c_j^2\mathbb E[U_i(0)^2]\mathbb E[U_j(0)^2]\\
 &\le b^4\left(\sum_i c_i^4+6\sum_{i<j}c_i^2c_j^2\right)\\
 &\le 3b^4\left(\sum_i c_i^2\right)^2\le 3b^4.
\end{aligned}
\end{equation}
In the first line, the terms containing odd powers vanish by independence and symmetry, and each product of two squares occurs \(\binom42=6\) times.

For both discretization methods, using \(\kappa\le2\) and the above estimates in Eq.~\eqref{si:eq:energy}, we obtain
\begin{equation}\label{si:eq:initial-energy}
\begin{aligned}
 \mathbb E[E(0)]
 &\le\mathbb E\langle|Du(0)|^2\rangle+\tfrac14\bigl(1+\mathbb E\langle u(0)^4\rangle\bigr)\\
 &\le\frac{\pi^2 b^2}{3}+\frac{1+3b^4}{4}<2.7.
\end{aligned}
\end{equation}
In the first line, we used \((u^2-1)^2\le 1+u^4\).

Let \(\mathrm dU/\mathrm dt\) be the vector of time derivatives at the grid points in physical space.
For the finite difference method and for the Fourier--Galerkin method with odd \(N\), \(\langle|\partial_t u|^2\rangle\) is equal to the squared norm of this vector divided by \(N\).
For the Fourier--Galerkin method with even \(N\), only the contribution of the cosine mode of highest order is halved.
Denoting the values of this mode at the grid points by \(e_i=(-1)^{i-1}/\sqrt N\) and setting \(e=(e_1,\ldots,e_N)^{\mathsf T}\), we can write
\begin{equation}\label{si:eq:energy-metric}
\begin{aligned}
\langle|\partial_tu|^2\rangle
 &=\frac1N\left(\frac{\mathrm dU}{\mathrm dt}\right)^{\mathsf T}
       J\frac{\mathrm dU}{\mathrm dt},\\
 J&=\begin{cases}
 I-ee^{\mathsf T}/2 & (\text{Fourier--Galerkin, even }N),\\
 I & (\text{otherwise})
 \end{cases}.
\end{aligned}
\end{equation}
Since \(e^{\mathsf T}e=1\), we have \(J^{-1}=I+ee^{\mathsf T}\) in the first case.

Since all sign vectors are equally probable, we have
\begin{equation}\label{si:eq:sign-trace}
\mathbb E[\sigma^{\mathsf T}J^{-1}\sigma]
=\sum_{i,j}(J^{-1})_{ij}\mathbb E[\sigma_i\sigma_j]
=\operatorname{tr}J^{-1}\le N+1.
\end{equation}
Here, if \(i\ne j\), we have \(\mathbb E[\sigma_i\sigma_j]=0\).

Expressing the change in the sign correlation in Eq.~\eqref{si:eq:sign} as a time integral, we obtain
\begin{equation}\label{si:eq:sign-change}
\begin{aligned}
 |C_N(t)-0.8|^2
 &=\left|\frac1N\mathbb E\!\int_0^t \sigma^{\mathsf T}\frac{\mathrm dU}{\mathrm ds}\,\mathrm ds\right|^2\\
 &=\left|\frac1N\mathbb E\!\int_0^t
 (J^{-1/2}\sigma)^{\mathsf T}J^{1/2}\frac{\mathrm dU}{\mathrm ds}\,\mathrm ds\right|^2\\
 &\le\frac{t\,\mathbb E[\sigma^{\mathsf T}J^{-1}\sigma]}{N}
  \,\mathbb E\!\int_0^t\langle|\partial_su|^2\rangle\,\mathrm ds\\
 &\le t(1+1/N)\,\mathbb E[E(0)-E(t)]\\
 &\le t(1+1/16)\,2.7\le3t.
\end{aligned}
\end{equation}
In the third line, we applied the Cauchy--Schwarz inequality jointly to the time integral and the expectation and used Eq.~\eqref{si:eq:energy-metric}.
We used Eqs.~\eqref{si:eq:sign-trace} and~\eqref{si:eq:energy} in the fourth line, and \(N\ge16\), \(E(t)\ge0\), and Eq.~\eqref{si:eq:initial-energy} in the fifth line.

Thus, at time \(t=0.1\), we have
\begin{equation}\label{si:eq:sign-conclusion}
C_N(0.1)\ge0.8-\sqrt{3\times0.1}>0.25=0.1+0.15,
\end{equation}
so that the sign correlation condition in Theorem~\ref{th4-4} is satisfied with \(\varepsilon=0.1\) and \(\Delta=0.15\).
The upper bound on the mean square was given in the proof of the same theorem.

\subsection{Computation of the error in the half-density}\label{si:half}

The true half-density \(b_t\) in Section~5.4 satisfies \(\|b_t\|_2=1\) since \(|b_t|^2\) is a probability density.
For the real Hermite basis in Eq.~\eqref{eq:num-half-hermite-basis} as well, the boundary terms at infinity vanish upon integration by parts in Eq.~\eqref{eq:num-kvn-generator}, so that \(A\) is a real skew-symmetric matrix.
Thus, \(e^{tA}\) is an orthogonal matrix, and by Eq.~\eqref{eq:num-half-coefficients} and the orthonormality of the basis, the approximate solution also satisfies \(\|v(t)\|_2=1\).
Since both functions are real, the square of the error in Table~\ref{tab:num-half} is given by
\begin{equation}\label{eq:num-half-error}
\begin{aligned}
\|b_t-v(t)\|_2^2
&=\|b_t\|_2^2+\|v(t)\|_2^2-2\langle b_t,v(t)\rangle\\
&=2-2\langle b_t,v(t)\rangle.
\end{aligned}
\end{equation}

Let \(Y\) be the initial state drawn from the initial probability density \(\rho_0=b_0^2\) in Eq.~\eqref{eq:num-half-density}, and let \(\Phi_t(Y)\) be the state at time \(t\).
We define the entries of the Jacobian matrix \(J(t,Y)\) with respect to the initial state by
\begin{equation}\label{si:eq:half-flow}
J_{ij}(t,Y)=\frac{\partial(\Phi_t(Y))_i}{\partial Y_j}
\qquad (i,j=1,\ldots,N).
\end{equation}
Conservation of probability and the nonnegativity of the two half-densities \(b_0,b_t\) give
\begin{equation}\label{si:eq:half-conservation}
\begin{gathered}
b_t(\Phi_t(Y))^2|\det J(t,Y)|=b_0(Y)^2
\\
\Longrightarrow\quad
b_t(\Phi_t(Y))\sqrt{|\det J(t,Y)|}=b_0(Y).
\end{gathered}
\end{equation}

Thus, we have
\begin{equation}\label{si:eq:half-inner}
\begin{aligned}
\langle b_t,v(t)\rangle
 &=\int b_t(y)v(t,y)\,\mathrm dy\\
 &=\int b_t(\Phi_t(Y))\,v(t,\Phi_t(Y))\,|\det J(t,Y)|\,\mathrm dY\\
 &=\int b_0(Y)\,v(t,\Phi_t(Y))\sqrt{|\det J(t,Y)|}\,\mathrm dY\\
 &=\mathbb E\!\left[\frac{v(t,\Phi_t(Y))}{b_0(Y)}
                     \sqrt{|\det J(t,Y)|}\right].
\end{aligned}
\end{equation}
In the second line, we made the change of variables \(y=\Phi_t(Y)\).
Outside the image of \(\Phi_t\), we have \(b_t=0\).
In the third line, we used Eq.~\eqref{si:eq:half-conservation}.
In the fourth line, we wrote \(b_0(Y)=\rho_0(Y)/b_0(Y)\) and expressed the integral as an expectation with respect to the initial distribution.

Let \(F\) be the right-hand side of the discretized equation and write \(H_{ij}(y)=\partial F_i(y)/\partial y_j\).
Since \(J(t,Y)\) is the fundamental matrix of the variational equation with initial value \(I_N\), it is nonsingular.
To compute the determinant appearing in Eq.~\eqref{si:eq:half-inner}, we differentiate the logarithm of its absolute value with respect to time and obtain
\begin{equation}\label{eq:num-half-jacobian}
\begin{aligned}
 \frac{\mathrm d}{\mathrm dt}\log|\det J(t,Y)|
 &=\operatorname{tr}\!\left[(J(t,Y))^{-1}\frac{\mathrm d}{\mathrm dt}J(t,Y)\right]\\
 &=\operatorname{tr}\!\left[(J(t,Y))^{-1}H(\Phi_t(Y))J(t,Y)\right]\\
 &=\operatorname{tr}H(\Phi_t(Y))=(\nabla\cdot F)(\Phi_t(Y)).
\end{aligned}
\end{equation}
In the first line, we used Jacobi's formula.
In the second line, we differentiated \(\mathrm d\Phi_t(Y)/\mathrm dt=F(\Phi_t(Y))\) with respect to \(Y\), and in the third line, we used the cyclicity of the trace.

Since \(J(0,Y)=I_N\), the initial value of the logarithm is zero.
For 32,768 samples \(Y^{(j)}\) drawn from the initial distribution, we solved the original nonlinear equation and Eq.~\eqref{eq:num-half-jacobian} simultaneously and approximated the inner product in Eq.~\eqref{si:eq:half-inner} by
\begin{equation}\label{si:eq:half-sample}
\langle b_t,v(t)\rangle
\simeq\frac{1}{32{,}768}\sum_{j=1}^{32{,}768}
\frac{v(t,\Phi_t(Y^{(j)}))}{b_0(Y^{(j)})}
\sqrt{|\det J(t,Y^{(j)})|}.
\end{equation}
We substituted this value into Eq.~\eqref{eq:num-half-error} and reported the square root of the squared error in Table~\ref{tab:num-half}.

\end{document}